\documentclass[prx,superscriptaddress,twocolumn,nofootinbib,10pt]{revtex4-2}

\usepackage[colorlinks = true, citecolor=green, linkcolor=blue, urlcolor=blue]{hyperref}
\newcommand*{\fullref}[1]{\hyperref[{#1}]{\autoref*{#1} \nameref*{#1}}}

\usepackage{enumerate}
\usepackage{amsfonts,amssymb,amsmath,amsthm}
\usepackage[]{graphics,graphicx,epsfig}
\usepackage{caption} %For captioning floating environments
\usepackage{subcaption}
\usepackage{tabularx}
\usepackage[table]{xcolor}
\usepackage{multirow}
\usepackage{dcolumn}
\usepackage{natbib}
\usepackage{color}
\usepackage{xcolor}
\usepackage{ulem}
\usepackage{bm}
\usepackage{url}
\usepackage{float}
\usepackage{ragged2e}
\usepackage{mathbbol}
\usepackage{nicematrix}
\NiceMatrixOptions{
code-for-first-row = \color{blue} ,
code-for-first-col = \color{red},
code-for-last-row = \color{black},
code-for-last-col = \color{black}
}
\usepackage{orcidlink}

\def\ket#1{\left|#1\right\rangle}

\newcommand{\norm}[1]{\left\lVert#1\right\rVert}
\newcommand{\tr}[1]{\text{Tr}\left[#1\right]}
\newcommand{\one}{\mathbb{1}}

\newcommand{\lvn}[1]{P_{\text{LvN}}\left(#1\right)}

\newcommand{\lkdq}[1]{\overleftarrow{Q}_{\text{KD}}\left(#1\right)}
\newcommand{\rkdq}[1]{\overrightarrow{Q}_{\text{KD}}\left(#1\right)}
\newcommand{\dkdq}[1]{\overleftrightarrow{Q}_{\text{KD}}\left(#1\right)}
\newcommand{\lmeas}[1]{\overleftarrow{\mathcal{P}}^{(#1)}}
\newcommand{\rmeas}[1]{\overrightarrow{\mathcal{P}}^{(#1)}}
\newcommand{\dmeas}[1]{\overleftrightarrow{\mathcal{P}}^{(#1)}}

\usepackage{tikz}
\usepackage{ifthen}
\usetikzlibrary{matrix,shapes,decorations.pathreplacing}
\usetikzlibrary{fit}

\usetikzlibrary{quantikz2}
\tikzset{
operator/.append style={fill=cyan}}

\theoremstyle{definition}
\newtheorem{definition}{Definition}
\newtheorem{proposition}{Proposition}
\newtheorem{example}{Example}

\theoremstyle{plain}
\newtheorem{lemma}{Lemma}
\newtheorem{theorem}{Theorem}
\newtheorem{result}{Result}
\newtheorem{corollary}{Corollary}

\newcommand{\red}[1]{{\color{red} #1}}
\newcommand{\blue}[1]{{\color{blue} #1}}

\begin{document}

\title{Quantum Stochastic Processes with Kirkwood-Dirac Quasiprobabilities: Nonclassicality, Non-Markovianity, Simulation and Quantum Computing Advantage}

\author{Kelvin Onggadinata\,\orcidlink{0000-0003-2328-8329}}
\email{kelvin.onggadinata@ntu.edu.sg}
\affiliation{School of Physical and Mathematical Sciences, Nanyang Technological University, 21 Nanyang Link, Singapore 637371, Singapore}

\author{Arghya Maity\,\orcidlink{0000-0001-6992-9473}}
\affiliation{School of Physical and Mathematical Sciences, Nanyang Technological University, 21 Nanyang Link, Singapore 637371, Singapore}

\author{Zhian Jia\,\orcidlink{0000-0001-8588-173X}}
\affiliation{Institute of Quantum Physics, School of Physics, Central South University, Changsha 418003, China}

\author{John F. Kam\,\orcidlink{0009-0008-7597-1094}}
\affiliation{Monash University, School of Physics and Astronomy, Monash University, Clayton, VIC 3168, Australia}

\author{Felix C. Binder\,\orcidlink{0000-0003-4483-5643}}
\affiliation{School of Physics, Trinity College Dublin, College Green, Dublin 2, D02 K8N4, Ireland}
\affiliation{Rinn Quamtum, School of Physics, Trinity College Dublin}

\author{Kavan Modi\,\orcidlink{0000-0002-2054-9901}}
\email{kavan\_modi@sutd.edu.sg}
\affiliation{Science, Mathematics and Technology Cluster, Singapore University of Technology and Design, 8 Somapah Road, 487372 Singapore}

\author{Teck Seng Koh\,\orcidlink{0000-0002-4030-8232}}
\email{kohteckseng@ntu.edu.sg}
\affiliation{School of Physical and Mathematical Sciences, Nanyang Technological University, 21 Nanyang Link, Singapore 637371, Singapore}

\date{\today}

\begin{abstract}
In classical stochastic processes, their descriptions take on the form of multi-time joint probability distributions describing the full statistics and correlations, while the quantum generalization can take on different forms.
In this work, we introduce a novel description of quantum stochastic processes obtained from a multi-time quantum process with measurements at each discrete time using Kirkwood-Dirac (KD) quasiprobability, which we refer to as KD-processes. 
We show that the KD-process can well characterize whether multi-time statistics from probing a quantum process is classical or quantum and Markovian or non-Markovian. 
In particular, we demonstrate consistency with the classification of non-coherence-detecting-and-generating (NCGD) and non-discord-generating-and-detecting (NDGD) dynamics as classical processes, and dynamics satisfying the quantum regression formula as Markovian processes.
Moreover, we show through several examples that the KD-process can recover the underlying classical stochastic process, which was previously believed to be quantum --- thus drawing a tighter bound at the classical-quantum boundary.
We discuss the classical simulability of KD-processes using Monte Carlo sampling, and identify space complexity and sampling complexity as additional resources for the simulation. 
We find that sampling complexity grows with the nonclassicality of the KD-process, and that Markov processes enable Markov chain sampling, which can significantly reduce the space complexity.
Lastly, we demonstrate an application of the KD-process as a tool to examine the probabilistic evolution of quantum computing. 
Using Grover's algorithm as a case study, the KD-process reveals a Markovian structure that closely resembles the classical stochastic process of the unstructured search algorithm, and shows that the sampling complexity grows subexponentially with the search size --- signifying the hardness of classically simulating quantum computation even when the computational speedup is only quadratic.
\end{abstract}

\maketitle

% \tableofcontents

%%%%%%%%%%%%%%%%%%%%%%%%%%%%%%%%%%%%%%%%%%%%%%%%%%%%%%%%%%%%%%%%%%%%%%%%%%%%%%%%%%%

\section{Introduction}\label{sec: introduction}

\begin{figure}
\centering
\includegraphics[width=1\linewidth]{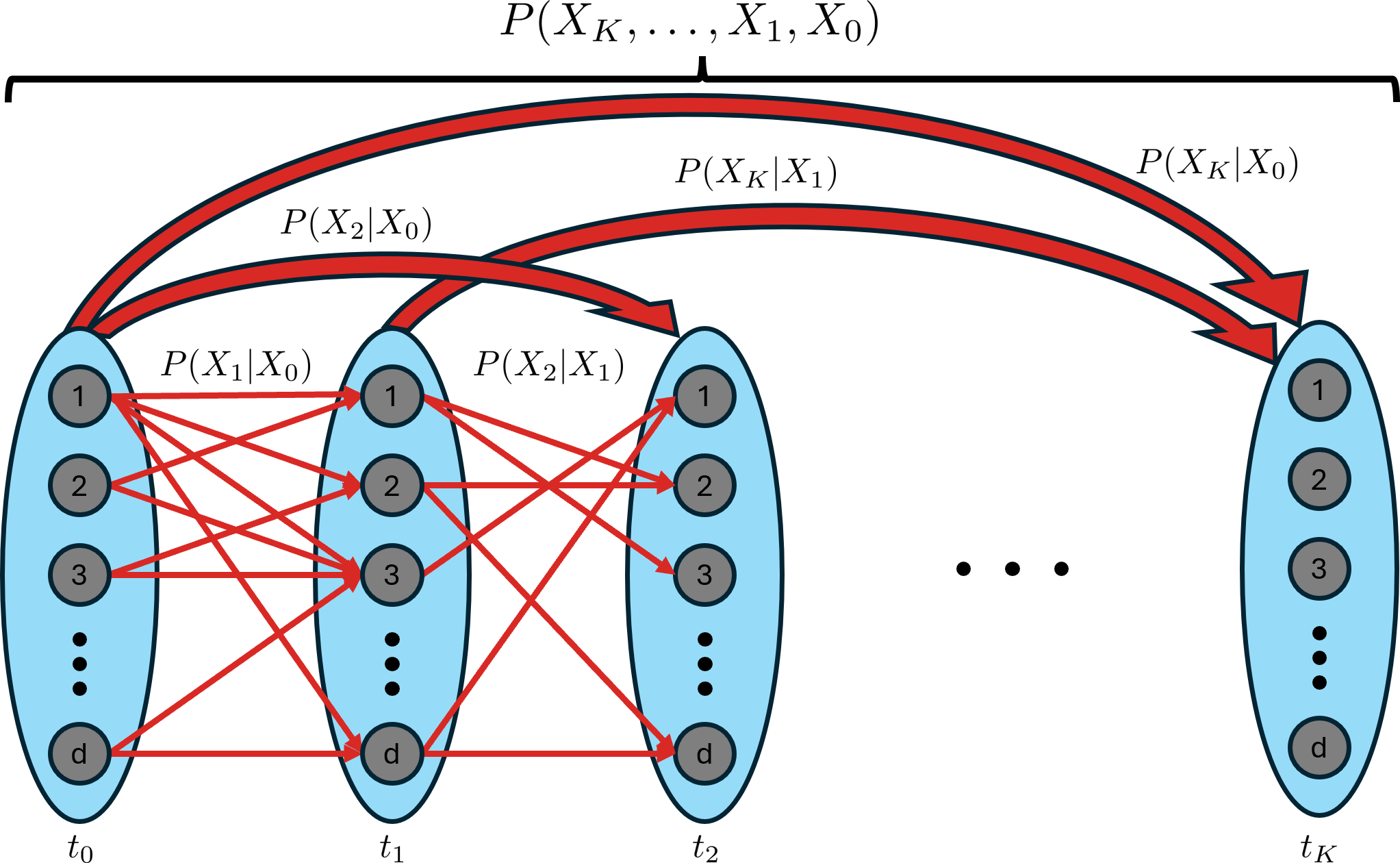}
\caption{\justifying{
Stochastic process containing the full statistics of the observables at any time and their transition probabilities.}}
\label{fig: process transitions}
\end{figure}

In classical probability theory, {\it stochastic processes} – a collection of joint probability distributions over outcomes at different times – are a ubiquitous tool for modelling with applications spanning physics, DNA sequencing, and stock market prediction \cite{van1983stochastic,paul1999stochastic}. 
A valid stochastic process satisfies the Kolmogorov consistency conditions \cite{kolmogorov1933grundbegriffe,breuer2007theory}, which require that a joint distribution over any subset of times can be recovered by appropriately marginalizing a joint probability distribution over a larger set of times.
This ensures that the stochastic process fully captures the multitime statistics, such that any marginal distributions and their behavior can be recovered faithfully (see Fig. \ref{fig: process transitions}). 
Furthermore, it allows us to determine the Markovianity or non-Markovianity of the process and study memory effects in terms of its strength, length and complexity. 

The success of classical stochastic processes has motivated the study of {\it quantum stochastic processes}, but their quantum generalization is highly non-trivial and can take on many different forms.
There are two main formalisms for quantum stochastic processes: (i) a statistical description using probability theory framework corresponding to sequential measurements probing the quantum evolution \cite{strassberg2019classical,smirne2019coherence,milz2020when,lonigro2022classicality,chruscinski2023markovianity,szankowski2024objectivity,tabanera2025purely}, and (ii) a quantum dynamical description using the framework of higher-order quantum maps (quantum combs) \cite{vacchini2011markovianity,breuer2016nonmarkovian,pollock2018operational,milz2021quantum,giarmatzi2021witnessing,taranto2024characterising}.
Realization of quantum stochastic processes with the latter is also known as process tensor and is notably more general than the former formalism.
Under these formalisms, several notions of classicality and hierarchy of non-Markovian processes have been established and discussed \cite{strassberg2019classical,smirne2019coherence,milz2020when,giarmatzi2021witnessing,taranto2024characterising,dowling2024capturing,vieira2025entanglement}.
However, several problems remain that deserve deeper exploration, particularly the separation between classical and quantum processes and their applications in quantum computing.
Hence, to make the comparison between classical and quantum concrete, we shall focus on the first formalism as it most closely resembles classical stochastic processes.

Under the statistical formulation, the standard method for constructing the multi-time joint probability distributions of a quantum process with sequential measurements follow the {\it Lüders-von Neumann (LvN) postulate} \cite{luders1950uber}.
Quantum measurements, however, generally disturb the quantum state and hence interfere with the dynamical evolution. 
This is reflected in the violation of the Kolmogorov consistency condition, which means that no classical stochastic process description is associated with the quantum process.
This inability is also associated with the breakdown of classical models obeying macroscopic realism \cite{emary2013leggett,vitagliano2023leggett}, as tested by the Leggett-Garg inequalities \cite{leggett2002testing}, which gives rise to the nonclassicality of temporal correlations.
Refs. \cite{smirne2019coherence,milz2020when} have studied the role of coherence in quantum processes and provided a means to classify whether a process is classical or quantum, and Markovian or non-Markovian.
Nevertheless, several gaps in classical-quantum identification were pointed out in \cite{milz2020when}, and the violation of the Kolmogorov consistency conditions makes direct comparison with classical stochastic processes difficult, as trajectories of the quantum dynamics can be disturbed due to the measurement backaction.
This, in turn, poses a challenge in developing a suitable simulation method.

To resolve this, we propose an alternative construction of quantum stochastic processes using {\it Kirkwood-Dirac (KD) quasiprobability} \cite{kirkwood1933quantum,dirac1945analogy,arvidsson2024properties}.
Quasiprobability, especially the Kirkwood-Dirac variant, has gained interest in recent years due to its ability to capture the full trajectories of a quantum process without the complication of measurement disturbance.
As a result, the KD quasiprobability distributions satisfy the Kolmogorov consistency conditions by design, but can now take on negative or complex values \cite{budiyono2023general,budiyono2023quantifying,he2024nonclassicality}.
These nonclassical values have become the signature of nonclassicality with links to different nonclassical phenomena, such as quantum contextuality \cite{hance2023contextuality,ji2024quantitative}, quantum thermodynamics \cite{lostaglio2018quantum,gherardini2024quasiprobabilities,maity2026nonmarkovian}, advantages in quantum metrology \cite{arvidsson2020quantum,das2023saturating}, and resource for quantum computing \cite{thio2026kirkwood}.
In temporal settings, KD quasiprobability has also been acknowledged as the spatiotemporal generalization of the Born rule \cite{jia2026temporal,fullwood2026quasiprobabilistic,comar2026spatioatemporal}, and has recently been explored as a description of quantum stochastic processes in \cite{lonigro2024double,wang2024snapshotting,lie2025multipartite,ding2026quantifying}.

These recent developments have highlighted KD quasiprobability as a powerful tool in different aspects of quantum theory, especially for understanding its nonclassical features and its divergence from classical theories or models.
In the same spirit, this work provides an extensive formalism for quantum stochastic processes using KD quasiprobabilities, thereby generalizing the results in \cite{lonigro2024double,wang2024snapshotting,lie2025multipartite,ding2026quantifying}.
We shall primarily consider the same settings as in Refs. \cite{smirne2019coherence,milz2020when,lonigro2022classicality,chruscinski2023markovianity,szankowski2024objectivity,tabanera2025purely}, where a quantum state of interest evolving in an open or closed quantum system is probed with respect to a measurement basis at successive points in time. 
We discuss the conditions under which a quantum stochastic process is considered classical/quantum and Markovian/non-Markovian, and provide explicit examples for the four classes of quantum processes.
We say a quantum stochastic process is {\it classical} when its multi-time statistics have a classical description (real and non-negative distribution) or can be modeled/simulated by one.
For nonclassical quantum stochastic processes, we extend the classical simulation method presented in Refs. \cite{pashayan2015estimating,wang2024snapshotting,burkat2026classification}, and investigate the additional resources required. 
In particular, we identify {\it space complexity} and {\it memory complexity} as the simulation overhead, and study their scaling with the nonclassicality of Markovian or non-Markovian processes.

Finally, since quantum stochastic processes can be applied to many fields of quantum theory for various purposes, we show an application in the context of classical versus quantum computation. 
In classical or quantum computing, stochastic processes can describe the full statistics and evolution of outcome probability distributions, starting from a fiducial distribution and evolving to a final distribution, with the final target probability exceeds a certain threshold. 
Hence, examining the stochastic process of classical and quantum computing solving a common problem allows for a transparent comparison between the two regimes.
Moreover, we can examine how powerful quantum computing is and what it would take to simulate it classically.
To this end, we apply it to the problem of the unstructured database search, where the best classical and quantum algorithms are known to have query complexity of $O(N)$ and $O(\sqrt{N})$, respectively, with $N$ being the size of the search space \cite{nielsen2010quantum}.
We investigate the complexities of classically simulating the quantum stochastic process of Grover's algorithm \cite{grover1996fast}.

\subsection{Outline and summary of main results}

Here, we provide an outline and an overview of the main results of this work. We begin with Sec. \ref{sec: preliminaries} to review the basic theory of stochastic processes in the classical and quantum regimes based on the observed multi-time statistics $\{P(x_k,\dots,x_0)\}_{k\leq K}$ for measurements at different times $t_k\geq \dots \geq t_1$ up to $k\leq K$.
In the quantum regime, these statistics correspond to probabilities of a sequential quantum measurements probing the system's state with evolutions in between (see Fig. \ref{fig: open quantum system}) and is calculated following the Ludders-von Neumann postulate [Eq. \eqref{eq: lvn-process definition}], which we then refer as LvN-processes.
The probabilities of LvN-processes are always positive but is well-known to violate Kolmogorov consistency conditions, Eq. \eqref{eq: classical kolmogorov condition}, for some processes.
This violation indicates a departure from classical stochastic processes and hence when this happens the LvN-process is regarded as nonclassical.

In Sec. \ref{sec: kd-process}, we propose an alternative construction to the multitime statistics of a quantum process using Kirkwood-Dirac quasiprobabilities, and refer to them as KD-processes.
In particular, we have the singled and doubled KD-process, expressed as $\lkdq{x_K,\dots,x_0}$ and $\lkdq{x_K,\dots,x_0:y_K,\dots,y_0}$, corresponding to the multitime statistics of one and two nondegenerate observables over many times, respectively.
The singled KD-process provides information about the stochastic trajectory of the observable over time, while the doubled KD-process contains additional information about the quantum state over time. 
The KD-process, being a construction that always satisfy Kolmogorov consistency conditions, generalizes the classical stochastic process by allowing for nonpositive (negative or nonreal) values in its distribution.
Thus, under the KD-process formalism, classicality is defined with respect to positivity in the distribution (Proposition \ref{prop: kd-process classicality}) and Markovianity is defined similarly as in the classical case based on the conditional independence of past outcomes (Proposition \ref{prop: kd-process markovianity}).

Based on this criteria, we first show that KD-processes can consistently classify family of quantum dynamics that are known to produce classical (Sec. \ref{sec: classical kd-processes}) and Markovian (Sec. \ref{sec: markovian kd-processes}) statistics.
In particular, Ref. \cite{milz2020when} has shown that quantum dynamics that are non-coherence-generating-and-detecting and non-discord-generating-and-detecting yield LvN-processes that is classical.
Theorem \ref{thm: classical NCGD KD process} and \ref{thm: classical NDGD KD process} show that singled KD-processes corresponding to these quantum dynamics are also classical and is, in fact, the same as the LvN-processes.
On the other hand, using doubled KD-processes, we show in Theorem \ref{thm: markovian kd-process} that quantum dynamics satisfying quantum regression formula has a Markovian doubled KD-process.
Hence, providing a direct generalization to the multi-time Markovianity of classical regression formula into the quantum regime. 
Furthermore, in Sec. \ref{sec: examples}, we show examples of quantum processes with statistics that were nonclassical under LvN-process, but has an underlying classical statistics given by its KD-process -- resolving an inconsistency that was previously brought up in Ref. \cite{milz2020when}.
The results from this part establish the foundation and the well-behaved properties of KD-processes in identifying classicality and Markovianity of quantum processes.

Going beyond classifications of multi-time quantum statistics, we adapt the quasiprobability-based Monte Carlo sampling method for KD-processes in Sec. \ref{sec: classical simulation}. 
More importantly, we show that the nonclassicality of KD-processes is directly related to the additional cost required in the number of samples, and that Markovianity allows for reduction in the dimension of the distribution being sampled from and estimating the sampling complexity.
Building on these results, our main contribution is given in Sec. \ref{sec: grover algorithm kd process}, where we present the stochastic processes of classical and quantum search algorithm. 
In particular, we find that the KD-process corresponding to the Grover's circuit is generally nonclassical and Markovian, and share a strikingly similar structure with its classical counterpart (see Result \ref{res: Grover KD-process properties}). 
Moreover, we estimated that the nonclassicality, as calculated by the circuit nonpositivity [see Eq. \eqref{eq: circuit negativity}], scales with the search space $N$ following $\mathcal{N}_{\rightarrow} \sim \exp(o(N))$ (see Result \ref{res: Grover KD-process sampling complexity}).
The subexponential scaling puts an upper bound on the difficulty of classically simulating the outcomes of Grover's circuit, and hence implies the quantum computational advantage that may be exhibited by the Grover's algorithm.

The paper is organized as follows. 
Section \ref{sec: preliminaries} reviews the basic theory of stochastic processes in the classical and quantum regimes.
In Sec. \ref{sec: kd-process}, we introduce an alternative construction of quantum stochastic processes with KD quasiprobabilities and discuss several basic properties. 
This section includes their basic definition, the criteria for classifying quantum processes as classical or quantum and Markovian or non-Markovian, measures of nonclassicality and non-Markovianity, quantum circuits to measure them, their generalizations and relations with other spatiotemporal quantum formalisms.
The results of this paper can be grouped into two parts: consistent classifications of quantum dynamics and applications in quantum computation.
In the first part, we show in Sec. \ref{sec: classical kd-processes} that quantum dynamics lacking coherence and discord are classical in both closed and open settings, respectively.
Then, in Sec. \ref{sec: markovian kd-processes}, we show the multi-time Markovianity of quantum stochastic processes corresponding to quantum dynamics satisfying the quantum regression formula.
We further demonstrate the efficacy of our quantum stochastic process through several examples in Sec. \ref{sec: examples}.
For the second part, Sec. \ref{sec: classical simulation} discusses the classical simulation approach using Monte Carlo sampling and its associated resource overhead based on the properties of the quantum stochastic process.
Then, in Sec. \ref{sec: grover algorithm kd process}, we apply this simulation protocol to the stochastic processes of the classical and quantum search algorithms to evaluate the simulation cost.
Finally, we end with a conclusion and an outlook on future directions.

For readers who are familiar with this topic, we recommend them to Sec. \ref{sec: kd-process} to get familiar with the KD-process formalism and their conditions for classicality and Markovianity (up to Sec. \ref{subsec: kd-process characterization}).
Then, if they are interested in their applications, they can focus on Sec. \ref{sec: classical simulation} to review the classical simulation method and corresponding complexity measures defining the hardness of simulation. 
Afterwards, the main contribution of this work is presented in Sec. \ref{sec: grover algorithm kd process}, which discusses the problem of classical versus quantum search algorithms through their classical and quantum stochastic processes, respectively.
We recommend Sec. \ref{sec: kd-process}-\ref{sec: examples} for readers who wish to understand more about the fundamentals and gaining intuitions about KD-processes.

%%%%%%%%%%%%%%%%%%%%%%%%%%%%%%%%%%%%%%%%%%%%%%%%%%%%%%%%%%%%%%%%%%%%%%%%%%%%%%%%%%%%%%

\section{Preliminaries}\label{sec: preliminaries}

We begin by reviewing classical and quantum stochastic processes based on the description of joint probability distribution on observables over time. 
This section also introduces the notation that will be widely used throughout this paper.
We remark that this review is not exhaustive, and we refer interested readers to \cite{breuer2007theory,pleasance2026lecture,milz2021quantum} for more details.

\subsection{Classical stochastic processes}\label{subsec: classical stochastic process}

We consider stochastic processes that are defined over a sequence of discrete-valued random variables $X_k$ over $(K+1)$ discrete times, with $t_k\in \{t_K,\dots,t_1,t_0\}$, $t_0\leq t_1 \leq \dots \leq t_K$.
We denote the realization at time $t_k$ as $x_k$, and we assume that each random variable takes values from the same alphabet $\mathcal{X}$, the set of all possible outcomes.
This set is also known as the sample space, and for simplicity we restrict $\mathcal{X}$ to be finite.
As an example, consider the act of tossing a coin 5 times ($K=4$) with binary outcomes $\mathcal{X} = \{\texttt{H},\texttt{T}\}$ that we can observe at each time. 
For 5 flips, there are $2^5=32$ possible configurations and one example trajectory that we can observe is $(\texttt{T},\texttt{H},\texttt{T},\texttt{H},\texttt{H})$.

The central object defining the stochastic process is given by the collection of joint probability distributions $\{P(x_k,\dots,x_1)\}_{k\leq K}$ for any length ($k+1$) sequence of random variables $\mathbf{X}_{k:0}\equiv (X_k,\dots,X_0)$ drawn at times $\mathbf{T}_{k:0}\equiv (t_k,\dots,t_0)$ up to $k\leq K$.
Here, $P(X_k=x_k,\dots,X_0=x_0)$ is the probability of observing the trajectories $\mathbf{x}_{k:0} \equiv (x_k,\dots,x_0)$ and we assume that it is normalized to one, $\sum_{x_k,\dots,x_0}P(x_k,\dots,x_0) = 1$.
Following Kolmogorov's axioms, the distribution is always real and non-negative, $P(x_k,\dots,x_0) \geq 0$, which we will colloquially refer as {\it positive} for convenience.
Moreover, for it to be a valid stochastic process, it has to satisfy the Kolmogorov consistency condition \cite{breuer2007theory}:
\begin{align}\label{eq: classical kolmogorov condition}
&\sum_{x_j} P(x_k,\dots,x_j,\dots,x_0) \nonumber \\
&\quad = P(x_n,\dots,x_{j+1},x_{j-1},\dots,x_0) \quad \forall\, j\leq k,\forall\, k\,.
\end{align}
More generally, the statistical observation at any subset of times $\mathbf{T} \subset \mathbf{T}_{K:0}$ must be consistently recovered under marginalization.
Because a classical stochastic process obeys the Kolmogorov consistency condition, it is sufficient to describe a stochastic process by the full joint probability distribution $P(x_K,\dots,x_0)$ and keep in mind that any marginals can be obtained consistently. 

Since the stochastic process contains complete information about the temporal nature of the observables, we can also examine the relationship between observables at different times. 
This can be achieved by calculating the conditional probabilities
\begin{equation}\label{eq: conditional probability distribution}
P(x_k,\dots,x_j|x_{j-1},\dots,x_0) = \frac{P(x_k,\dots,x_j,x_{j-1},\dots,x_0)}{P(x_{j-1},\dots,x_0)}\, .
\end{equation}
This tells us about the conditional dependence of the outcome $(x_k,\dots,x_j)$ given that one has observed $(x_{j-1},\dots,x_0)$ at previous times.
A hierarchy of processes can be constructed based on how far the conditional dependence of a current observation $x_k$ depends on the previous past outcomes $(x_{k-1},\dots,x_0)$.
A special class of processes is said to be Markovian if the conditional probabilities $P(x_k|x_{k-1},\dots,x_0)$ only depend on the single prior observable, i.e.,
\begin{equation}\label{eq: classical markov condition}
P(x_k|x_{k-1},\dots,x_0) = P(x_k|x_{k-1})\quad \forall \, k\leq K\, .
\end{equation}
A stochastic process that is Markovian can then be constructed following the Markov chain:
\begin{equation}\label{eq: classical markov chain}
P(x_K,\dots,x_0) = P(x_{K}|x_{K-1})\dots P(x_2|x_1)P(x_1|x_0)P(x_0)
\end{equation}
Markovian processes are also known as {\it memoryless} as they do not require remembering any information about their past to infer future outcomes. 
Another well-known subclass of Markovian processes is {\it independent processes}, where it has complete independence of any prior outcomes, that is, $P(x_k|x_{k-1},\dots,x_0) = P(x_k)$ for all $k\leq K$.

Most processes, however, do not satisfy the condition in Eq. \eqref{eq: classical markov condition} and are referred to as non-Markovian.
Non-Markovian processes exhibit memory effects and are generally more complicated to work with due to the requirement to remember more \cite{boguna2014simulating}. 

In some cases, it is beneficial to represent probabilities and stochastic processes using vectors and matrices.
We let the probability distribution $P(x)$ with $d$ possible outcomes be represented by a (column) vector
\begin{equation}\label{eq: prob dist vector representation}
\mathbf{p} = \begin{bmatrix}
 P(x=0) \\ P(x=1) \\ \vdots \\ P(x=d-1)
\end{bmatrix}\, .
\end{equation}
For conditional distribution $P(x'|x)$, we use a matrix representation
\begin{equation}\label{eq: cond dist matrix representation}
S = \begin{bmatrix}
P(0|0) & P(0|1) & \dots & P(0|d-1) \\
P(1|0) & P(1|1) & \dots & P(1|d-1) \\
\vdots & \vdots & \ddots & \vdots \\
P(d-1|0) & P(d-1|1) & \dots & P(d-1|d-1) 
\end{bmatrix}
\end{equation}
where the row (column) index runs over the outcomes of $x'$ ($x$). 
In this representation, the matrix $S$ is column-stochastic --- each column is normalized to one.
As such, $S$ is also known as (column-)stochastic matrix and has been an important subject in classical probability theory. 
In the upcoming sections, we shall use the shorthand $\mathbf{p} = [P(x)]$ and $S=[P(x'|x)]$ to define the vector and matrix representations of a probability distribution and conditional distribution, respectively.

\subsection{Quantum stochastic processes with L{\"u}ders-von Neumann distributions}\label{subsec: lvn-process}

\begin{figure}%[!htb]
\centering
\includegraphics[width=1\linewidth]{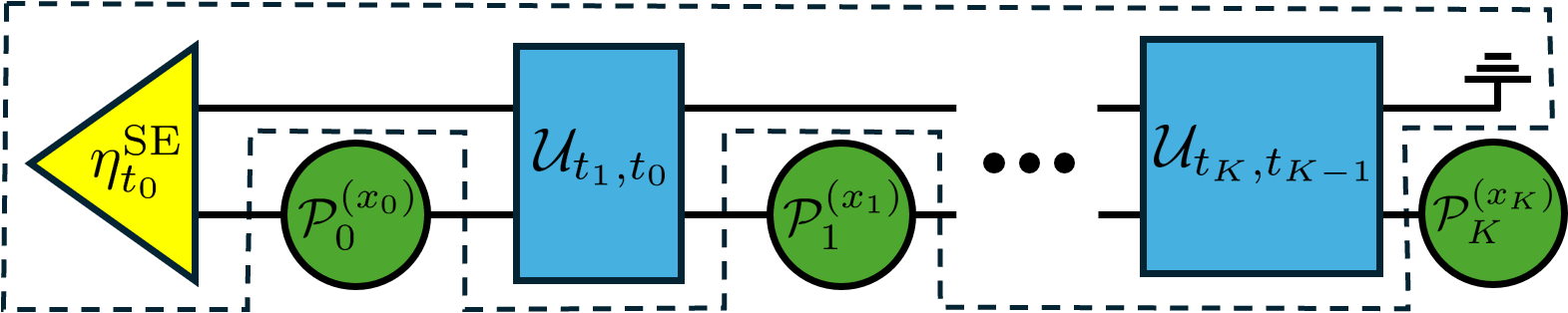}
\caption{\justifying{
General setup of open quantum dynamics with classical basis measurements at each time step. 
The quantum process, enclosed by the quantum comb (dashed box), is characterized by the initial system-environment state and sequence of evolution maps. 
The quantum stochastic process is described by the multi-time outcome statistics corresponding to some choice of measurement basis at each time.
}}
\label{fig: open quantum system}
\end{figure}

We review the quantum stochastic processes discussed in \cite{smirne2019coherence,milz2020when}, corresponding to the multi-time probabilities over observables of a given measurement settings at times $\mathbf{T}_{K:0}$. 
These measurements are used to probe the observables of the quantum dynamics of the system's state in an open or closed quantum setting.
We denote an open multi-time quantum process (also quantum dynamics) by the tuple $\left(\eta^{\text{SE}}_{t_0}, \{\mathcal{U}_{t_{j},t_{j-1}}\}_{j=1}^{K} \right)$ consisting of the initial system-environment state $\eta^{\text{SE}}_{t_0}$ and a collection of intermediate unitary evolution $\{\mathcal{U}_{t_1,t_0},\dots,\mathcal{U}_{t_K,t_{K-1}}\}$ with $\mathcal{U}_{t',t}(\bullet) = U_{t',t}\bullet U^\dagger_{t',t}$.
Let us assume that the measurements are sharp projective measurements with eigenbasis $\{|x_k\rangle\}$ at time $t_k$ that act only at the system level (see Fig. \ref{fig: open quantum system}).
The quantum measurement probabilities are obtained following the L{\"u}ders-von Neumann (LvN) postulate (extension of the Born rule) \cite{luders1950uber,vonneumann2018mathematical}:
\begin{eqnarray}
& & \lvn{x_k,\dots ,x_0} \nonumber \\
&=& \lvn{x_k,\dots,x_0|\eta^{\text{SE}}_{t_0},\{\mathcal{U}_{t_{j},t_{j-1}}\}_{j=1}^{K},\{X_{j}\}_{j=0}^K} \nonumber \\
&\equiv & \text{Tr}\Big[(\mathcal{P}^{(x_k)}_k\otimes \mathcal{I}^{\text{E}})\circ \mathcal{U}_{t_k,t_{k-1}} \circ \dots \nonumber \\
& & \qquad\dots \circ \mathcal{U}_{t_1,t_0}\circ (\mathcal{P}^{(x_0)}_{0}\otimes \mathcal{I}^{\text{E}}) (\eta^{\text{SE}}_{t_1})\Big]\, ,\,\, \forall\, k\leq K\, , \label{eq: lvn-process definition}
\end{eqnarray}
where $\mathcal{P}_{k}^{(x_k)}(\bullet) = \Pi^{(x_k)}_k \bullet \Pi^{(x_k)}_k = |x_k\rangle\langle x_k| \bullet |x_k\rangle\langle x_k|$ is the measurement channel corresponding to the outcome $x_k$ from the basis $\{|x_k\rangle\}$ at time $t_k$, $\mathcal{I}^{\text{E}}$ is the identity channel on the environment, and $\circ$ denotes composition.
The joint probability distribution clearly depends on the underlying quantum process and the choice of measurement settings $\{X_j\}_{j=0}^K$; hence, we shall simplify the notation by not writing them out explicitly unless required.
The above form is written generally so that measurements can be taken in different bases, but in the following we assume that all measurements are conducted in a fixed classical (computational) basis, $\{|x\rangle\}_{x=0}^{d-1}$.
This is motivated by common experimental scenarios, where there is usually a preferred basis being used; see also the discussions in \cite{milz2020when}.
Henceforth, we will drop the subscript in $\mathcal{P}_k^{(x_k)}$.

For a closed quantum process, characterized by the tuple $(\rho^\text{S}_{t_0},\{\mathcal{E}_{t_j,t_{j-1}}\}_{j=1}^K)$, where $\mathcal{E}_{t_j,t_{j-1}}$ is generally a CPTP map, the corresponding probabilities are calculated analogously.
Note that for an open or closed quantum process, we only consider probing across time only at the system level and not the environment. 
Lastly, we denote the single-time probabilities at time $t_k$ as
\begin{equation}\label{eq: single time prob}
 P(x_k) \equiv \lvn{x_k} = \tr{(\mathcal{P}^{(x_k)}\otimes \mathcal{I}^E) \circ \mathcal{U}_{t_k:t_0}(\eta^{SE}_{t_0})}\, ,
\end{equation}
where $\mathcal{U}_{t_k:t_0} = \mathcal{U}_{t_k,t_{k-1}}\circ \mathcal{U}_{t_{k-1},t_{k-2}}\circ\dots \circ \mathcal{U}_{t_1,t_0}$. 

We shall refer to quantum stochastic processes constructed following the LvN postulate [Eq. \eqref{eq: lvn-process definition}], $\{\lvn{x_k,\dots,x_0}\}_{k\leq K}$, as {\it LvN-process} for brevity.
Notably, LvN-processes are always positive but are known not to satisfy the Kolmogorov consistency conditions in general. 
This violation of one of Kolmogorov's axioms of classical probability theory signals the nonclassicality of the process due to the invasive nature of quantum measurements interfering with the evolution of the system's state \cite{milz2020kolmogorov}.
This has also been shown to coincide with the breakdown of classicality under the notion of macroscopic realism \cite{emary2013leggett,vitagliano2023leggett}, where nonpositivity is necessary to violate Leggett-Garg inequalities \cite{leggett2002testing}.

The Markov condition follows directly from the classical notion. 
Specifically, the conditional distribution is calculated following Eq. \eqref{eq: conditional probability distribution}, and the Markov condition is also defined exactly in Eq. \eqref{eq: classical markov condition}.
Consequently, if the LvN-process satisfies the Markov condition for all $k\leq K$, then the joint distribution has a Markov chain decomposition:
\begin{equation}\label{eq: lvn-process markov chain}
\lvn{x_k,\dots,x_0} = \lvn{x_k|x_{k-1}}\dots\lvn{x_1|x_0}P(x_0)\, .
\end{equation}
Similarly, an LvN-process is said to be non-Markovian if for any $k$ the Markov condition is not satisfied. 
Together with the condition for classicality, the LvN-process corresponding to an open/closed quantum system can fall into 4 different classes: classical and Markovian, classical and non-Markovian, quantum and Markovian, and quantum and non-Markovian (see Fig. \ref{fig: process classifications}). 
Notably, different choices of measurement settings at each time step can result in different characterizations.
Hence, any properties or results should be understood to be with respect to the choice of measurement settings.
Interestingly, Ref. \cite{milz2020when} has shown that there exists an LvN-process that is ``genuinely quantum", where the distribution is nonclassical with respect to any measurement scheme.

The role of coherence in quantum processes is central to understanding how classical or nonclassical statistics can emerge. 
In particular, Ref. \cite{milz2020when} has shown that the absence of coherence generally results in a classical LvN-process.
However, counterexamples show that there are processes that appear classical yet are characterized as nonclassical by their LvN-process. 
Sharpening the boundary between classical and quantum is important for developing a resource theory of nonclassicality for quantum processes.
Moreover, the inherent nature of violating the Kolmogorov consistency condition as a notion of nonclassicality makes it difficult to discuss the interpretability of stochastic trajectories in quantum stochastic processes \cite{barandes2025stochastic,fankhauser2026interpreting}. 
This means that any comparison to the classical counterparts becomes opaque and non-trivial. 
Furthermore, classical simulation methods often require unbroken stochastic trajectories, which nonclassical LvN-processes lack. 
To address these issues, we propose an alternative construction of quantum stochastic processes below.

%%%%%%%%%%%%%%%%%%%%%%%%%%%%%%%%%%%%%%%%%%%%%%%%%%%%%%%%%%%%%%%%%%%%%%%%%%%%%%%%%%

\section{Quantum stochastic processes with Kirkwood-Dirac distributions}\label{sec: kd-process}

The Kirkwood-Dirac (KD) quasiprobability is a powerful framework that extends classical probability theory into a formulation that is well equipped to describe the different nonclassical phenomena in quantum theory. 
For a quantum state $\rho$, the KD quasiprobability with respect to two orthonormal bases $\{|x\rangle\}$ and $\{|y\rangle\}$ is defined as
\begin{equation}\label{eq: kdq basic}
Q_{\text{KD}}(x;y|\rho) = \tr{\Pi^{(x)}\rho\Pi^{(y)}} = \langle y|x\rangle \langle x|\rho|y\rangle\, .
\end{equation}
In this form, the KD distribution encodes the information about the state $\rho$ when probed from the left by the projector $|x\rangle \langle x|$ and from the right by $|y\rangle \langle y|$.
The above quantities are generally complex-valued, with the marginals returning the measurement probabilities of the respective basis:
\begin{equation}
\begin{aligned}
\sum_{y}Q_{\text{KD}}(x;y|\rho) &=  \langle x|\rho|x\rangle\, ,\\
\sum_{x}Q_{\text{KD}}(x;y|\rho) &=  \langle y|\rho|y\rangle\, .
\end{aligned}
\end{equation}
and is normalized to unity, $\sum_{x,y}Q_{\text{KD}}(x;y|\rho) = 1$.
Due to this, this quantity is regarded as a ``quasiprobability", where it violates the positivity axiom of Kolmogorov's theory instead of violating Kolmogorov consistency condition.
If the bases are chosen such that $\langle x|y\rangle \neq 0$ for all $x,y$, then the distribution is IC \cite{schmid2024kirkwood}. 
This means that the quantum state can be recovered following
\begin{equation}\label{eq: state reconstruction}
\rho = \sum_{x,y} Q_{\text{KD}}(x;y|\rho) \frac{|x\rangle \langle y|}{\langle y|x\rangle}\, .
\end{equation}
In this case, the KD distribution can act as a representation of quantum elements (state, channels, effects, etc.) following the theory of {\it frame representation} \cite{schmid2024kirkwood}; see also Appendix \ref{SM: proofs Markovian KD-process}.

The above constitutes the single-time KD distribution, and we now generalize it to multi-time descriptions.
The temporal generalization has been explored in several works \cite{fullwood2026quasiprobabilistic,lie2025multipartite}, but they take on different conventions. 
Here, we shall primarily use the systematic framework presented in \cite{jia2026temporal} in terms of {\it doubled} (left and right) and {\it singled} (left or right) KD quasiprobability, where they refer to the double-sided and single-sided action of the measurement operators on the state, respectively.

\begin{definition}[Doubled KD distribution]\label{def: double KD-process}
Given a quantum process $\left(\eta^{\text{SE}}_{t_0}, \{\mathcal{U}_{t_{j},t_{j-1}}\}_{j=1}^{K} \right)$ in an open quantum setting, we can construct its doubled KD quasiprobability distribution with respect to two bases $\{|x_k\rangle\}$ and $\{|y_k\rangle\}$ as
\begin{align}
& \dkdq{x_K,\dots,x_0;y_K,\dots,y_0} \nonumber \\
&= \dkdq{\mathbf{x}_{K:0};\mathbf{y}_{K:0}|\eta^{\text{SE}}_{t_0},\{\mathcal{U}_{t_{j},t_{j-1}}\}_{j=1}^{K},\{X_{j};Y_j\}_{j=0}^K} \nonumber \\
&\equiv \text{Tr}\Big[\overleftrightarrow{(\mathcal{P}}^{(x_K;y_K)}\otimes \mathcal{I}^\text{E})\circ \mathcal{U}_{t_K,t_{K-1}} \circ \dots \nonumber \\
& \qquad \dots \circ \mathcal{U}_{t_1,t_0}\circ (\overleftrightarrow{\mathcal{P}}^{(x_0;y_0)}\otimes \mathcal{I}^\text{E}) (\eta^{\text{SE}}_{t_0})\Big]\, , \label{eq: double kd-process definition}
\end{align}
where $\overleftrightarrow{\mathcal{P}}^{(x_k;y_k)}(\bullet) = \Pi^{(x_k)}\bullet \Pi^{(y_k)}$ is the doubled KD measurement channel probing the basis $\{|x_k\rangle\}$ on the left and $\{|y_k\rangle\}$ on the right with the outcomes written as $(x_k;y_k)$. 
\end{definition}

Here, the subscript in $x_k, y_k$ denotes that they are taken at time $t_k$, and we assume that the same pair of bases are used at all times, that is, $\{|x_k\rangle\} = \{|x\rangle\}$ and $\{|y_k\rangle\} = \{|y\rangle\}$ for all $k\leq K$, but these two are generally not the same, $\{|x\rangle\} \neq \{|y\rangle\}$.
They form an IC basis if they satisfy $\langle x|y\rangle \neq 0$ for all $x,y$.
Hence, continuing from the previous section, one can generally think of $\{|x\rangle\}$ as the classical or computational basis and $\{|y\rangle\}$ as the complementary or dual basis.

The singled KD distribution is defined similarly.

\begin{definition}[Singled KD distribution]\label{def: single KD-process}
Given a quantum process $\left(\eta^{\text{SE}}_{t_0}, \{\mathcal{U}_{t_{j},t_{j-1}}\}_{j=1}^{K} \right)$, the singled (left or right) KD quasiprobability distribution is defined as taking the marginals over one side of the doubled KD distribution:
\begin{equation}\label{eq: single kd-process definition}
\begin{aligned}
\lkdq{x_K,\dots,x_0} &=\sum_{y_K,\dots,y_0} \dkdq{\mathbf{x}_{K:0};\mathbf{y}_{K:0}}\, , \\
\rkdq{y_K,\dots,y_0} &= \sum_{x_K,\dots,x_0} \dkdq{\mathbf{x}_{K:0};\mathbf{y}_{K:0}}\, .
\end{aligned}
\end{equation}
\end{definition}

Since they are related by complex conjugation, $\lkdq{x_K,\dots,x_0} = \rkdq{x_K,\dots,x_0}^*$, their properties are generally the same as we will discuss in the upcoming sections. 
As a result, when discussing singled KD distributions, we will focus on the left variant and keep in mind that the results generally also apply to the right variant.

In constructing the singled and doubled KD distributions, the difference primarily lies in the form of the measurement channels. 
Specifically, we denote $\dmeas{x_k;y_k} = \lmeas{x_k} \circ \rmeas{y_k} = \rmeas{y_k}\circ \lmeas{x_k}$, where
\begin{eqnarray}
\lmeas{x_k}(\bullet) = \Pi^{(x_k)}\bullet \one\, ,\quad \rmeas{y_k}(\bullet) = \one \bullet \Pi^{(y_k)}\, ,
\end{eqnarray}
are the left and right KD measurement channels, respectively.
The maps $\lmeas{x_k},\rmeas{y_k}$ are not completely positive (CP), which contributes to the emergence of nonpositive values in the distribution.
Meanwhile, the LvN distribution is also related to the doubled KD distribution by
\begin{equation}
\lvn{x_k,\dots,x_0} = \dkdq{\mathbf{x}_{k:0};\mathbf{x}_{k:0}}
\end{equation}
where the left and right bases are the same.
More relations and connections to the non-complex Margenau–Hill distribution are discussed in \cite{jia2026temporal}.

\begin{figure}%[!htb]
\centering
\includegraphics[width=0.9\linewidth]{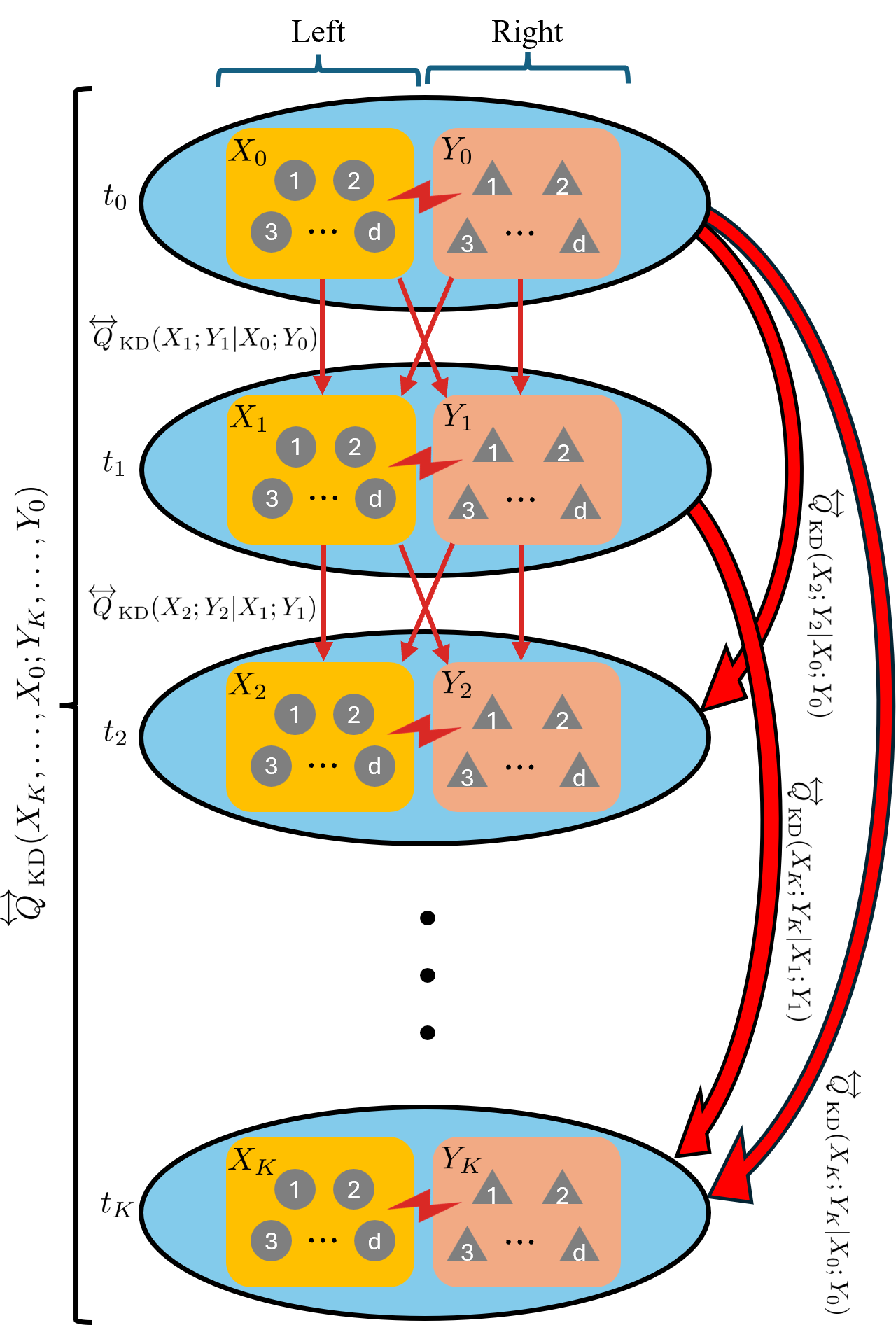}
\caption{\justifying{
Quantum stochastic process represented by doubled KD-process containing complete statistics of all observables, their trajectories and temporal correlations --- in analogy to the classical stochastic process.}}
\label{fig: dKD-process trajectories}
\end{figure}

In what follows, we discuss the use of doubled and singled (left or right) KD quasiprobability distributions as description of quantum stochastic processes, which we term as {\it doubled and singled (left or right) KD-processes}, respectively (see Fig. \ref{fig: dKD-process trajectories}). 
This terminology is used to distinguish from the formalism of quantum stochastic processes as defined by the LvN-process in Sec. \ref{subsec: lvn-process}.
We note that in most discussion revolving stochastic processes, the main interest is in a single random variable at multi-time points.\footnote{It is also possible to describe a classical stochastic process over multiple random variables at each time as a multi-variate multi-time joint probability distribution.}
As such, the singled KD-process becomes the natural object of focus in this work, but we remark that doubled KD-processes remain a more general formulation of quantum stochastic processes as we will discuss in the following.
We now discuss some properties of KD-processes.

%%%%%%%%%%%%%%%%%%%%%%%%%%%%%%%%%%%%%%%%%%%%%%%%%%%

\subsection{Classicality and Markovianity}\label{subsec: kd-process characterization}

It is well-known that the KD quasiprobability distribution satisfies the Kolmogorov consistency conditions. 
This is also apparent from the consistency with any single-time marginals:
\begin{equation}
P(x_k) = \sum_{\mathbf{x}_{K:0}\backslash x_{k}} \lkdq{x_K,\dots,x_0}\, ,\quad \forall k\leq K\, ,
\end{equation}
where the LHS is defined in Eq. \eqref{eq: single time prob}. 
Thus, when the KD-process is positive, it coincides exactly with the condition for classical stochastic processes.
This classicality criteria from the positivity of the KD distribution has been used throughout many past works \cite{budiyono2023general,budiyono2023quantifying,he2024nonclassicality,hance2023contextuality,ji2024quantitative,lostaglio2018quantum,gherardini2024quasiprobabilities,maity2026nonmarkovian,arvidsson2020quantum,das2023saturating,thio2026kirkwood}.
Hence, the classicality of KD-processes is proposed as follows.

\begin{proposition}\label{prop: kd-process classicality}
The KD-process of a quantum process is said to be classical if the distribution is positive (real and non-negative) for all outcomes with respect to the choice of measurement settings.
Conversely, the KD-process is nonclassical if the distribution is nonpositive for any outcomes.
\end{proposition}

Analogous to the conditional distribution in Sec. \ref{sec: preliminaries}, we can also define the conditional KD quasiprobabilities as
\begin{align}\label{eq: kd-process conditional dist}
\begin{aligned}
\dkdq{x_k;y_k|\mathbf{x}_{k-1:0};\mathbf{y}_{k-1:0}} = \frac{\dkdq{\mathbf{x}_{k:0};\mathbf{y}_{k:0}}}{\dkdq{\mathbf{x}_{k-1:0};\mathbf{y}_{k-1:0}}}\, , \\
\lkdq{x_k|x_{k-1},\dots,x_1} = \frac{\lkdq{x_k,x_{k-1},\dots,x_1}}{\lkdq{x_{k-1},\dots,x_1}}\, ,
\end{aligned}
\end{align}
which is still nonpositive in general.
The conditional KD distribution and its Bayes' rule has been proposed previously in \cite{bamber2014observing,dressel2015weak,halpern2018quasiprob}, where here we focus on the temporal dependence. 
That is, the quasiprobability of the outcomes at $t_k$ conditional on the past outcomes at $(t_{k-1},\dots,t_0)$. 
More generally, one can also look at the spatial dependence between observables of the same time, e.g., $\dkdq{x_k|y_k}$, which is related to weak values \cite{budiyono2023quantum}, but we leave this for future exploration.

\begin{proposition}\label{prop: kd-process markovianity}
The doubled or singled KD-process of a quantum process is said to be Markovian if it satisfies the Markov condition:
\begin{equation}\label{eq: kd-process markov condition}
\begin{aligned}
& \dkdq{x_{k};y_k|\mathbf{x}_{k-1:0};\mathbf{y}_{k-1:0}} = \dkdq{x_{k};y_k|x_{k-1};y_{k-1}}\, , \\
& \lkdq{x_k|x_{k-1},\dots,x_0} = \lkdq{x_k|x_{k-1}}\, ,
\end{aligned}
\end{equation}
for all $k\leq K$, respectively. 
Conversely, the KD-process is non-Markovian if it does not satisfy the Markov condition.
\end{proposition}

\begin{figure*}[!htb]
    \centering
    \includegraphics[width=0.9\linewidth]{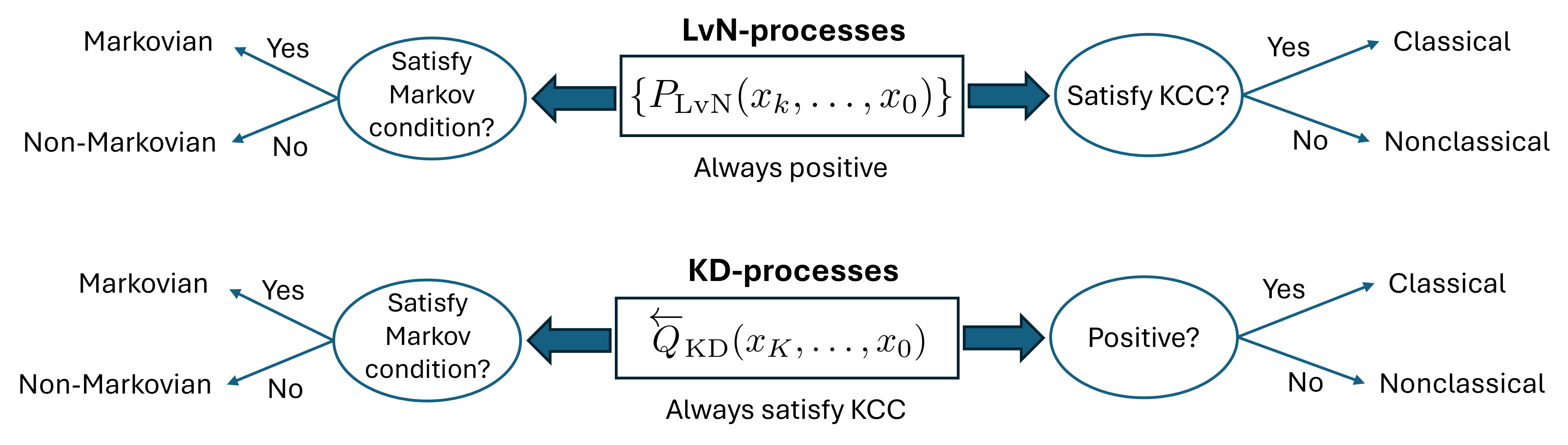}
    \caption{\justifying{Classical or quantum and Markovian or non-Markovian classifications for an LvN-process $\{\lvn{x_K,\dots,x_0}\}_{k\leq K}$ (top) and singled KD-process $\lkdq{x_K,\dots,x_0}$ (bottom). KCC stands for Kolmogorov consistency conditions. Markov conditions for LvN-processes and KD-processes are given in Eq. \eqref{eq: classical markov condition} and \eqref{eq: kd-process markov condition}, respectively. Analogous conditions and classifications apply for the doubled KD-process $\dkdq{\mathbf{x}_{K:0};\mathbf{y}_{K:0}}$.
    }}
    \label{fig: process classifications}
\end{figure*}

Similar to Eq. \eqref{eq: classical markov chain}, if the KD-process satisfies the Markov condition, then the full distribution can be constructed in a Markov chain form, for example
\begin{align}
& \lkdq{x_K,\dots,x_0} \nonumber \\
& = \lkdq{x_{K}|x_{K-1}}\dots\lkdq{x_1|x_0}P(x_0)\, . \label{eq: kd process markov chain}
\end{align}
In this manner, it is clear that the definition of Markovian and non-Markovian KD-processes follows directly from the definition for classical stochastic processes without any major modification.
Together with the classicality and quantumness condition above, we then have a clear systematic classification of doubled and singled KD-processes. 
We summarize this in Fig. \ref{fig: process classifications} and also show the classification conditions for LvN-processes.

\subsection{Measures of nonclassicality and non-{M}arkovianity}\label{subsec: measures}

We can quantify the nonclassicality of a singled KD-process by measuring the amount of nonpositivity using the $l_1$-norm:
\begin{align}
& \mathcal{N}(\lkdq{\mathbf{X}_{K:0}}) \equiv \norm{\lkdq{\mathbf{X}_{K:0}}}_1 \nonumber \\
& = \sum_{x_K,\dots,x_0}\left\vert \lkdq{x_K,\dots,x_0} \right\vert \geq 1 \label{eq: measure nonclassicality}
\end{align}
where the equality is saturated iff the KD-process is classical.
This nonclassicality quantifies the quantumness of the temporal correlations in the quantum process with respect to the measurement settings \cite{jia2026temporal}. 
Similarly, a measure of nonclassicality can also be defined for the doubled KD-process:
\begin{align}
& \mathcal{N}(\dkdq{\mathbf{X}_{K:0};\mathbf{Y}_{K:0}}) \equiv \norm{\dkdq{\mathbf{X}_{K:0};\mathbf{Y}_{K:0}}}_1 \nonumber \\
& = \sum_{\mathbf{x}_{K:0},\mathbf{y}_{K:0}}\left\vert \dkdq{\mathbf{x}_{K:0};\mathbf{y}_{K:0}} \right\vert \geq 1\, .
\end{align}
Note, however, that this nonclassicality also quantifies the quantumness of the spatial and temporal (spatiotemporal) correlations of the quantum process.
This can be seen from the single-time marginals of the doubled KD-process, $\dkdq{x_k;y_k}$, where it is still nonpositive, in general. 
The nonclassicality here corresponds to the spatial quantum correlations attributed to the incompatibility or non-commutativity of the observables $X_k,Y_k$~\cite{debievre2023relating}.
Several properties of this measure have been studied in~\cite{jia2026temporal,ding2026quantifying}.

For LvN-processes, the measure of nonclassicality can be defined based on the divergence between the marginals and the reduced distributions with respect to the degree of violation of Kolmogorov consistency condition.
For instance, in two-time processes ($K=1$), there are 2 possible marginals that can be taken, that is, those yielding $P(x_0)$ and $P(x_1)$. 
The former marginal $P(x_0) = \sum_{x_1}\lvn{x_1,x_0}$ is always satisfied but the latter is not always guaranteed. 
Thus, a measure of nonclassicality given by
\begin{equation}
\sum_{x_1}\left\vert P(x_1) -  \sum_{x_0}\lvn{x_1,x_0}\right\vert
\end{equation}
has been proposed and studied in several works \cite{smirne2019coherence,milz2020kolmogorov,smirne2020experimental,maity2026nonmarkovian}.
One can immediately see that the generalization of this measure for $K\geq 2$ becomes non-trivial very quickly as it requires checking over all possible combinations of marginalizations.
Hence, the measure of nonclassicality defined in Eq. \eqref{eq: measure nonclassicality} provides a more efficient approach.

For a Markovian KD-process, we have that
\begin{equation}
\mathcal{N}(\lkdq{\mathbf{X}_{K:0}}) = \sum_{x_K,\dots,x_0}\prod_{k=1}^K\left\vert\lkdq{x_k|x_{k-1}} \right\vert P(x_0)\, .
\end{equation}
Suppose we define $S_k = [\lkdq{x_k|x_{k-1}}]$ as a KD-stochastic matrix \cite{burkat2026classification}, in analogy to Eq. \eqref{eq: cond dist matrix representation}, where it is (column) quasistochastic $\sum_{x_k}\lkdq{x_k|x_{k-1}} = 1$ for all $x_{k-1}$. 
It is useful to define the point nonpositivity and nonpositivity of the KD stochastic matrix as
\begin{eqnarray}
& \mathcal{N}_{S_k}(x_{k-1}) = \sum_{x_k}\left\vert \lkdq{x_k|x_{k-1}} \right\vert \, ,\\
& \mathcal{N}_{S_k} = \max_{x_{k-1}}\mathcal{N}_{S_k}(x_{k-1}) \geq 1 \, ,
\end{eqnarray}
where the equality is saturated iff all elements of $S_k$ is positive, i.e., $S_k$ is a positive stochastic matrix.
Following this, we have the bound
\begin{equation}
\mathcal{N}(\lkdq{\mathbf{X}_{K:0}}) \leq \prod_{k=1}^K \mathcal{N}_{S_k}
\end{equation}
when $\lkdq{\mathbf{x}_{K:0}}$ is Markovian. 

We can also define a measure of non-Markovianity of a KD-process given by
\begin{align}
& \mathcal{M}(\lkdq{\mathbf{X}_{K:0}}) \nonumber \\
& = \sum_{x_K,\dots,x_0}\left\vert \lkdq{\mathbf{x}_{K:0}} - \overleftarrow{Q}_{\text{KD}}^{\text{Markov}}(\mathbf{x}_{K:0})\right\vert \, ,
\end{align}
where $\overleftarrow{Q}_{\text{KD}}^{\text{Markov}}(\mathbf{x}_{K:0})$ is the Markovianized form of $\lkdq{\mathbf{x}_{K:0}}$ computed following the RHS of Eq. \eqref{eq: kd-process markov condition}.
Hence, if the process is Markovian, then it follows that $\lkdq{\mathbf{x}_{K:0}} = \overleftarrow{Q}^{\text{Markov}}_{\text{KD}}(\mathbf{x}_{K:0})$ and $\mathcal{M} = 0$. 
If it is non-Markovian, then we have $\mathcal{M} > 0$.
Note, however, that this measure does not distinguishes between classical and quantum non-Markovianity, and quantifies its overall effect. When $\lkdq{\mathbf{x}_{K:0}}$ is nonpositive and non-Markovian, it tells us that it contains quantum memory, but its overall memory effects may not be completely quantum.

%%%%%%%%%%%%%%%%%%%%%%%%%%%%%%%%%%%%%%%
\subsection{Measuring KD-processes}\label{subsec: measuring KD-process}

KD-processes, being quasiprobability distributions, cannot be obtained directly from measurement probabilities of a quantum circuit.
However, there are operationally well-defined circuit designs that allow us to extract the quasiprobability distribution.
The most general method is known as {\it quantum snapshotting} proposed recently in Ref. \cite{wang2024snapshotting} with a generalization given in Ref.~\cite{jia2026temporaltomography}. 
The main idea is to perform an ancilla-assisted measurement extracting informationally complete information of the system at each time. 
Since the measurement is IC, the KD measurement channel can be reconstructed as weighted sum of the Kraus operators of the IC measurement. 
Hence, the obtained sequential quantum probability distribution (LvN-process corresponding to the IC measurement) can be classically post-processed to reconstruct the corresponding KD-process.
The technical details of this protocol are described in Sec. \ref{subsec: simulation full kd process}, where we further discuss its use for classical simulation.

\begin{figure*}%[!htb]
\centering
\includegraphics[width=0.9\linewidth]{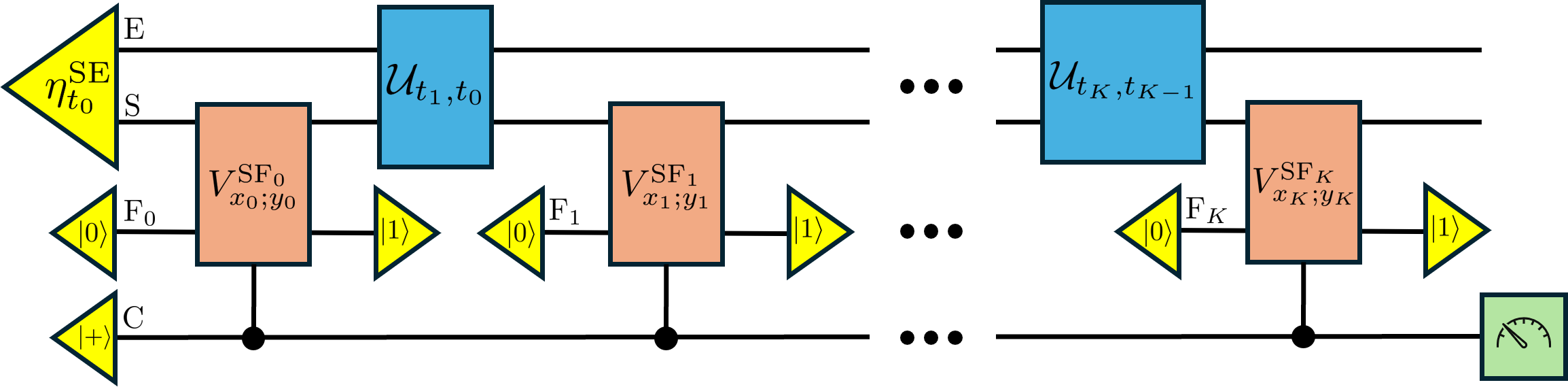}
\caption{Quantum circuit to estimate doubled KD-process using only a single control and flag qubit.}
\label{fig: dKD-process circuit measure complete}
\end{figure*}

An alternative approach of measuring KD-processes also exists without the need to perform IC measurement, which amounts to quantum tomography, and also classical post-processing. 
We propose a quantum circuit requiring only two additional ancilla qubits.

\begin{proposition}\label{prop: circuit measuring KD process}
The doubled KD-process $\dkdq{x_K,\dots,x_0;y_K,\dots,y_0}$ corresponding to quantum process $\left(\eta^{\text{SE}}_{t_0}, \{\mathcal{U}_{t_{j},t_{j-1}}\}_{j=1}^{K} \right)$ with orthonormal basis measurements $\{|x_k\rangle\}$ and $\{y_k\}$ at each time $t_k$ can be estimated from expectation values of a qubit given by the circuit in Fig. \ref{fig: dKD-process circuit measure complete} requiring only a single control qubit and and a flag qubit. 
The controlled operation is given by
\begin{align}
CV^{\text{SF}_k}_{x_k;y_k} & = |0\rangle\langle 0|_{\text{C}} \otimes V^{\text{SF}_k}(\Pi^{(x_k)}) \nonumber \\ & \qquad + |1\rangle\langle 1|_{\text{C}} \otimes V^{\text{SF}_k}(\Pi^{(y_k)})
\end{align}
where
\begin{align}
V^{\text{SF}}(P) = P \otimes X_{\text{F}} + (\one - P)\otimes \one_{\text{F}}
\end{align}
is a unitary for any PVM $P$ that acts on the system S and $X_\text{F}$ is the Pauli-X gate on the flag qubit F.
\end{proposition}

We provide the proof in Appendix \ref{SM: circuit measuring kd-process proof}.
The idea here is that in order to replicate the action of the non-CP maps $\dmeas{x_k;y_k}$, we used a controlled operation that acts different combinations of projective measurements and record the combinations on the flag qubit. 
As a result, by post-selecting on the flag qubit's outcome, we can than encode the desired doubled KD-process's component on the off-diagonal elements of the control qubit's state. 
This sequence is then repeated to encode all the action of the non-CP maps $\dmeas{x_k;y_k}$ at all times. 
The full doubled KD-process can then be estimated from the expectation values of the control qubit with respect to Pauli-$X$ and Pauli-$Y$ observables.
Note that, however, this requires measuring the outcomes $111\dots 1$ on the flag qubits F$_0$F$_1$F$_2\dots$F$_K$ in the same run, which occur with the probability of 
\begin{equation}
p_{\text{succ}} = \frac{1}{2}\left[\lvn{x_K,\dots,x_0} + \lvn{y_K,\dots,y_0}\right]\, .
\end{equation}
Hence, if a $0$ outcome is detected in the flag qubit, then one has to discard that run.

In Appendix \ref{SM: circuit measuring kd-process proof}, we also provide an alternative quantum circuit to measure KD quasiprobabilities based on the cycle test algorithm. 
Our proposal extends the method to estimate $\kappa$-extended KD quasiprobabilities (see Sec. \ref{subsec: kd-process generalizations}) \cite{wagner2024quantum,arvidsson2024properties} and KD representation of unitaries~\cite{burkat2026classification} into multi-time processes with intermediate evolutions.
However, the proposed circuit is limited to only estimating KD-processes of a closed system with unitary evolutions.
As such, quantum snapshotting and Proposition \ref{prop: circuit measuring KD process} constitute a more general method. 

%%%%%%%%%%%%%%%%%%%%%%%%%%%%%%%%%%%%%%%%%%%%%%%%%%%%%%%%%%

\subsection{Generalizations and other relations}\label{subsec: kd-process generalizations}

\subsubsection{Generalized measurement with instruments}

In the above, we have discussed the doubled and singled KD-process with outcomes corresponding to a sharp (projective) measurement basis. 
In general, however, the system can be probed by a {\it quantum instrument}, which is the most general definition of quantum measurement~\cite{heinosaari2011mathematical}. 
Formally, an instrument is given by $\mathcal{J} = \{\mathcal{A}^{(x)}\}_{x=1}^{n}$, a collection of CP maps that add up to a CPTP map.
Each of the CP maps $\mathcal{A}^{(x)}$ corresponds to the measurement with outcome $x\in \{1,\dots,n\}$.
Since $\mathcal{A}^{(x)}$ is a CP map, it has a Kraus form given by the set of Kraus operators $\{A^{(x)}_{\alpha}\}_{\alpha}$.
Note that the Kraus operators satisfy $\sum_{x,\alpha}{A^{(x)}_{\alpha}}^\dagger A^{(x)}_{\alpha} = \one$, which in turn ensures that $\sum_{x}\mathcal{A}^{(x)}$ is trace preserving.
An instrument allows one to compute both the probability for a given measurement outcome and also the state upon measurement.
Namely, the state is transformed following
\begin{equation}
{\rho'}^{(x)} = \mathcal{A}^{(x)}[\rho] = \sum_{\alpha}A^{(x)}_{\alpha}\rho {A^{(x)}_{\alpha}}^\dagger\, ,
\end{equation}
with the probability 
\begin{align}
& P(x|\rho,\mathcal{J}) = \tr{\mathcal{A}^{(x)}(\rho)} = \tr{\sum_{\alpha}A^{(x)}_{\alpha}\rho {A^{(x)}_{\alpha}}^\dagger} \nonumber \\
&= \sum_{\alpha} \tr{{A^{(x)}_{\alpha}}^\dagger A^{(x)}_{\alpha}\rho} = \sum_{\alpha}\tr{\rho {A^{(x)}_{\alpha}}^\dagger A^{(x)}_{\alpha}}\, .
\end{align}
Non-projective measurements, described by positive-operator-valued measure (POVM) $\mathcal{J} = \{E^{(x)}\}_x$, $E^{(x)} \geq 0$, $\sum_{x}E^{(x)} = \one$, are contained within quantum instruments too.

To construct the corresponding KD quasiprobability with a generalized quantum instrument, the main idea is to preserve the fact that the probabilities can always be obtained through proper marginalization.
For two quantum instrument $\mathcal{J} = \{\mathcal{A}^{(x)}\}_x$ and $\mathcal{J}' = \{\mathcal{B}^{(y)}\}_y$, this can be achieved by writing
\begin{equation}
Q_{\text{KD}}(x;y|\rho,\mathcal{J};\mathcal{J}') = \tr{\overleftarrow{\mathcal{A}}^{(x)}\circ \overrightarrow{\mathcal{B}}^{(y)}(\rho)}
\end{equation}
where we introduce the left and right KD measurement channel
\begin{align}
\begin{aligned}
\overleftarrow{\mathcal{A}}^{(x)}(\bullet) &= \sum_{\alpha}{A^{(x)}_{\alpha}}^\dagger A^{(x)}_{\alpha} \bullet \one = \left(\sum_{\alpha}{A^{(x)}_{\alpha}}^\dagger A^{(x)}_{\alpha}\right) \bullet \one\, ,\\
\overrightarrow{\mathcal{B}}^{(y)}(\bullet) &= \sum_{\beta}\one \bullet {B^{(y)}_{\beta}}^\dagger B^{(y)}_{\beta} = \one \bullet \left(\sum_{\beta}{B^{(y)}_{\beta}}^\dagger B^{(y)}_{\beta}\right)\, .
\end{aligned}
\end{align}
This generalizes the KD quasiprobability in Eq. \eqref{eq: kdq basic} and we can easily check that the marginals return the corresponding probabilities:
\begin{equation}
\begin{aligned}
\sum_{y}Q_{\text{KD}}(x;y|\rho,\mathcal{J};\mathcal{J}') & = P(x|\rho,\mathcal{J})\, , \\
\sum_{x}Q_{\text{KD}}(x;y|\rho,\mathcal{J};\mathcal{J}') & = P(y|\rho,\mathcal{J}')\, .
\end{aligned}
\end{equation}
Thus, for the multi-time case with instruments $(\mathcal{J}_K,\dots,\mathcal{J}_0)$ probing from the left and $(\mathcal{J}'_K,\dots,\mathcal{J}'_0)$ probing from the right at times $(t_K,\dots,t_0)$, the doubled KD-process can be obtained by replacing $\dmeas{x_k;y_k}$ in Eq. \eqref{eq: double kd-process definition} with $\overleftrightarrow{\mathcal{C}}^{(x_k;y_k)} = \overleftarrow{\mathcal{A}}^{(x_k)}\circ\overrightarrow{\mathcal{B}}^{(y_k)} = \overrightarrow{\mathcal{B}}^{(y_k)}\circ \overleftarrow{\mathcal{A}}^{(x_k)}$ at each time $t_k$. 
The singled (left or right) KD-process is constructed in a similar manner.
It can be shown that the Kolmogorov consistency condition still holds and all properties discussed previously can be extended here.
This shows that the KD-process can be constructed for any quantum process with arbitrary measurements probing the system. 

\subsubsection{Extended KD-processes}

The standard KD distribution is defined with respect to two sets of measurement operators. 
However, one can easily generalize the KD distribution to include more than two sets.
For example, consider $\kappa > 2$ non-degenerate sets of measurement basis denoted by $\{|x_{l}^{(l)}\rangle\}$, where $l=1,2,\dots,\kappa$.
The $\kappa$-extended KD distribution~\cite{halpern2018quasiprob,arvidsson2024properties} can be constructed as
\begin{align}\label{eq: k-extended KD distribution}
& Q_{\text{KD}}(x^{(1)}_1;x^{(2)}_2;\dots;x^{(\kappa)}_\kappa|\rho) \nonumber \\
& = \langle x^{(\kappa)}_\kappa|x^{(\kappa-1)}_{\kappa-1}\rangle \dots \langle x^{(2)}_2|x^{(1)}_1\rangle \langle x^{(1)}_1|\rho|x^{(\kappa)}_\kappa\rangle\, .
\end{align}
Changing the ordering of the observables will change the resulting KD distributions.

For multitime processes, the KD-process can also be extended in a similar manner with multiple measurement bases at each time.
For example, consider performing measurements with bases $\{|a\rangle\}$ then $\{|b\rangle\}$ on the left side, and $\{|x\rangle\}$ then $\{|y\rangle\}$ on the right side of the operator. 
For a two-time process, the corresponding doubled KD-process then reads
\begin{align}
& \dkdq{b_1,a_1,b_0,a_0;y_1,x_1,y_0,x_1} \nonumber \\
& = \tr{\dmeas{b_1;y_1}\circ\dmeas{a_1;x_1}\circ\mathcal{U}\circ\dmeas{b_0;y_0}\circ\dmeas{a_0;x_0}(\rho)}
\end{align}
Extension for arbitrary number of measurements with different bases on each sides can be done straightforwardly.
Moreover, the number of measurements acted on the left and right side of the operator does not need to be equal.
Similar extension can also be achieved for singled (left or right) KD-processes.

This provides the possibility of constructing a singled KD-process that has the same amount of information as a doubled KD-process. 
For example, in contrast to the standard doubled KD-process with one measurement basis on each side at each time, we can construct an equivalent singled KD-process with two measurements acting from the same side at each time:
\begin{align*}
& \lkdq{y_1,x_1,y_0,x_0} \nonumber \\
&= \tr{\lmeas{y_1}\circ \lmeas{x_1}\circ\mathcal{U}\circ\lmeas{y_0}\circ \lmeas{x_0}(\rho)}
\end{align*}
Although having the same amount of information as $\dkdq{x_1,x_0;y_1,y_0}$, these distributions are generally not the same.
We discuss further implications in Sec. \ref{sec: markovian kd-processes} regarding the importance of the specific choice and ordering in which the KD-processes are constructed.

\subsubsection{Relation with process tensor}

As mentioned in the Introduction, another notion of quantum stochastic processes is given by the quantum comb framework, known as process tensors \cite{vacchini2011markovianity,breuer2016nonmarkovian,pollock2018operational,milz2021quantum,giarmatzi2021witnessing,taranto2024characterising}.
The process tensor is a multilinear functional containing the entire component of the quantum process that are not directly accessible to the experimenter, i.e., the initial system-environment state and channels.
In Fig. \ref{fig: open quantum system}, the process tensor corresponds to all the elements enclosed by the dashed box.
Denoting the process tensor by $\mathfrak{T}_{K:0}$, multi-time statistics, such as the LvN-process, can be obtained via
\begin{equation}
\lvn{x_k,\dots,x_0} = \mathfrak{T}_{k:0}\left[\mathcal{A}^{(x_k)},\dots,\mathcal{A}^{(x_k)}\right]\, .
\end{equation}
given the measurement instruments $(\mathcal{J}_K,\dots,\mathcal{J}_0)$.
It is then clear that the KD-process is a projection of the process tensor with KD version of the instruments:
\begin{eqnarray}
& \dkdq{\mathbf{x}_{K:0};\mathbf{y}_{K:0}} = \mathfrak{T}_{K:0}\left[\overleftrightarrow{\mathcal{C}}^{(x_K;y_K)},\dots,\overleftrightarrow{\mathcal{C}}^{(x_0;y_0)}\right]\, ,\nonumber \\
& \lkdq{\mathbf{x}_{K:0}} =  \mathfrak{T}_{K:0}\left[\overleftarrow{\mathcal{A}}^{(x_K)},\dots,\overleftarrow{\mathcal{A}}^{(x_0)}\right]\, .
\end{eqnarray}

Process tensors, acting as a notion of quantum stochastic processes, generalize the positivity (of probability distributions) and satisfaction of Kolmogorov consistency conditions of classical stochastic processes, into complete positivity (of maps in Hilbert space) and satisfaction of Kolmogorov extension theorem \cite{milz2020kolmogorov,milz2021quantum}, respectively.
These generalizations are due to the use of the quantum combs framework, a higher-order treatment of quantum operations in Hilbert space, and marks a departure from the probability theory framework used in describing classical stochastic processes.
As a result, the classicality or nonclassicality of process tensors \cite{milz2020when} is treated differently from those presented in this work. 
It is possible to map process tensors from its Hilbert space representation into a KD representation using frames \cite{schmid2024kirkwood} and study their relation to doubled and singled KD-processes. 
As this works focuses on the statistical description of quantum stochastic processes (formalism (i) in Introduction), we leave these as future work, where we believe that it can benefit from a dedicated study.

\subsubsection{Relation with quantum state over time}

Another formalism, similar to the process tensor, is known as spatiotemporal quantum mechanics, where the spatial density operators are generalized to spatiotemporal density operators, which can generally be non-Hermitian and even nonnormal \cite{leifer2013towards,fullwood2022quantum,lie2024quantum,lie2025multipartite,milekhin2025observable,Guo2026Spacetime,jia2026unified,diaz2026unifying}. 
The temporal KD distribution is obtained from the temporal state via Born rule with different temporal states gives different KD distributions, such as left, right, mixed-brach, and doubled~\cite{jia2026unified}.
In the closed system case, a typical example is the so-called {\it quantum state over time} (QSOT)  that has been gaining interest in recent times \cite{leifer2013towards,fullwood2022quantum,lie2024quantum,lie2025multipartite,jia2026unified}.
We briefly review them and show its connection.

Given a quantum process with an initial state $\rho_0$ undergoing $K$-chain of quantum channels $\bm{\mathcal{E}} \equiv (\mathcal{E}_{K},\dots,\mathcal{E}_2,\mathcal{E}_1)$, the multipartite quantum state over time is given by
\begin{equation}
\bm{\mathcal{E}} \star \rho_0 = \mathcal{E}_K\star (\mathcal{E}_{K-1}\star(\dots \star(\mathcal{E}_1\star \rho_0)))\, ,
\end{equation}
where the $\star$-product, also known as link product or spatiotemporal product, is a binary operation such that the marginals of the QSOT is consistent with the appropriate truncated QSOT. 
For example, in a 1-chain QSOT, the density operator at each time can be obtained by taking the marginals:
\begin{equation}
\text{Tr}_{\mathcal{H}_{1}}[\bm{\mathcal{E}}\star\rho_0] = \rho_0 \quad \text{and}\quad \text{Tr}_{\mathcal{H}_{0}}[\bm{\mathcal{E}}\star\rho_0] = \rho_1 \equiv \mathcal{E}_1(\rho_0)\, ,
\end{equation}
where $\mathcal{H}_0,\mathcal{H}_1$ are the Hilbert space associated to the quantum state $\rho_0,\rho_1$, respectively.
This is akin to the Kolmogorov consistency condition of the classical stochastic process but at the level of quantum state.
The choice of $\star$-product is not unique and several constructions have been proposed with the purpose of formulating quantum Bayesian inference, for example, the $\star_{\text{LS}}$-product by Leifer and Spekkens \cite{leifer2013towards}, and $\star_{\text{FP}}$-product by Fullwood and Parzygnat \cite{fullwood2022quantum,lie2024quantum}.
It has been shown that the multipartite QSOT is also related to KD distribution, and also the singled KD-process by extension. 
More specifically,
\begin{align}
\lkdq{x_K,\dots,x_0} & = \text{Tr}\big[(\Pi^{(x_0)}\otimes \Pi^{(x_1)}\otimes\dots \nonumber \\ 
& \qquad \dots \otimes \Pi^{(x_K)}) \bm{\mathcal{E}}\star_{\text{L}}\rho_0\big]
\end{align}
where $\mathcal{E}\star_{\text{L}}\rho = (\rho\otimes \one_B)\mathfrak{J}[\mathcal{E}]$ with $\mathfrak{J}[\mathcal{E}] = \sum_{i,j}|i\rangle\langle j|_A \otimes \mathcal{E}[|j\rangle\langle i|]_B$ is the Jamio\l{}kowski matrix of the quantum channel $\mathcal{E}:\mathcal{H}_A\to \mathcal{H}_B$.
Similar relations can be obtained if $\star_{\text{R}}$ or $\star_{\text{FP}}$ are used instead, but the latter will return the Margenau-Hill quasiprobability distribution.

It is unclear at this moment how the doubled KD-process is related to the multipartite QSOT.
Additionally, there are still many other spatiotemporal formalisms, such as quantum-classical games \cite{gutoski2007toward}, process matrices \cite{oreshkov2012quantum}, etc., that we believe are also closely related to KD-processes. 
These require a dedicated and separate examination that we leave for future work.

%%%%%%%%%%%%%%%%%%%%%%%%%%%%%%%%%%%%%%%%%%%%%%%%%%%%%%%%%%%%%%%%%%%%%%%%%%%%%%%%%%%%

\section{Quantum dynamics with classical KD-processes}\label{sec: classical kd-processes}

In this section, we discuss the family of quantum dynamics that have been regarded as classical under the LvN-process construction and show that they are correctly characterized as classical under the KD-process formalism, too.
This equivalence should hold since they share the same conditions albeit the underlying distribution may be different. 
In particular, Refs.~\cite{smirne2019coherence,milz2020when} have shown that there is a strong connection between the absence of quantum coherence with producing classical statistics.
In the Markovian setting (closed quantum system), this family of dynamics is known as {\it non-coherence-generating-and-detecting} (NCGD) dynamics.
On the other hand, in the non-Markovian case (open quantum system), the multitime statistics is dependent on the interplay between coherence in the system and system-environment correlations.
In this case, it has been shown that {\it non-discord-generating-and-detecting} (NDGD) dynamics will lead to a classical process.
Interestingly, in the non-Markovian scenario, it is shown that there exists dynamics that never exhibits coherence in the system at any time yet it leads to nonclassical statistics despite strong argument that it is classical \cite{milz2020when}. 
In the following, we demonstrate that these dynamics are indeed classical under KD-process and resolve the apparent inconsistency.

%%%%%%%%%%%%%%%%%%%%%%%%%%%%%%%%%%%%%%%%%%
\subsection{Non-coherence-generating-and-detecting dynamics}\label{subsec: NCGD dynamics}

In a closed quantum system, we say that the set of maps $\{\Lambda_{t_j,t_{j-1}}\}$ is NCGD with respect to the basis $\{|x\rangle\} $ if it satisfies
\begin{align}
& \Delta_{t_{j+1}} \circ \Lambda_{t_{j+1},t_j} \circ \Delta_{t_{j}} \circ \Lambda_{t_j,t_{j-1}} \circ \Delta_{t_{j-1}} \nonumber \\
& =\Delta_{t_{j+1}} \circ \Lambda_{t_{j+1},t_j} \circ \mathcal{I}_{t_{j}} \circ \Lambda_{t_j,t_{j-1}} \circ \Delta_{t_{j-1}} \label{eq: NCGD dynamics def}
\end{align}
for all time $j\leq K$, where $\Delta_{t_j}[\bullet] = \sum_{x_{j}}\mathcal{P}^{(x_j)}[\bullet]$ is the completely dephasing map and $\mathcal{I}_{t_j}$ is the identity map at time $t_j$.
The idea here is that when no coherence is present, then the act of performing no measurement should be the same as performing the measurements and averaging over the outcomes.
In fact, the above also generalizes for the scenario where coherence is created but is not detectable by the measurement in the classical basis at the next time step.

\begin{definition}[NCGD dynamics]\label{def: NCGD dynamics}
A quantum process $(\rho_{t_0},\{\Lambda_{t_j,t_{j-1}}\})$ in a closed quantum system is said to have an NCGD dynamics if it has the following components:
\begin{itemize}
\item an initial system state $\rho_{t_0}$ that is diagonal in the classical basis $\{|x\rangle\}$,
\item a set of propagators $\{\Lambda_{t_j,t_{j-1}}\}_{j=1}^K$ that are NCGD in $\{|x\rangle\}$ following Eq. \eqref{eq: NCGD dynamics def}, and
\item all measurements in the classical basis $\{|x\rangle\}$.
\end{itemize}
\end{definition}

It has been shown in \cite{smirne2019coherence,milz2020when} that the LvN-process $\{\lvn{x_k,\dots,x_0}\}_{k\leq K}$ corresponding to the family of NCGD dynamics is classical and Markovian.
Moreover, the connection between classicality and NCGD dynamics are one-to-one in the sense that any classical Markovian statistics can be reproduced by constructing an NCGD set.

Under the KD-process formalism, it is then natural to use the singled KD-process as the counterpart to the LvN-process since we are focusing on the distribution over a single measurement basis at each time.
We demonstrate the same connection between classicality and NCGD dynamics using KD-processes:

\begin{theorem}\label{thm: classical NCGD KD process}
The singled KD-process corresponding to a quantum process with NCGD dynamics (Def. \ref{def: NCGD dynamics}) is classical and Markovian. Moreover, they coincide exactly with the LvN-process.
\end{theorem}

The proof of this theorem is detailed in Appendix \ref{SM: NCGD and NDGD classicallity proofs}.
Interestingly, in the proofs it was found that consecutive two-time conditional distributions between KD and LvN coincide, i.e., $\lkdq{x_k|x_{k-1}} = \lvn{x_k|x_{k-1}}$.
This is expected as their conditions are exactly the same for classical and Markovian processes. 
As a result, the one-to-one connection between classicality and NCGD dynamics is also applicable under KD-process.
This result demonstrates the faithfulness of KD-process in characterizing the class of quantum dynamics that are known to have a classical and Markovian statistics.
We now look into classical dynamics in general non-Markovian scenario. 

\subsection{Non-discord-generating-and-detecting dynamics}\label{subsec: NDGD dynamics}

In the non-Markovian case, the role of coherence has a more subtle relationship in producing classical statistics. 
This is because the system's coherence can be stored by the environment and depending on the system-environment interactions, nonclassical statistics can emerge even though the system never exhibits coherence.
Nonetheless, a class of non-Markovian dynamics has been identified that results in classical statistics.
In particular, Ref. \cite{milz2020when} proposes a similar treatment from the previous subsection into the dilated form of the system-environment dynamics, hence, non-Markovian processes can appear Markovian and can be treated more easily.

It was observed that states with zero discord, that is, states with no coherence in the system and no nonclassical correlations between the system and environment, will display classical statistics.
More specifically, states with zero discord with respect to $\{|x\rangle\}$ are those than can be expressed as
\begin{equation}
\eta^{\text{SE}} = \sum_{x}p_x \Pi^{(x)} \otimes \varphi^{x}\, ,
\end{equation}
where $p_x$ is a probability that sums to one over $x$ and $\{\varphi^x\}$ is a set of environment states.
However, this is a strong condition where it is sufficient but not necessary for classicality. 
Similar to the previous subsection, classicality can also emerge when the measurements do not detect coherences or nonclassical correlations at any time.
This allows for the identification of NDGD maps, where a system-environment CPTP maps $\{\Gamma_{t_j,t_{j-1}}\}$ are NDGD with respect to $\{|x\rangle\}$ if it satisfies
\begin{align}
& \Delta_{t_{j+1}} \circ \Gamma_{t_{j+1},t_j} \circ \Delta_{t_j} \circ \Gamma_{t_j,t_{j-1}}\circ \Delta_{t_{j-1}} \nonumber \\
& = \Delta_{t_{j+1}} \circ \Gamma_{t_{j+1},t_j} \circ \mathcal{I}_{t_j} \circ \Gamma_{t_j,t_{j-1}}\circ \Delta_{t_{j-1}} \label{eq: NDGD maps def}
\end{align}
where $\Delta_{t_j}$ ony acts on the system. 
This generalizes NCGD maps discussed in Eq. \eqref{eq: NCGD dynamics def} and provides the extension of Definition \ref{def: NCGD dynamics} as follows.

\begin{definition}[NDGD dynamics]\label{def: NDGD dynamics}
A quantum process $(\eta^{\text{SE}}_{t_0}, \{\Gamma_{t_j,t_{j-1}}\})$ in an open quantum system is said to have an NDGD dynamics if it has the following components:
\begin{itemize}
\item an initial system-environment state $\eta^{\text{SE}}_{t_0}$ with zero-discord with respect to $\{|x\rangle\}$,
\item a set of system-environment propagators $\{\Gamma_{t_j,t_{j-1}}\}_{j=1}^K$ that are NDGD as defined in Eq. \eqref{eq: NDGD maps def}, and
\item all measurements of the system in the classical basis $\{|x\rangle\}$.
\end{itemize}
\end{definition}

Analogously to the NCGD case, the LvN-process corresponding to the family of NDGD dynamics is classical and non-Markovian, in general.
However, in contrast to NCGD, there exist classical processes that do not come from an NDGD dynamics.
Under the KD-process, the classicality is also guaranteed for NDGD dynamics.

\begin{theorem}\label{thm: classical NDGD KD process}
The singled KD-process corresponding to quantum process with NDGD dynamics (Def. \ref{def: NDGD dynamics}) is classical and non-Markovian, in general. Moreover, they coincide exactly with the LvN-process.
\end{theorem}

The proof is also detailed in Appendix \ref{SM: NCGD and NDGD classicallity proofs}.

This result, together with Theorem \ref{thm: classical NCGD KD process}, shows the effectiveness of singled KD-processes in characterizing quantum processes that are known to produce classical statistics.
More specifically, processes that are deemed classical by LvN construction will also be classical in the KD construction.
However, as noted previously, in the non-Markovian case, there exist quantum processes that are not NDGD yet could lead to classical statistics.
Interestingly, in such cases we find that the KD-process can return its underlying classical description, whereas the LvN-process characterized them as nonclassical. 
This is shown in Examples \ref{ex: nonclassical incoherent channel}-\ref{ex: K chain hadamard}, and we defer the ensuing discussions in the later sections.

%%%%%%%%%%%%%%%%%%%%%%%%%%%%%%%%%%%%%%%%%%%%%%%%%%%%%%%%%%%%%%%%%%%%%%%%%%%%%%%%%%

\section{Quantum dynamics with Markovian KD-processes}\label{sec: markovian kd-processes}

In the previous Section, we focused on showing the consistency of classifying classical processes under the KD-process formalism.
In this section, we focus on the class of Markovian quantum processes and show when they consistently produce Markovian quantum statistics through the KD-process formalism.

\subsection{Closed quantum processes}

Let us first consider a trivial class of Markovian processes coming from a closed quantum system \cite{chruscinski2022dynamical}.
In this case, the state of the system only depends on the state at previous time so it is clearly Markovian.
This Markovianity is also reflected under the doubled KD-process as follows.

\begin{lemma}\label{lemma: closed system markovian kd-process}
Consider a quantum process $(\rho^{\text{S}}_{t_0}, \{\mathcal{E}_{t_j,t_{j-1}}\})$ in a closed quantum system with doubled KD-process obtained with IC bases $\{|x_k\rangle\}$ and $\{|y_k\rangle\}$, $\langle x_k|y_k\rangle \neq 0$, probed at each time. The corresponding doubled KD-process is Markovian following Proposition \ref{prop: kd-process markovianity} and has a corresponding KD representation with frame and dual frame operators given by
\begin{eqnarray}
F_{x_k,y_k} &=& \Pi^{(y_k)}\Pi^{(x_k)} = |y_k\rangle \langle y_k|x_k\rangle \langle x_k| \\
G_{x_k,y_k} &=& \frac{\Pi^{(x_k)}\Pi^{(y_k)}}{\mathrm{Tr}\left[\Pi^{(x_k)}\Pi^{(y_k)}\right]} = \frac{|x_k\rangle \langle y_k|}{\langle y_k|x_k\rangle}
\end{eqnarray}
respectively.
\end{lemma}

The proof is shown in Appendix \ref{SM: proofs Markovian KD-process}, where we also give a brief review on the frame formalism of KD representations. 

Lemma \ref{lemma: closed system markovian kd-process} has several interesting implications.
Firstly, note that for the Markovianity of the KD-process to hold it requires two orthonormal bases $\{|x\rangle\}$ and $\{|y\rangle\}$ that are complementary and when taken together is IC \cite{schmid2024kirkwood}. 
The informational completeness of the distribution means that at each time $t_k$, the marginals $\dkdq{x_k;y_k}$ can recover the quantum state $\rho^{\text{S}}_{t_k}$. 
In other words, knowing $\dkdq{x_k;y_k}$ is as good as knowing $\rho^{\text{S}}_{t_k}$
However, the specific manner at which the KD-process is constructed in terms of the two bases probing the state appears to be relevant too. 
For example, we can also construct a similar KD distribution with the same two complementary IC bases but both acts on one side, for example, 
\begin{align}
& \lkdq{y_Kx_K,\dots,y_1x_1,y_0x_0} \nonumber \\
& = \text{Tr}\Big[(\lmeas{y_K}\circ\lmeas{x_K})\circ \mathcal{E}_{t_K,t_{K-1}}\circ \dots \nonumber \\
& \qquad \quad \dots \circ \mathcal{E}_{t_1,t_0}\circ(\lmeas{y_0}\circ\lmeas{x_0})(\rho^{S}_{t_0})\Big]\, .
\end{align}
In other words, the above can be thought of as a singled (left) KD-process with two observables at each time (see the extended KD distribution discussed in Sec. \ref{subsec: kd-process generalizations}).
Compared to the above doubled KD-process, these distributions have the same single-time marginals, $\dkdq{x_k;y_k} = \lkdq{y_k,x_k}$, but the full distributions are generally not the same,
\begin{align}
\dkdq{\mathbf{x}_{K:0};\mathbf{y}_{K:0}} \neq \lkdq{x_Ky_K,\dots,x_0,y_0}\, .
\end{align}
More importantly, for the same closed quantum process in Lemma \ref{lemma: closed system markovian kd-process}, the KD distribution $\lkdq{x_Ky_K,\dots,x_0y_0}$ is not Markovian in general.
Hence, this points to the importance of the specific construction that the doubled KD-process has, where the measurement bases are acted on both sides of the state. 

Secondly, although the doubled KD-process is developed independently of the KD representation \cite{schmid2024kirkwood,burkat2026classification}, we found an interesting and strong connection between them.
The KD representation is an alternative representation of elements in quantum theory (states, channels, and effects) from the standard Hilbert space representation into some distributions over some phase space.
The formalism is based on the more general {\it frame representation} \cite{ferrie2008frame,ferrie2009framed}, which also includes the (real-valued) quasiprobability representation, such as the discrete Wigner representation \cite{gross2006hudson}. 
The fact that the doubled KD-process has a correspondence with a KD representation provides a stochastic trajectory interpretation to the latter as shown in Fig. \ref{fig: dKD-process trajectories}.

Note that Markovianity in quantum theory is canonically formulated at the level of quantum states and not the observable statistics as seen in classical stochastic processes. 
Bridging this using the KD framework means that the singled KD-process is generally not sufficient to reveal the Markovianity even for a closed quantum process.
This is because the statistics over a single observable of an (complete) orthonormal basis is clearly not sufficient to reconstruct the quantum state [e.g., Eq. \eqref{eq: state reconstruction}] at the corresponding time.
Hence, as Lemma \ref{lemma: closed system markovian kd-process} has shown, we require at least two observables that form a basis for the space of bounded linear operators $\mathcal{B}(\mathcal{H})$, allowing state information to be stored faithfully in $(x_k;y_k)$.
Although the singled KD-process of a closed quantum process is not Markovian in general, we find that it is Markovian for a unitary quantum process.

\begin{lemma}\label{lemma: pure process markovian kd-process}
Consider a quantum process with initial pure state and unitary evolutions, $(|\psi_0\rangle\langle \psi_0|, \{\mathcal{U}_{t_j,t_{j-1}}\})$, in a closed system. The corresponding singled KD-process with projective measurement basis $\{|x_k\rangle\}$ is Markovian.
\end{lemma}

The proof is also shown in Appendix \ref{SM: proofs Markovian KD-process}. 
Note that when the initial state is mixed, or the evolutions are non-unitary, or the measurements are non-projective, then the Markovianity of the corresponding singled KD-process no longer holds in general, but could still occur for a specific choice of processes.
This is similar to the classical case, where mixture of Markovian stochastic processes usually becomes non-Markovian. 

\subsection{Open quantum processes}

In open quantum systems, the definition of Markovianity and its characterization becomes non-trivial and inconsistent especially in the multi-time setting.
For instance, a once widely believed understanding of Markovian quantum evolution is based on the CP divisibility \cite{chruscinski2022dynamical} of the dynamical maps on the system, $\{\Lambda_{t}\}_{t\geq 0}$.
That is, there exists a CPTP intermediate propagator $V_{t,s}$ for all $t \geq s \geq 0$, where $\Lambda_{t}= V_{t,s}\Lambda_{s}$. 
However, this has been shown to be a necessary but not sufficient condition for Markovianity in the multi-time case \cite{milz2019completely}.
Moreover, this notion of Markovianity is not fully compatible with the notion of Markovianity in classical stochastic processes where it is shown through satisfying the conditions in Eq. \eqref{eq: classical markov condition}.
Hence, we consider a notion of quantum Markovianity that is more relevant in the theory of stochastic processes, namely, {\it quantum regression formula} (QRF) \cite{breuer2007theory,li2018concepts}.

\begin{definition}[Quantum Regression Formula]\label{def: quantum regression formula}
An open quantum process $(\eta^{\text{SE}}_{t_0},\{\mathcal{U}_{t_j,t_{j-1}}\}_{j=1}^K)$ with $\eta^{\text{SE}}_{t_0} = \rho^{\text{S}}_{t_0}\otimes \sigma^{\text{E}}_{t_0}$ satisfies the quantum regression formula if and only if for any two sets of system operators $\{A_0,A_1,\dots,A_K\}$ and $\{B_0,B_1,\dots,B_K\}$ at times $t_0\leq t_1\leq \dots \leq t_K$ the multitime correlation function satisfies
\begin{align}
& \tr{(\mathcal{C}_{K}\otimes \mathcal{I}^\text{E})\circ \mathcal{U}_{t_K,t_{K-1}} \circ \dots \circ \mathcal{U}_{t_1,t_0} \circ (\mathcal{C}_{0}\otimes \mathcal{I}^\text{E})[\eta^{\text{SE}}_{t_0}]} \nonumber \\
& = \tr{\mathcal{C}_{K} \circ \tilde{\mathcal{E}}_{t_K,t_{K-1}} \circ \dots \circ \tilde{\mathcal{E}}_{t_1,t_0} \circ \mathcal{C}_{0}[\rho^{\text{S}}_{t_0}]}\, , \label{eq: quantum regression formula}
\end{align}
where $\mathcal{C}_k(\bullet) = A_k\bullet B_k$, and $\tilde{\mathcal{E}}_{t_k,t_0}[\bullet] = \text{Tr}_{E}\left[\mathcal{U}_{t_k,t_0}(\bullet \otimes \sigma^{\text{E}}_{t_0})\right]$ is the reduced dynamical map.
In other words, the correlation function can be computed in terms of the reduced dynamics $(\rho^\text{S}_{t_0},\{\tilde{\mathcal{E}}_{t_j,t_{j-1}}\}_{j=1}^K)$ of the system alone. 
\end{definition}

Note that the LHS of Eq. \eqref{eq: quantum regression formula} is equal to 
\begin{equation}
\langle B_0(t_0)B_1(t_1)\dots B_K(t_k)A_K(t_k)\dots A_1(t_1)A_0(t_0)\rangle_{\text{SE}}\, ,
\end{equation}
where $A_j(t_j) = \mathcal{U}^\dagger_{t_j,t}[A_j\otimes \one_{\text{E}}]$ is the system operator in Heisenberg picture (similarly for $B_j(t_j)$).
This notion of Markovianity generalizes the classical regression formula, where a classical stochastic process $P(x_K,\dots,x_0)$ is Markovian if and only if 
\begin{align}
& \langle A_K(t_K)A_{K-1}(t_{K-1})\dots A_1(t_1)A_0(t_0)\rangle \nonumber \\
& = \sum_{x_K,\dots,x_0}a_K(x_K)a_{K-1}(x_{K-1})\dots a_1(x_1)a_0(x_0)  \nonumber \\
& \qquad \times P(x_K|x_{K-1})P(x_{K-1}|x_{K-2})\dots P(x_1|x_0)P(x_0) \label{eq: classical regression formula}
\end{align}
for any set of observables $\{A_0(t_0),\dots,A_K(t_K)\}$.
Quantum processes with Born-Markov approximation has been shown to satisfy QRF, and recent works have also shown the validity of QRF beyond the Born-Markov approximation \cite{lonigro2022quantum,lonigro2022quantumregression}.

Using doubled KD-processes, we obtain the Markovianity of quantum stochastic processes of an open quantum system. 

\begin{theorem}\label{thm: markovian kd-process}
Given an open quantum process obeying quantum regression formula (Definition \ref{def: quantum regression formula}), the corresponding doubled KD-process with informationally complete bases is Markovian. Consequently, the doubled KD-process can be written in a Markov chain form:
\begin{align}
& \dkdq{\mathbf{x}_{K:0};\mathbf{y}_{K:0}} = \dkdq{x_K;y_K|x_{K-1};y_{K-1}}\times \dots \nonumber \\
& \quad \dots \times \dkdq{x_1;y_1|x_{0};y_0} \dkdq{x_0;y_0}\, .
\end{align}
\end{theorem}

\begin{proof}
We can express the observables in terms of their spectral decomposition, $A_k = \sum_{x_k}a_k(x_{k})\Pi^{(x_k)}$ and $B_k = \sum_{y_k} b_k(y_k)\Pi^{(y_k)}$.
Then, observe that $A_k\bullet B_k = \sum_{x_k,y_k}a_k(x_k)b_k(y_k)\dmeas{x_k;y_k}(\bullet)$.
From here, the Markov decomposition of the doubled KD-process for quantum process with QRF follows immediately from the relation in Eq. \eqref{eq: quantum regression formula} and following the steps in the proof for Lemma \ref{lemma: closed system markovian kd-process} (see Appendix \ref{SM: proofs Markovian KD-process}).
\end{proof}

Before providing any additional remarks, we look at the converse and state the following Corollary in conjunction with the above Theorem.

\begin{corollary}
Suppose an open quantum process has a Markovian doubled KD-process. This implies that the open quantum process has a quantum regression formula and the doubled KD-process allows for the reconstruction of the reduced propagators via KD representation. 
\end{corollary}

\begin{proof}
Since the doubled KD-process has a Markovian form, we know from Lemma \ref{lemma: closed system markovian kd-process} that there is a corresponding KD representation. 
Using the construction in Eq. \eqref{eq: frame channel reconstruction}, the reduced QRF dynamics can be obtained.
\end{proof}

Theorem \ref{thm: markovian kd-process} grants us with a direct generalization of the classical regression formula in Eq. \eqref{eq: classical regression formula} with the doubled KD-process:
\begin{align}
& \langle B_0(t_0)B_1(t_1)\dots B_K(t_k)A_K(t_k)\dots A_1(t_1)A_0(t_0)\rangle_{\text{SE}} \nonumber \\
&= \sum_{\substack{x_K,\dots,x_0\\y_K,\dots,y_0}} a_K(x_K)\dots a_0(x_0)b_K(y_K)\dots b_0(y_0) \nonumber \\
& \qquad \times \dkdq{x_K;y_K|x_{K-1};y_{K-1}}\times \dots \nonumber \\
& \qquad  \quad \dots \times \dkdq{x_1;y_1|x_{0};y_0} \dkdq{x_0;y_0}\, .
\end{align}
Together with the results and connections shown in this section, it is evident that the doubled KD-process provides a complete description as a quantum stochastic process and its Markovianity.

\begin{figure}[!htb]
\centering
\includegraphics[width=1\linewidth]{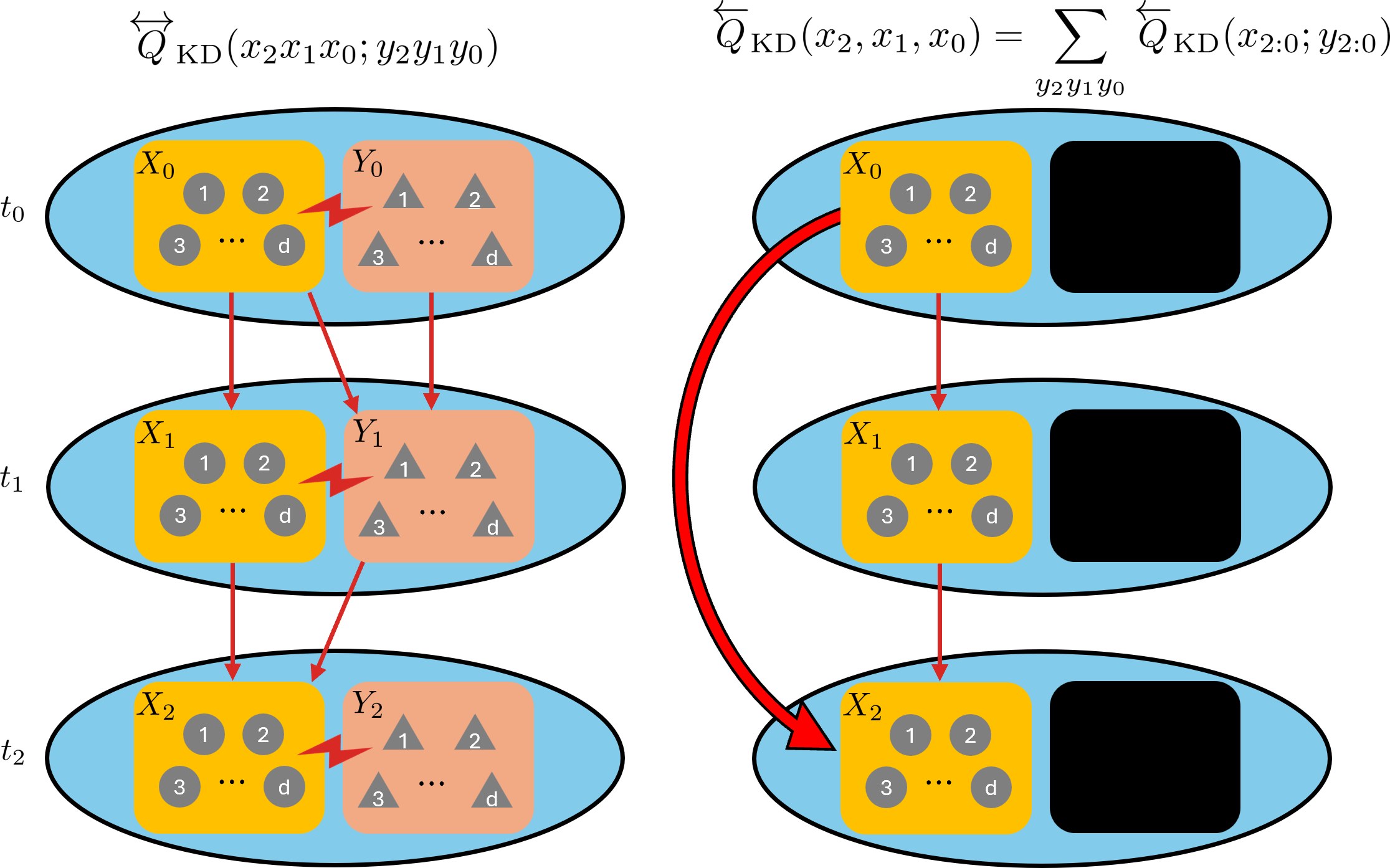}
\caption{\justifying{
Given a Markovian quantum process with Markovian doubled KD-process, the singled KD-process can appear non-Markovian due to the lack of complete information from ignoring/neglecting outputs in the phase space.}}
\label{fig: KD-process appear non-Markovian}
\end{figure}

Similar to the closed system case, the results in this section are not applicable to singled KD-processes in general. 
That is, processes that are generally regarded as Markovian (closed system or those satisfying QRF), and hence have a Markovian doubled KD-process, will generally have a singled KD-process that is non-Markovian.
This is partly due to the measurements over the single basis is non-IC, which makes it appear non-Markovian (see Fig. \ref{fig: KD-process appear non-Markovian}). 
This mirrors the findings in \cite{tabanera2025purely} where memory effects can emerge from incomplete measurements.
However, as we have discussed previously, this may also be due to the lack of ``probing" on both the left and right sides of the operator. 

Nevertheless, it is still worthwhile to use singled KD-processes as description of quantum stochastic processes when only a single measurement basis is concerned.
As we show in the previous section, we know of the existence of processes yielding classical Markovian and non-Markovian singled KD-processes.
In the nonclassical case, quantum and Markovian singled KD-process can be obtained from a unitary quantum process (Lemma \ref{lemma: pure process markovian kd-process}).
Moreover, most processes would yield a quantum and non-Markovian singled KD-process. 
In the following, we show explicitly examples of the four different types of singled KD-process.

%%%%%%%%%%%%%%%%%%%%%%%%%%%%%%%%%%%%%%%%%%%%%%%%%%%%%%%%%%%%%%%%%%%%%%%%%%%%%%%%%%

\section{Examples}\label{sec: examples}

In this section, we show examples of quantum stochastic process corresponding to different quantum dynamics with measurements at intermediate times. 
We contrast the difference between the two statistical descriptions of quantum stochastic processes, namely, LvN-processes and singled KD-processes.

\begin{example}[Replacement channel]\label{ex: replacement channel}
Consider the following circuit with state going through series of replacement channels:
\begin{center}
\begin{quantikz}
\inputD[style={fill=yellow}]{\rho_{0}} \slice{$x_0$} & \gate{\mathcal{R}_1} \slice{$x_1$} & \quad \dots \quad \slice{$x_{K-1}$} & \gate{\mathcal{R}_{K-1}} \slice{$x_K$} & 
\end{quantikz}
\end{center}
We denote $\mathcal{R}_k$ as the replacement channel at time $t_k$ defined as
\begin{equation}
\mathcal{R}_k(\bullet) = \tr{\bullet}\omega_k
\end{equation}
where $\omega_k$ is a (normalized) quantum state.
This is a completely memoryless process as it completely erases the input state and outputs a fixed state at each time.
The corresponding singled KD-process is given by
\begin{align}
& \lkdq{x_K,\dots,x_0} \nonumber \\
& = P(x_K|\omega_{K})\dots P(x_2|\omega_2)P(x_1|\omega_1)P(x_0|\rho_0)
\end{align}
where $P(x_k|\omega_k) = \tr{\Pi^{(x_k)}\omega_k} \geq 0$.
The memoryless aspect of the process is clearly reflected by the Markovianity of the KD-process.
The classicality of the process is also obvious, and so it is easy to check that the corresponding LvN-process is exactly the same as the KD-process.
\end{example}

\begin{example}[Entanglement-breaking channel]\label{ex: entanglement breaking channel}
We consider the following quantum process with the {\it entanglement-breaking channels} (also known as measure-and-prepare channels) \cite{horodecki2003entanglement}:
\begin{center}
\begin{quantikz}
\inputD[style={fill=yellow}]{\rho_{0}} \slice{$x_0$} & \gate{\mathcal{E}} \slice{$x_1$} & \quad \ldots \quad \slice{$x_{K-1}$} & \gate{\mathcal{E}} \slice{$x_K$} &
\end{quantikz}
\end{center}
with the channels given by
\begin{equation}
\mathcal{E}(\bullet) = \sum_{i=1}^m\tr{E^{(i)}\bullet}\omega_i
\end{equation}
where $\{E^{(i)}\}_{i=1}^m$ is a POVM and $\{\omega_i\}$ is a set of quantum states. 
Furthermore, we consider measurements being the generalized instruments $\{\mathcal{J}_0,\dots,\mathcal{J}_K\}$, with $\mathcal{J}_k = \{\mathcal{A}^{(x_k)}\}$.
We used the same notation as presented in Sec. \ref{subsec: kd-process generalizations}.
The entanglement-breaking channels have a simple structure -- it measures the input state and replaces it with another output state that can be tracked with a classical label. 
Hence, they are treated like a classical channel, and becomes the basis in developing resource theories and characterizing memory effects in quantum devices. 
Recently, however, it was shown that this treatment may not be entirely fair and it was argued that these channels are a quantum memory resource \cite{vieira2025entanglement}.
Here, we provide our perspective using the quantum stochastic process formalism. 

Let us first discuss the stochastic process under the LvN-process construction, in which the distribution for $K+1$ times is given by
\begin{align}
& \lvn{x_K,\dots,x_0} \nonumber \\
& = \sum_{i_{K},\dots,i_1}^m P(x_K|\omega_{i_{K}})\lvn{i_K,x_{K-1}|\omega_{i_{K-1}}} \nonumber \\
& \qquad \times  \dots \times \lvn{i_2,x_1|\omega_{i_{1}}}\lvn{i_1,x_0\rho_0}\, ,
\end{align}
where $\lvn{i_{k+1},x_k|\omega_{i_{k}}} = \tr{E^{(i_{k+1})}\mathcal{M}^{(x_k)}(\omega_{i_{k}})}$ and $P(x_K|\omega_{i_K}) = \tr{\mathcal{M}^{(x_K)}(\omega_{i_{K-1}})}$.
We can see that the distribution appears to be Markovian if we have access to the index $\{i_k\}_{i_k=1}^m$ at each time, which can be regarded as the hidden or internal states of the process.
Hence, this is equivalent to a hidden Markov model and the cost to realize the above distribution is associated with the memory to store the internal states. 
However, notice that in general $\sum_{x_k}\lvn{i_{k+1},x_k|\omega_{i_{k}}} \neq P(i_{k+1}|\omega_{i_k}) \equiv \tr{E^{(i_{k+1})} \omega_{i_k}}$ so one can conclude that this process require a quantum memory resource to capture the nonclassical temporal correlations. 
This is in agreement with Ref. \cite{vieira2025entanglement}, although they benchmark the need to characterize a quantum memory using the notion of {\it deterministic complexity}, which looks at the dimension of the model generating the output sequence.

We now look at the singled KD-process which reads
\begin{align}
& \lkdq{x_K,\dots,x_0} \nonumber \\
& = \sum_{i_{K},\dots,i_1}^m P(x_K|\omega_{i_{K}})\lkdq{i_K,x_{K-1}|\omega_{i_{K-1}}} \nonumber \\
& \qquad \times  \dots \times \lkdq{i_2,x_1|\omega_{i_{1}}}\lkdq{i_1,x_0|\rho_0}\, ,
\end{align}
where
\begin{align}
\lkdq{i_{k+1},x_k|\omega_{i_k}} = \tr{E^{(i_{k+1})} {M^{(x_k)}}^\dagger M^{(x_k)} \omega_{i_k}}\, .
\end{align}
The structure of the process is similar to the LvN case, but with transition matrices that are quasiprobabilistic.
Hence, similar to LvN, the KD-process also regards this process as nonclassical.
In fact, the KD-process reveals a structure of a hidden quantum Markov model, which is a quantum model of interest in recent years with wide range of applications \cite{monras2010hidden,fanizza2024quantum,onggadinata2026ideal}.
The additional cost to simulate the quantum memory resource can be evaluated using the method presented in Sec. \ref{sec: classical simulation}.
\end{example}

Thus far, we have seen processes where both the LvN and KD-process yield the same characterization of the quantum process, in terms of classical/quantum and Markovian/non-Markovian.
We now look at example of processes where they diverge and show that KD-process is capable of revealing the underlying classical statistics when applicable.

\begin{example}[``Nonclassical" incoherent process]\label{ex: nonclassical incoherent channel}
We consider the example presented in Appendix D of \cite{milz2020when}, where the process does not display coherence at all times, yet may appear as ``nonclassical" (see Fig. \ref{fig: nonclassical incoherent channel}).
It is a two-time process with the initial system-environment state given by the Bell state $\varphi^+ = |\varphi^+\rangle \langle \varphi^+|$, $|\varphi^+\rangle = \frac{1}{\sqrt{2}}(|00\rangle + |11\rangle)$, computational basis measurement at $\{t_0,t_1\}$, and CPTP map $\mathcal{E}_{t_1,t_0}$ defined as
\begin{align}
\mathcal{E}_{t_1,t_0}(\bullet) = \tr{\varphi^+ \bullet}|0\rangle\langle 0| + \tr{(\one-\varphi^+)\bullet}|1\rangle\langle 1|\, 
\end{align}
with the output state only defined for the system. 

\begin{figure}[!htb]
\centering
\includegraphics[width=0.5\linewidth]{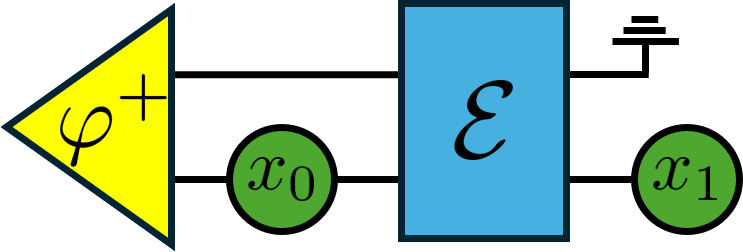}
\caption{\justifying{
Process that does not display coherences at all times yet being characterize as nonclassical by LvN-process.
}}
\label{fig: nonclassical incoherent channel}
\end{figure}
\end{example}

Computing the LvN-process, we find that
\begin{align}
 \lvn{x_1,x_0} = \begin{bNiceMatrix}[first-row]
 00 & 01 & 10 & 11 \\ \frac{1}{4} & \frac{1}{4} & \frac{1}{4} & \frac{1}{4}
\end{bNiceMatrix}\, , \nonumber \\
P(x_0) = \begin{bNiceMatrix}[first-row] 0 & 1 \\ \frac{1}{2} & \frac{1}{2} 
\end{bNiceMatrix},\quad \text{and} \quad  P(x_1) = \begin{bNiceMatrix}[first-row] 0 & 1 \\ 1 & 0 \end{bNiceMatrix}\, , \label{eq: example incoherent channels marginals}
\end{align}
where we explicitly show the outcomes in blue above its corresponding probabilities. We can see that $\sum_{x_0}\lvn{x_1,x_0} \neq P(x_1)$, and so this process appears nonclassical. However, in this sequence the system state is always diagonal in the computational basis and so we should expect that it should yield classical statistics. 
The classicality is also argued in Ref. \cite{milz2020when}.

We show that this classification can be resolved by the KD-process.
More specifically, the corresponding singled KD-process reads
\begin{equation}
\lkdq{x_1,x_0} = \begin{bNiceMatrix}[first-row]
 00 & 01 & 10 & 11 \\ \frac{1}{2} & \frac{1}{2} & 0 & 0
\end{bNiceMatrix}\, .
\end{equation}
The KD-process is positive and marginalizes properly to the distributions in Eq. \eqref{eq: example incoherent channels marginals}.
Hence, the classicality and its corresponding statistics are made transparent by the KD-process.

\begin{example}[$K$-chain Hadamard]\label{ex: K chain hadamard}
We now look at a seemingly simple process but nevertheless can exhibit very interesting quantum dynamical properties.
Consider the following circuit with completely mixed initial state and chain of $K$ Hadamard gates in a qubit system:
\begin{center}
\begin{quantikz}
\inputD[style={fill=yellow}]{\one/2} \slice{$x_0$} & \gate{H} \slice{$x_1$}  & \gate{H} \slice{$x_2$} & \quad \ldots \quad \slice{$x_{K-1}$} &  \gate{H} \slice{$x_K$} &
\end{quantikz}
\end{center}
We also consider an initial state of maximally mixed state so any feature of the process is due to the sequence of evolution maps.

Let us first look at the $K=2$ case, which we can immediately infer that $H\Pi^{(x_1)}H = \Pi^{(y_1)}$, where $\Pi^{(y)} = |y\rangle \langle y|$ is the projector in the complementary basis $\{|y\rangle\}$. 
More explicitly, for qubit system ($d=2$), $\{|x\rangle\} \equiv \{|0\rangle,|1\rangle\}$ and $\{|y\rangle\} \equiv \{|+\rangle,|-\rangle\}$. 
Hence, the above process is equivalent to measuring $x-y-x$ with no evolutions in between.
We first compute the LvN-process:
\begin{align}
& \lvn{x_2,x_1,x_0} = \frac{1}{8}\, , \nonumber \\
& \begin{cases}
\lvn{x_2,x_1} = \begin{bmatrix}
\frac{1}{4} &  \frac{1}{4} &  \frac{1}{4} &  \frac{1}{4} 
\end{bmatrix}\, , \\
\lvn{x_1,x_0} = \begin{bmatrix}
\frac{1}{4} &  \frac{1}{4} &  \frac{1}{4} &  \frac{1}{4} 
\end{bmatrix}\, , \\
\lvn{x_2,x_0} = \begin{bmatrix}
\frac{1}{2} & 0 & 0 & \frac{1}{2} 
\end{bmatrix}\, ,
\end{cases} \nonumber \\
& P(x_0) = P(x_1) = P(x_2) = \frac{1}{2}\, . \label{eq: example hadamard process two-time marginals}
\end{align}
We can see that $\sum_{x_1}\lvn{x_2,x_1,x_0} \neq \lvn{x_2,x_1}$,  violating Kolmogorov consistency condition, and hence is considered as nonclassical by LvN.
This is a reasonable conclusion due to the invasiveness of quantum measurements arising from the non-commutativity of $x$ and $y$-basis measurements. 

Surprisingly, calculating the stochastic process with KD, we find that
\begin{align}
& \lkdq{x_2,x_1,x_0} \nonumber \\
& = \begin{bNiceMatrix}[first-row]
000 & 001 & 010 & 011 & 100 & 101 & 110 & 111 \\ \frac{1}{4} & 0 & \frac{1}{4} & 0 & 0 & \frac{1}{4} & 0 & \frac{1}{4}
\end{bNiceMatrix}\, . \label{eq: example K=2 hadamards distribution}
\end{align}
It is easy to see that the two-time marginals in Eq. \eqref{eq: example hadamard process two-time marginals} can be recovered exactly and the single-time marginals are completely mixed as expected.
This implies that the process is in fact classical because there exists a classical statistics that can emulate the quantum probabilities at any given time (up to $K\leq 2$). 
The underlying classical distribution is exactly produced by the singled KD-process as shown above.

Interestingly, this scenario is equivalent to the concatenated Stern-Gerlach experiments, which is a common case study used in standard quantum mechanics textbooks \cite{nielsen2010quantum} and popular review \cite{milz2021quantum} to demonstrate the nonclassical aspect of quantum measurements and measurement disturbance.
We note that the discussion revolving cascaded Stern-Gerlach experiments are much richer, but here we simply focus on the output statistics.
As we can see, at any single-time the outcomes are completely mixed but it could still contain correlations --- outcomes of $(x_2,x_0)$ are perfectly correlated.
Although the breakdown of Kolmogorov consistency condition for LvN implies for measurement invasiveness, and therefore an existence of temporal correlations, these correlations may be described classically. 
In this case, the distribution in Eq. \eqref{eq: example K=2 hadamards distribution} provides a classical explanation, but note that it is non-Markovian; this should be obvious from the correlation in the $(x_2,x_0)$ outcomes.
This example demonstrates the importance of carefully examining which quantum statistics are really nonclassical or whether they admit a classical explanation. 

Going to higher $K>2$, the KD-processes are no longer positive (classical). For instance, the KD-process for $K=3$ yields
\begin{align}
& \lkdq{x_3,x_2,x_1,x_0} \nonumber \\
& = \begin{bNiceMatrix}[first-row, first-col]
 & 000 & 001 & 010 & 011 & 100 & 101 & 110 & 111 \\
0 & \frac{1}{8} & \frac{1}{8} & \frac{1}{8} & -\frac{1}{8} & \frac{1}{8} & \frac{1}{8} & -\frac{1}{8}& \frac{1}{8} \\
1 & \frac{1}{8} & -\frac{1}{8} & \frac{1}{8} & \frac{1}{8} & -\frac{1}{8} & \frac{1}{8} & \frac{1}{8}& \frac{1}{8}
\end{bNiceMatrix}\, ,
\end{align}
where the $x_3$ outcomes are in red and $(x_2,x_1,x_0)$ outcomes are in blue.
In fact, they are non-Markovian with full Markov order, i.e., any current outcome has dependence that extends to all past outcomes.
Moreover, this process is an instance of {\it stationary processes} \cite{cover1991elements}, where any sequence of length-$L$ processes are the same at any interval:
\begin{equation}
\lkdq{x_{t+L},\dots,x_{t+1},x_t} = \lkdq{x_L,\dots x_1,x_0}
\end{equation}
for all $t$ and $L$ such that $t+L \leq K$.

Using the measures in Sec. \ref{subsec: measures}, we find the non-classicality and non-Markovianity generally doubles itself for every increase of the $K$ by 2 (see Fig. \ref{fig: K hadamard process measures}). 
Note that the measures of non-classicality and non-Markovianity are slightly different and not the same value. 
This can be seen by noticing that
\begin{equation}
\overleftarrow{Q}_{\text{KD}}^{\text{Markov}}(x_K,\dots,x_0) = \frac{1}{2^{K+1}}\, ,
\end{equation}
which is exactly the same as the full LvN-process $\lvn{x_K,\dots,x_0}$.
Hence, the measure of non-Markovianity yields
\begin{equation}
\mathcal{M} = \sum_{x_K,\dots,x_0}\left\vert \lkdq{\mathbf{x}_{K:0}} - \frac{1}{2^{K+1}} \right\vert \approx \mathcal{N}\, .
\end{equation}

\begin{figure}[!htb]
\centering
\includegraphics[width=1\linewidth]{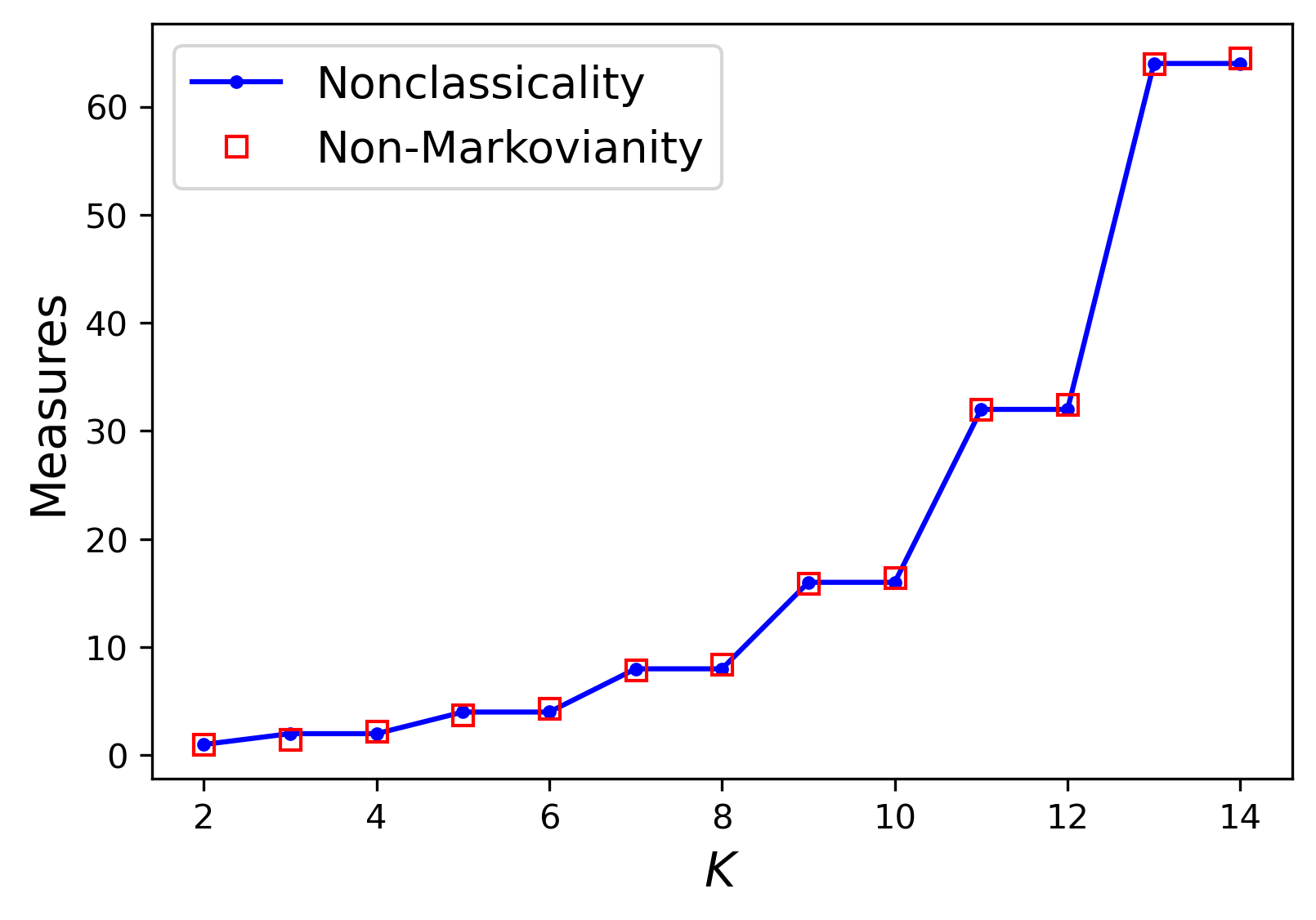}
\caption{\justifying{
Measures of nonclassicality and non-Markovianity of the KD-process of $K$-chain Hadamard.
}}
\label{fig: K hadamard process measures}
\end{figure}
\end{example}

%%%%%%%%%%%%%%%%%%%%%%%%%%%%%%%%%%%%%%%%%%%%%%%%%%%%%%%%%%%%%%%%%%%%%%%%%%%%%%%%%%

\section{Classical simulation of KD-processes}\label{sec: classical simulation}

In this section, we discuss the classical simulation of quantum stochastic processes and its cost. 
Determining which processes can be efficiently simulated is paramount to the understanding of quantum computation advantage \cite{chang2026cost}. 
To this end, we employ the Monte Carlo sampling method for quasiprobabilities developed in \cite{stahlke2014quantum,pashayan2015estimating,burkat2026classification} to the KD-processes introduced in this work. 
We shall first review the sampling approach in general and then discuss its usage for Markovian and non-Markovian KD-processes depending on the goal of the simulation.

In general, the goal is to estimate an expectation value 
\begin{align}
\mathbb{E}\left[\hat{e}(Y)\right] = \sum_{y}\hat{e}(Y=y)\tilde{p}(y)
\end{align}
of an estimator $\hat{e}(Y)$ over some random variable $Y$ with probability distribution $\tilde{p}(y)$.
This expectation value can then be estimated following a Monte Carlo method by randomly sampling the outcomes $y$ according to the probability distribution $\tilde{p}(y)$ and calculating the corresponding values $\hat{e}(y)$.
By performing this task repeatedly, the mean of the estimator over $s$ samples
\begin{align}
\hat{e}^{(s)} = \frac{1}{s}\sum_{i=1}^s \hat{e}(y_i)\,, 
\end{align}
where we denote $y_i$ as the $i$-th outcome of the samples, will converge to the true expectation value $\mathbb{E}[\hat{e}(Y)]$ as $s$ increases.
More specifically, if $\hat{e}(Y)$ is real-valued and has a bound $|\hat{e}(Y)| \leq b$ then the Chernoff-Hoeffding bound \cite{hoeffding1963probability} tells us that
\begin{align}
\text{Pr}\left\{|\hat{e}^{(s)} - \mathbb{E}[\hat{e}(Y)]| \geq \epsilon\right\} \leq 2e^{-s\epsilon^2/2b^2}
\end{align}
where $\epsilon > 0$.
For complex-valued $\hat{e}(Y)$, the right hand side is replaced by $4e^{-s\epsilon^2/4b^2}$ arising from applying the Chernoff-Hoeffding bound twice for the real and imaginary part of the variable while maintaining the additive error of $\epsilon$. 

Setting $\Delta$ as the probability of exceeding the lower bound, we then find that the amount of samples required to approximate within an error $\epsilon$ and successful probability $1-\Delta$ is 
\begin{equation}
s(\epsilon,\Delta) \geq \frac{4b^2}{\epsilon^2}\log\left(\frac{4}{\Delta}\right)\, 
\end{equation}
for the complex-valued estimator case.
This constitutes the {\it sample complexity} of the classical simulation.
The number of samples required for an accurate estimate depends quadratically on the bound of $\hat{e}(Y)$.
If $b$ grows polynomially, then we say that the sample complexity is efficient.
However, the simulation also depends on the complexity of the distribution $\tilde{p}(y)$ at which the samples are being drawn.
In particular, the dimension of the probability distribution $\tilde{p}(y)$ in which a computer/simulator needs to store for the simulation.
We shall refer to this as the {\it space complexity} \cite{crouch2016stochastic,chattopadhyay2022space}.
One can also consider the {\it time complexity} of the simulation, that is, the time required to draw a sample from the distribution and compute the associated estimate $\hat{e}(y)$.
However, in this work, we shall only focus on the sample and space complexity in determining the overall requirement and hardness of the simulation.
Therefore, in this work, we say that a simulation is efficient if both the sample complexity and space complexity is efficient, i.e., they have a polynomial scaling.

In the following, we discuss the application of the Monte Carlo sampling in the context of KD-processes, where there are two possible goals: estimating the full KD-process or only the final Born probability.
We demonstrate the ensuing discussions using singled KD-processes for simplicity but we note that the results are immediately applicable for doubled KD-processes too.

\subsection{Quantum snapshotting: Full KD-process estimation}\label{subsec: simulation full kd process}

In this section, we are interested in estimating a KD-process with the outcome $\mathbf{x} = (x_K,\dots,x_0)$, i.e, $\lkdq{x_K,\dots,x_0}$ through classical simulation and finding out its associated complexities.
As discussed above, the procedure relies in casting our target as an expectation value of some estimate:
\begin{equation}
\mathbb{E}\left[\hat{e}_{\mathbf{x}}(Y)\right] = \sum_{y}\hat{e}_{\mathbf{x}}(y)\tilde{p}(y) = \lkdq{\mathbf{x}}\, ,
\end{equation}
where $\hat{e}_{\mathbf{x}}$ is an unbiased estimator of $\lkdq{\mathbf{x}}$.

To achieve this, we adapt the quantum snapshotting method \cite{wang2024snapshotting,jia2026temporaltomography}, which was briefly discussed in Sec. \ref{subsec: measuring KD-process}.
The main idea is to come up with an IC measurements given by the set of Kraus operators $\mathcal{K} = \{K^{(m)}\}$, where $\mathcal{K}^{(m)}(\bullet) =K^{(m)}\bullet {K^{(m)}}^\dagger$ is the measurement channel associated with the outcome $m$, satisfying $\sum_{m}{K^{(m)}}^\dagger K^{(m)} = \one$.
Then, it was shown that for any (CP or non-CP) map, one can find the expression
\begin{equation}
\overleftarrow{\mathcal{P}}^{(x)}(\bullet) = \sum_{m}\gamma(x|m)\mathcal{K}^{(m)}(\bullet)
\end{equation}
where $\gamma_{xm}$ is a complex-valued coefficients. 
In fact, since $\overleftarrow{\mathcal{P}}^{(x)}$ satisfy normalizalization, $\sum_{x}\overleftarrow{\mathcal{P}}^{(x)} = \one$, we also have that $\sum_{x}\gamma(x|m) = 1$ for all $m$, thus we can also re-express $\gamma_{xm} = \gamma(x|m)$ as entries of a KD-stochastic matrix. 

Using the above expression, we can replace each of the KD measurement channel in the KD-process with the generalized measurements $\mathcal{K}$:
\begin{eqnarray}
& & \lkdq{x_K,\dots,x_0} \nonumber \\
& = & \text{Tr}\Big[\left(\sum_{m_K}\gamma_{x_K,m_K}\mathcal{K}^{(m_K)}\right)\circ \mathcal{U}_{t_K,t_{K-1}} \circ \nonumber \\
& &\qquad \dots \circ \mathcal{U}_{t_2,t_1}\circ \left(\sum_{m_1}\gamma_{x_1,m_1}\mathcal{K}^{(m_0)}\right) (\rho_{t_0})\Big] \nonumber \\
& = &\sum_{m_K,\dots,m_0}\left[\prod_{i=0}^K\gamma_{x_im_i}\right]P_{\text{LvN}}^{\mathcal{K}}(m_K,\dots,m_0) \nonumber \\
&=& \mathbb{E}\left[\hat{\Gamma}_{\mathbf{x}}(M)\right] \label{eq: full KD sampling expectation form general}
\end{eqnarray}
where $\hat{\Gamma}_{\mathbf{x}}(M = m_K,\dots,m_0) \equiv \prod_{i=0}^K \gamma_{x_i,m_i}$ is the estimate and $\tilde{p}(m_K,\dots,m_0) = P^{\mathcal{K}}(m_K,\dots,m_0)$ is the LvN-process associated with performing the general measurements on $\mathbf{T}_{K:0}$ with the observed outcome trajectories $(m_K,\dots,m_0)$. 
As a result, this probability distribution can be obtained experimentally through sequential measurements and $\mathcal{K}$ can be realized using ancilla-assisted measurements (see \cite{wang2024snapshotting} for more details).

The estimate $\hat{\Gamma}_{\mathbf{x}}(m_K,\dots,m_0)$ is bounded by
\begin{equation}
\left\vert\hat{\Gamma}_{\mathbf{x}}(\mathbf{m}) \right\vert \leq \max_{\mathbf{x},\mathbf{m}}\left\vert \hat{\Gamma}_{\mathbf{x}}(\mathbf{m})\right\vert \leq \left(\max_{x,m} |\gamma_{xm}|\right)^{K+1}
\end{equation}
where the last inequality follows from the assumption that the same measurements $\overleftarrow{\mathcal{P}}$ are acted on $\mathbf{T}_{K:0}$ and they are being replaced by the same generalized measurement $\mathcal{K}$ at all times.
Therefore, following the above Monte Carlo sampling of the trajectories $(m_K,\dots,m_0)$ from $P_{\text{LvN}}^{\mathcal{K}}(m_K,\dots,m_0)$, the number of samples required is 
\begin{equation}\label{eq: full KD sampling complexity}
s(\epsilon, \Delta) \geq \frac{4(\max_{x,m}|\gamma_{xm}|)^{2(K+1)}}{\epsilon^2}\log(\frac{4}{\Delta})
\end{equation}
The scaling primarily depends on the maximum magnitude of $\gamma_{xm}$ and hence it is desirable to minimize $\gamma_{x,m}$ given the generalized measurement $\mathcal{K}$.
Ref. \cite{wang2024snapshotting} has also discussed a systematic algorithm to find the optimal $\gamma_{xm}$ with the minimum number of measurement outcomes.

In general, however, the above approach is not efficient in both the sample and space complexity. 
For $d$-dimensional system, the computational basis measurement $\mathcal{P}$ has $d$ elements while an IC measurement requires at least $d^2$ elements.
Therefore, in the sampling process we are drawing from $\{P^{\mathcal{K}}_{\text{LvN}}(m_K,\dots,m_0)\}$ which is a distribution with length of $d^{2(K+1)}$.
The space complexity grows exponentially with the length of the circuit $K$.
Without any additional structure on $P^{\mathcal{K}}_{\text{LvN}}(m_K,\dots,m_0)$, sampling from this distribution is therefore inefficient in $K$.

The sampling procedure can be simplified if $P^{\mathcal{K}}_{\text{LvN}}(m_K,\dots,m_0)$ has a Markov decomposition.
In this case, Eq. \eqref{eq: full KD sampling expectation form general} simplifies into
\begin{eqnarray}
& & \lkdq{x_K,\dots,x_0} \nonumber \\
& = &\sum_{m_K,\dots,m_0}\left[\prod_{i=0}^K\gamma_{x_im_i}\right]P_{\text{LvN}}^{\mathcal{K}}(m_K|m_{K-1})\times \nonumber \\
& & \qquad \qquad \dots \times P_{\text{LvN}}^{\mathcal{K}}(m_1|m_{0})P^{\mathcal{K}}(m_0)
\end{eqnarray}
The estimate is still $\hat{\Gamma}_{\mathbf{x}}(M)$ and thus has the same sampling complexity as in Eq. \eqref{eq: full KD sampling complexity}. 
However, the decomposition of the joint probability distribution into Markov form enables us to sample it using Markov chain Monte Carlo technique.
In particular, we can sample the trajectory $(m_K,\dots,m_0)$ following a Markov chain: at time step 0 we sample $m_0$ from $P^{\mathcal{K}}(m_0)$, then at each time step $l=1,\dots,K$ we sequentially sample $m_l$ from the conditional distribution $P^{\mathcal{K}}_{\text{LvN}}(m_{l}|m_{l-1})$ based on the previously observed sample $m_{l-1}$. 
The efficiency of this sampling from the Markov chain can be seen from its space complexity. 
Namely, assuming that $|\{K_m\}| = n \geq d^2$, the distribution $\{P(m_0)\}$ has $n$ elements and $\{P^{\mathcal{K}}_{\text{LvN}}(m_l|m_{l-1})\}$ has $n^2$ elements for each $l$. 
The total space complexity is $(K n^2 + n) \sim \mathcal{O}(Kn^2)$, where it grows linearly with $K$. 

Let us now assume that $\lkdq{x_K,\dots,x_0}$ is Markovian.
Unfortunately, in this case, it seems unlikely that the generalized measurement LvN-process has a Markov decomposition.
This can be seen from
\begin{eqnarray}
& & \lkdq{x_k|x_{k-1}} \nonumber \\
&=& \frac{\sum_{m_k,m_{k-1}}\gamma_{x_k,m_k}\gamma_{x_{k-1},m_{k-1}} P^{\mathcal{K}}_{\text{LvN}}(m_k,m_{k-1})}{\sum_{m'_{k-1}}\gamma_{x_{k-1},m'_{k-1}} P^\mathcal{K}(m'_{k-1})}\, .
\end{eqnarray}
where it is unlikely that it can be simplified into some linear function of $P_{\text{LvN}}^{\mathcal{K}}(m_k|m_{k-1})$.

We can simplify the simulation procedure, however, if we assume that the KD-process is a real-valued quasiprobability, i.e., $\lkdq{x_K,\dots,x_0} \in \mathbb{R}$. 
We note that a large body of quantum processes with computational basis measurements are quasiprobabilistic as we demonstrate in the Examples and Sec. \ref{sec: grover algorithm kd process}.
In this case, we shall employ a different approach from the quantum snapshotting approach discussed thus far. 
Instead, we recognize that each of the quasi-stochastic matrix $S_k = [\lkdq{x_{k+1}|x_{k}}]$ can be expressed in a {\it negative bit (nebit)} \cite{onggadinata2024communication} decomposition:
\begin{equation}
S_k = \sum_{n_k = 0,1} q_k(n_k)S^+_{k,n_k}
\end{equation}
where $S^+_{k,n_k} = [S^+_k(x_{k+1}|x_k,n_k)]$ is a (positive) stochastic matrix, $\sum_{x_{k+1}}S^+_k(x_{k+1}|x_k,n_k) = 1$ for all $k,x_k,n_k$, and
\begin{equation}
\mathbf{q}_k= [q_k(n_k)] = \begin{bNiceMatrix}[first-col]
0 & 1+\delta_{k} \\ 1 & -\delta_k
\end{bNiceMatrix}
\end{equation}
is the nebit distribution with $\delta_k \geq 0$.
Nebit distribution is the smallest unit of quasiprobability distribution being only two-dimensional, where we have denote the binary outcome with $n_k\in \{0,1\}$. 
Ref. \cite{onggadinata2024communication} has proven that a quasi-stochastic matrix always has a nebit decomposition (an example is shown in Appendix \ref{SM: nebit decomposition example}) and classical simulation of the nebit has also been discussed . 
Using the nebit decomposition, we can write
\begin{eqnarray}
& & \lkdq{x_K,\dots,x_0} \nonumber \\
& = & \sum_{n_{K-1},\dots,n_0}\left[\prod_{k=0}^{K-1} q_k(n_k)S_k(x_{k+1}|x_k,n_k)\right]P(x_0) \nonumber \\
&=& \sum_{n_{K-1},\dots,n_0}\Bigg[\prod_{k=0}^{K-1}(-1)^{n_k}\norm{\mathbf{q}_k}_1\frac{|q_k(n_k)|}{\norm{\mathbf{q}_k}_1} \nonumber \\
& & \qquad \qquad \qquad  \times S_k(x_{k+1}|x_k,n_k)\Bigg]P(x_0)\nonumber \\
&=&  \sum_{n_{K-1},\dots,n_0}\Bigg[P(x_0)\prod_{k=0}^{K-1}(-1)^{n_k}\norm{\mathbf{q}_k}_1 S_k(x_{k+1}|x_k,n_k)\Bigg] \nonumber \\
& & \qquad \qquad \times \tilde{p}_{K-1}(n_{K-1})\dots\tilde{p}_{1}(n_1)\tilde{p}_0(n_0)
\end{eqnarray}
where $\tilde{p}_k(n_k) = |q_k(n_k)|/\norm{\mathbf{q}_k}_1 \geq 0$.
We find conditional independence in the joint distribution $\tilde{p}(n_K,\dots,n_0) = \tilde{p}_{K-1}(n_{K-1})\dots\tilde{p}_{0}(n_0)$.
Hence, sampling from this distribution is even more efficient compared to the Markov chain approach as we only need to sample a $n_l$ from the distribution $\tilde{p}_l(n_l)$ at each time step $l=0,\dots,K-1$.
More strikingly, this distribution is always binary, so the space complexity is given by $2K$. 
Defining the estimate as
\begin{eqnarray}
& & \hat{q}_{\mathbf{x}}(n_{K-1},\dots,n_0) \nonumber \\
&\equiv & \left[P(x_0)\prod_{k=0}^{K-1}(-1)^{n_k}\norm{\mathbf{q}_k}_1 S_k(x_{k+1}|x_k,n_k)\right]\, ,
\end{eqnarray}
it is bounded by
\begin{equation}
\left\vert \hat{q}_{\mathbf{x}}(n_{K-1},\dots,n_0)\right\vert  \leq \prod_{k=0}^{K-1}\norm{q_k}_1 = \underbrace{\prod_{k=0}^{K-1}(1+2\delta_k)}_{\mathcal{N}_T}\, .
\end{equation}
The upper bound is simply the product of all the nebit's negativity arising from the decompositions.
As such, Hoeffding's inequality tells us that
\begin{equation}
s(\epsilon, \Delta) \geq \frac{2\mathcal{N}_T^2}{\epsilon^2}\log(\frac{2}{\Delta})\, .
\end{equation}
We note that there is no unique nebit decomposition for a quasi-stochastic matrix in general with different decomposition resulting to different nebit negativity. 
However, it can be shown that the optimal decompositions are those with nebit negativity of $\norm{\mathbf{q}}_1 = \mathcal{N}_S$. 
We prove this as follows:
\begin{eqnarray}
\mathcal{N}_S & =&  \max_{x}\sum_{x'}\left\vert S(x'|x)\right\vert \nonumber \\
&=& \max_{x}\sum_{x'}\left\vert\sum_{n}q(n) S(x'|x,n)\right\vert \nonumber \\
&\leq & \max_{x}\sum_{x'}\sum_{n}\left\vert q(n) S(x'|x,n) \right\vert \nonumber \\
&=& \sum_{n}|q(n)| \max_{x}\sum_{x'}S(x'|x,n) = \norm{\mathbf{q}}_1
\end{eqnarray}
where we have used the fact that $S(x'|x,n) \geq 0$.

We can see that from the cases studied above, we find that when the process is Markovian the sampling procedure becomes easier due to the reduction of the space complexity, going from exponential to linear with respect to the number of measurements over time.

\subsection{Final outcome (Born rule) probability estimation}\label{subsec: simulation final Born estimation}

Instead of estimating the outcome of the full KD-process $\lkdq{x_K,\dots,x_0}$, here we are interested in only estimating the final outcome distribution, i.e., $P(x_K)$.
This simulation problem is much closer to the problem discussed in \cite{stahlke2014quantum,pashayan2015estimating,burkat2026classification}.
The difference, however, is that they have implemented a quasiprobability representation and the more generalized KD representation, which belong to the {\it frame representation} formalism \cite{ferrie2008frame,ferrie2009framed,ferrie2011quasi}. 
In this formalism, quantum elements (e.g., states, unitaries, effects) are transformed from their Hilbert space representation into their corresponding quasiprobability representation with distributions defined over arbitrary choice of hidden variables (see Appendix \ref{SM: proofs Markovian KD-process} for brief review).
In our case, KD-process is a distribution over the measurement outcomes at different times, where marginalizations recover the measurement probabilities at that time. 
These different constructions have its respective advantageous and nuances that deserve close examination.
Therefore, we shall present and discuss the procedure and complexities for the different class of KD-processes introduced here.

Let us start with the most general case involving a non-Markovian KD-process. 
The final probability outcome can be easily obtained through marginalizations of the previous outcomes:
\begin{equation}\label{eq: born probability estimate marginalization}
 P(x_K) = \sum_{x_{K-1},\dots,x_0} \lkdq{x_K,\dots,x_0} = \mathbb{E}\Big[\hat{\Xi}_{x_K}(X)\Big]
\end{equation}
The simulation approach is then similar to the previous subsection but entails sampling with a different estimate and probability distribution:
\begin{eqnarray}
& & \hat{\Xi}_{x_K}(X=x_{K-1},\dots,x_0) = \lkdq{x_K|x_{K-1},\dots,x_0} \nonumber \\
& & \qquad \times \text{Ph}\left(\lkdq{x_{K-1},\dots,x_0}\right)\norm{\lkdq{X}}_1\,,  \\
& & \tilde{P}(X=x_{K-1},\dots,x_0) = \frac{\left\vert\lkdq{x_{K-1},\dots,x_0} \right\vert}{\norm{\lkdq{X}}_1}
\end{eqnarray}
where $\text{Ph}(z) = z/|z|$ is a function that returns the phase of a complex number $z$, and $\norm{\lkdq{X}}_1 = \sum_{x_{K-1},\dots,x_0}|\lkdq{x_{K-1},\dots,x_0}|$ is the negativity of the KD-process up to time $t_{K-1}$.
The estimate has a bound
\begin{eqnarray}
\left\vert\hat{\Xi}_{x_K}(x_{K-1},\dots,x_0)\right\vert \leq \norm{\lkdq{X}}_1\, .
\end{eqnarray}
As shown before in \cite{pashayan2015estimating}, the estimator here has been shown to be optimal as it minimizes the range of $X$, and thus resulting to the best bound on the number of samples. 
However, just like the general case discussed in the previous subsection, sampling from $\tilde{P}(X)$ is highly inefficient due to its space complexity scaling of $d^K$. 
Note that the difference here with the sampling task in Eq. \eqref{eq: full KD sampling expectation form general} is that the samples are drawn from the sample space $\{(x_{K-1},\dots,x_0)\}$ associated with the trajectories of the given measurement settings, meanwhile the latter is drawn from the sample space $\{(m_K,\dots,m_0)\}$ associated with the trajectories of a chosen generalized IC measurement superseding the given measurement settings.
Therefore, here it does not require an additional step of introducing a generalized IC measurement $\mathcal{K}$ and optimizing the coefficients $\gamma_{xm}$. 

Similar to the previous subsection, we now show that Markov chain Monte Carlo sampling can also be used here if the KD-process is Markovian. 
In this case, we find that
\begin{eqnarray}
& & P(x_K) \nonumber \\
&=& \sum_{x_{K-1},\dots,x_0}\lkdq{x_K|x_{K-1}}\dots \lkdq{x_1|x_0}P(x_0) \nonumber \\
&=& \sum_{x_{K-1},\dots,x_0}\hat{\xi}_{x_K}(x_{K-1},\dots,x_0)\tilde{p}(x_{K-1},\dots,x_0) \nonumber \\
&=& \mathbb{E}\Big[\hat{\xi}_{x_K}(X)\Big]
\end{eqnarray}
where 
\begin{eqnarray}
& & \hat{\xi}_{x_K}(X=x_{K-1},\dots,x_0) =  \lkdq{x_K|x_{K-1}} \nonumber \\
& & \qquad \times \Bigg[\prod_{k=1}^{K-1}\text{Ph}\left(\lkdq{x_k|x_{k-1}}\right)\mathcal{N}_{S_{k}}(x_{k-1})\Bigg]\, , \label{eq: born estimate markov expectation form}
\end{eqnarray}
and
\begin{eqnarray}
\tilde{p}(x_{K-1},\dots,x_0) &=& \tilde{p}(x_{K-1}|x_{K-2})\times \dots \nonumber \\
& & \quad \dots \times \tilde{p}(x_1|x_0)P(x_0)\, ,\\
\tilde{p}(x_k|x_{k-1}) &=& \frac{\left\vert\lkdq{x_k|x_{k-1}}\right\vert}{\mathcal{N}_{S_k}(x_{k-1})}\, , \\
\mathcal{N}_{S_k}(x_{k-1}) &=& \sum_{x_k}\left\vert\lkdq{x_{k}|x_{k-1}}\right\vert\, .
\end{eqnarray}
We find that $\hat{\xi}_{x_K}(x_{K-1},\dots,x_1) \in [-\mathcal{N}_{\rightarrow}, \mathcal{N}_{\rightarrow}]$, where
\begin{eqnarray}\label{eq: circuit negativity}
\mathcal{N}_{\rightarrow} = \max_{x_{K-1}}\left\vert\lkdq{x_{K}|x_{K-1}}\right\vert\prod_{k=1}^{K-1}\mathcal{N}_{S_k}
\end{eqnarray}
This quantity is analogous to the {\it circuit negativity} as introduced in \cite{pashayan2015estimating}, with the difference that it does not contain the negativity of the initial state, where here it has been replaced by the initial probability distribution $P(x_0)$, which is always positive. 

Note that in estimating the final outcome Born probability, this classical sampling method is only possible using KD-processes but not with LvN-processes. 
This is exactly due to the satisfaction of Kolmogorov consistency condition that KD-processes enjoy, allowing for the expression in Eq. \eqref{eq: born probability estimate marginalization}.
This demonstrates another advantage of describing quantum stochastic processes using KD quasiprobabilities, and we shall show in the next section an application in the context of classical versus quantum computation. 

As a final point, we summarize the general relationship between the classical simulation's complexities and KD-process's properties.
Firstly, the space complexity is primarily dependent on the Markovianity or non-Markovianity of the process and not on the classicality or quantumness.
On the other hand, the sample complexity is primarily dependent on the nonclassicality of the process as evident from the quadratic scaling with the nonpositivity of the KD-process.
If the process is classical, it is then obvious that the sample complexity is efficient. 
For a quantum and non-Markovian process, however, the estimate is typically also difficult to calculate as the bound $b$ is equal to some measure of total nonpositivity. 
Thus, Markovian processes will generally have efficient space complexity and enables estimation of the sampling complexity, but it may still be costly to sample.

%%%%%%%%%%%%%%%%%%%%%%%%%%%%%%%%%%%%%%%%%%%%%%%%%%%%%%%%%%%%%%%%%%%%%%%%%%%%%%%%%%

\section{Stochastic process of classical vs quantum computation}\label{sec: grover algorithm kd process}

In any computational problem, we are interested in the evolutions of a probability distribution over the possible outcomes, where at each time a transformations given by an algorithm should bring the target probability closer and eventually crossing the success probability threshold. 
As we have discussed in the above, the stochastic process $P(x_K,\dots,x_0)$ fully captures this evolution, with $P(x_0)$ corresponding to the initial fiducial probability distribution, typically a completely mixed distribution, $P(x_k|x_{k-1})$ providing the transformations at each successive time, and at the final time we have $P(x_K = \text{target}) \geq \varepsilon$, where $\varepsilon \in (\frac{1}{2},1)$ is the threshold.
Using stochastic processes, this allows us to investigate the stochastic evolutions of an observable over times for any algorithm or computation, classical or quantum.

To investigate how classical and quantum computation may differ, we consider a classical and quantum algorithm that solve a common computational problem. 
There are a few candidates where the quantum algorithm is known to be advantageous, but in this work we shall focus on the unstructured search problem \cite{nielsen2010quantum} due to its simple and intuitive nature. 
It is well known, that the best quantum algorithm to this problem, i.e., Grover's algorithm \cite{grover1996fast}, has a quadratic speedup over the classical counterpart.
However, understanding of the quantum advantage has remain an open problem, with different propositions being discussed over the years \cite{stahlke2014quantum,lee2016deriving,barnum2018oracles,stoudenmire2024opening}.
In the following, we shall look into the stochastic processes of classical and quantum search algorithm, investigate their differences and similarities, and link the nonclassicality to the quantum computing advantage.

\subsection{Classical search algorithm}

Consider the search problem of an unstructured database of size $N$ with sample space $\mathcal{X} = \{0,1,\dots,N-1\}$, where we are interested in finding the target item $\omega \in \mathcal{X}$.
The best deterministic classical algorithm is to directly look or query an oracle if an item $x$ is the target. 
In the worst case scenario, this problem requires checking through each item with an average of $N/2$ query needed.
However, implicit to this procedure is the need to discard or remember the items that have been checked by the query to avoid repetition.
Hence, at each time the random variable associated to the search space will reduce in size.
Although the classical stochastic process associated to this deterministic algorithm can be constructed, its representation can be complicated.
Instead, we shall turn to the probabilistic variant of the classical search algorithm which does not require any memory.

In the beginning, since the location of the target is unknown, it is natural to assume that the chance of finding the target is equally probable, so the starting probability distribution is completely mixed:
\begin{equation}
\mathbf{p}_0 = \begin{bmatrix} 1/N \\ 1/N \\ \vdots \\ 1/N \end{bmatrix}\, .
\end{equation}
To find the target, we need to stochastically transform the probability distribution repeatedly to the point where the probability of finding the target is at the highest or exceeds some threshold, i.e., $\text{Prob}(x=\text{target}) \geq \varepsilon$. 
The procedure to stochastically solve this problem is as follows.
If we observe the item to be the target, $x=\omega$, then we do not perform any transformation or jumps. 
If the observed item is not the target, $x\neq \omega$, then we want to transform $x$ to jump with equal probability onto the rest of the possible outcomes but not itself. 
Let us denote the target element as $\omega=0$ for convenience.
The stochastic matrix associated to the above procedure takes the form:
\begin{eqnarray}\label{eq: classical search stochastic matrix}
M &=& \begin{bNiceMatrix}[first-col,first-row]
\red{x'}\backslash\blue{x} & 0 & 1 & 2 & 3 & \dots & N-1 \\
0 & 1 & \frac{1}{N-1} & \frac{1}{N-1} & \frac{1}{N-1} & \dots & \frac{1}{N-1} \\
1 & 0 & 0 & \frac{1}{N-1} & \frac{1}{N-1} & \dots & \frac{1}{N-1} \\
2 & 0 & \frac{1}{N-1} & 0 & \frac{1}{N-1} & \dots & \frac{1}{N-1} \\
\vdots & \vdots & \vdots & \vdots & \vdots & \ddots &\vdots \\
N-2 & 0 & \frac{1}{N-1}  & \frac{1}{N-1} & \frac{1}{N-1} & \dots & \frac{1}{N-1} \\
N-1 & 0 & \frac{1}{N-1}  & \frac{1}{N-1} & \frac{1}{N-1} &  \dots & 0
\end{bNiceMatrix}
\end{eqnarray}
where $M = [P(x'|x)]$ and we have shown explicitly the row and column indices outside the matrix.
We can also compute the action of $M$ after $k$ applications:
\begin{equation}
M^k = 
\begin{tikzpicture}[>=latex,baseline={([yshift=-.5ex]current bounding box.center)},line width=1pt,
Brace/.style={decorate,decoration={brace,raise=-7pt}}]
    \matrix[matrix of nodes,text height=2ex,text depth=0.75ex,text width=6ex,align=center,left delimiter={[},right delimiter={]},column sep=5pt,row sep=5pt,
        % nodes={draw=black!10}, % Uncoment to see the square nodes.
        nodes in empty cells,
    ] at (0,0) (M){ % Matrix contents  
    &   &   &    \\
    &   &   &     \\
   &   &   &     \\
   &   &   &    \\
    };
% Drawing the sectors using matrix coordinate names.    
    \filldraw[sharp corners,opacity=.3,green] (M-2-2.north west)--(M-2-2.south west)--(M-4-4.south west)--(M-4-4.south east)--(M-4-4.north east)--(M-2-2.north east)--cycle;
    \filldraw[sharp corners,opacity=.3,red] (M-1-2.north west)--(M-1-4.north east)--(M-1-4.south east)--(M-1-2.south west)--cycle;
    \filldraw[sharp corners,opacity=.3,blue] (M-2-1.north west)--(M-4-1.south west)--(M-4-1.south east)--(M-2-1.north east)--cycle;
    \filldraw[sharp corners,opacity=.3,orange] (M-3-2.north west)--(M-4-2.south west)--(M-4-3.south east)--cycle;
    \filldraw[sharp corners,opacity=.3,orange] (M-2-3.north west)--(M-2-4.north east)--(M-3-4.south east)--cycle;
% Labeling the sectors 
    \node at (M-1-1) {1}; %top left single element
    \node at (M-3-1) {0}; %first column bottom
    \node at (M-1-3) {$g_k$};   %first row top
    \node at (M-3-3) {\rotatebox{-30}{$\frac{1}{(N-1)^k}(f_k-1)$}};   %diagonal part
    \node at (M-2-4.center) {$\frac{1}{(N-1)^k}f_k$};   %top triangle
    \node at (M-4-2.center) {$\frac{1}{(N-1)^k}f_k$};   %bottom triangle
\end{tikzpicture}\label{eq: classical search stochastic matrix k power}
\end{equation}
where $f_k$ and $g_k$ are recursive functions:
\begin{align}
\begin{cases}
g_1 &= \frac{1}{N-1}\, ,\\ g_k &= \frac{1}{N-1} + g_{k-1}\left(\frac{N-2}{N-1}\right)\,, \quad k\geq2
\end{cases}\\
\begin{cases}
f_1 &= 1\, ,\\ f_k &= f_{k-1}(N-2)-(-1)^k\, ,\quad k\geq 2
\end{cases}
\end{align}
Here, we have used a shorthand to write the matrix elements due to its repetitive structure.
That is, the values in each of the color coded region fills in their respective region in the matrix:
The top left element, corresponding to the first index of the first row and column, contains only a single element;
The blue, red, and green section spans the first column, first row, and diagonal elements of the matrix, respectively, except for the top left element of the matrix;
The orange region fills in the rest of the remaining matrix elements.
When the target $\omega$ is at a different element, $M^k$ differs by a permutation but overall has the same structure.

\begin{figure}%[!htb]
\centering
 \includegraphics[width=1\linewidth]{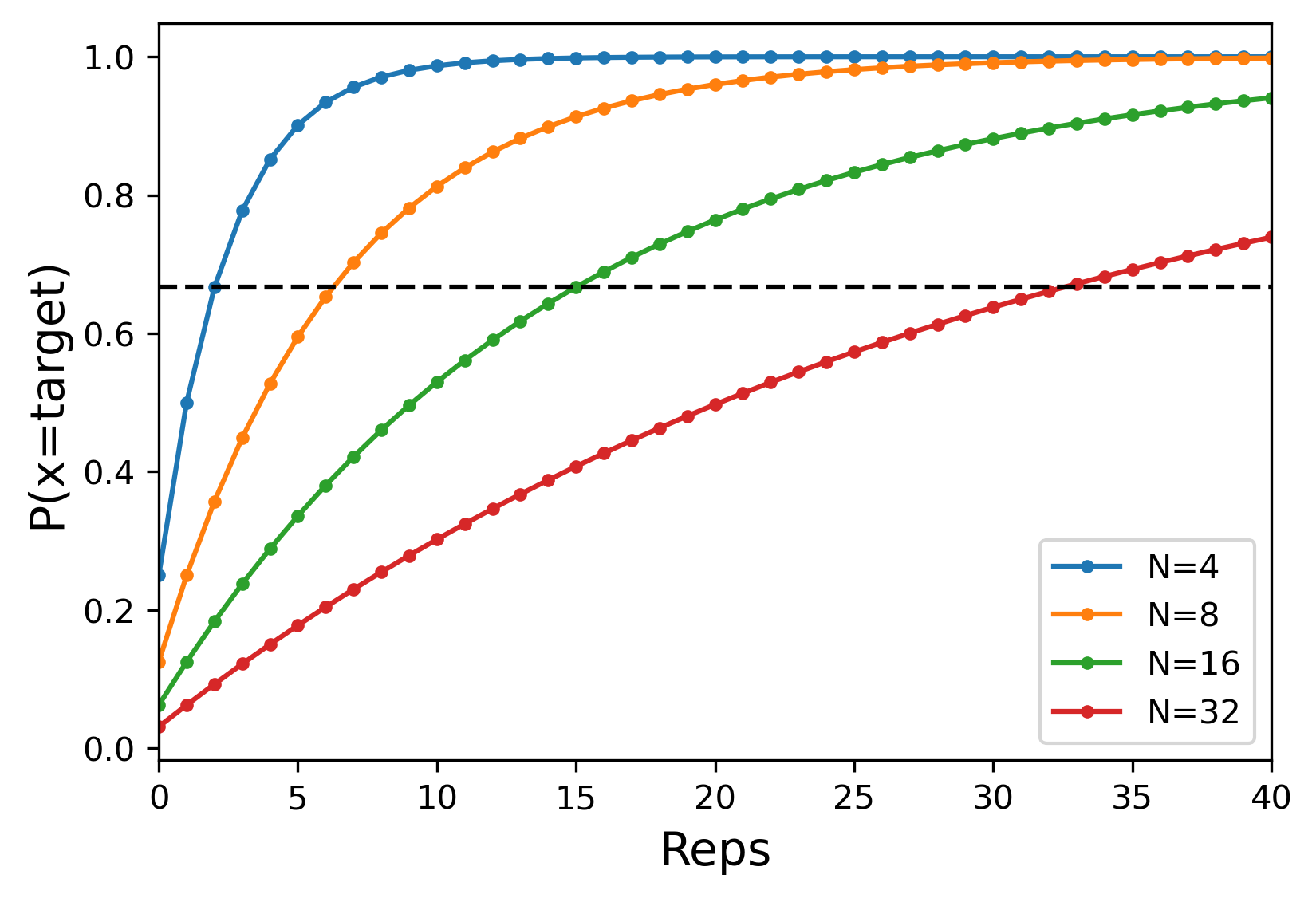}
\caption{\justifying{
Target probability evolution of classical search algorithm. The target probability will generally exceed the threshold $\varepsilon$ (here, $\varepsilon = 2/3$) after $O(N)$ steps.}}
\label{fig: classical search target prob evol}
\end{figure}

It is obvious that the corresponding classical stochastic process is Markovian, and can be constructed following Eq. \eqref{eq: classical markov chain} with $P(x_k|x_{k-1})$ being elements of $M$ in Eq. \eqref{eq: classical search stochastic matrix} for all $k$.
Hence, this Markov chain is {\it time-invariant} since the conditional probability $P(x_{k+1}|x_k)$ does not depend on the time step $k$.
As a quick example demonstrating the increasing target probability after every iteration of the stochastic matrix $M$, we show the evolution of the single-time marginals for $N=4$ and assume that $\varepsilon = \frac{2}{3}$:
\begin{align}\label{eq: classical search N=4 evolution}
\mathbf{p}_0 = \begin{bmatrix}
1/4 \\ 1/4 \\ 1/4 \\ 1/4 
\end{bmatrix}
\xlongrightarrow{M}
\mathbf{p}_1 = \begin{bmatrix}
1/2 \\ 1/6 \\ 1/6 \\ 1/6 
\end{bmatrix}
\xlongrightarrow{M}
\mathbf{p}_2 = \begin{bmatrix}
2/3 \\ 1/9 \\ 1/9 \\ 1/9 
\end{bmatrix}
\end{align}
where $\mathbf{p}_k = [P(x_k)]$.
In this case, $K=2$ iterations are enough to reach the success probability, and further iterations will asymptotically bring it closer to 1.
Extending it to larger $N$, we can see that that in general $O(N)$ iterations of $M$ will bring it above the success probability threshold (see Fig. \ref{fig: classical search target prob evol}).

\subsection{Grover's search algorithm}

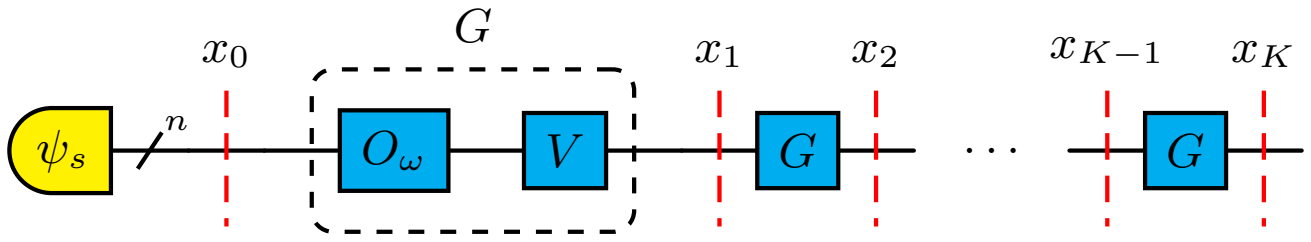
\begin{figure}%[!htb]
\centering
    \begin{quantikz}
    \inputD[style={fill=yellow}]{\psi_s} & \qwbundle{n} \slice{$x_0$} & &  \gate{O_{\omega}} \gategroup[1,steps=2,style={dashed,rounded
    corners, inner xsep=2pt}, background, label style={label position=above,anchor=north,yshift=+0.3cm}]{
    $G$} & \gate{V} & \slice{$x_1$} & \gate{G} \slice{$x_2$} & \quad \ldots \quad \slice{$x_{K-1}$} & \gate{G} \slice{$x_K$}  &
    \end{quantikz}
\caption{\justifying{
$n$-qubit Grover circuit with $K$ iterations of Grover gate $G$. We consider probing at intermediate times between application of $G$ to observe the evolution of the outcome probability distribution.
}}
\label{fig: quantum grover circuit}
\end{figure}

The best quantum search algorithm is the Grover's algorithm, which we shall briefly review before discussing its quantum stochastic process.
Let us define $(N,K)$-Grover as the quantum circuit for the Grover's algorithm with $n$ qubits (dimension $N=2^n$) and $K$ iterations with the circuit as shown in Fig. \ref{fig: quantum grover circuit}. 
The quantum circuit is initialized in the equal superposition state
\begin{equation}
\ket{\psi_s} \equiv |+\rangle^{\otimes n} = \frac{1}{\sqrt{N}}\sum_{x=0}^{N-1} |x\rangle
\end{equation}
with the idea that the initial probability distribution in the computational basis is completely mixed --- the same starting point as the classical algorithm. 
The Grover iteration operator is the unitary gate $G = VO_\omega$, where
\begin{align}
O_\omega = \one - 2|\omega\rangle \langle \omega|\quad \text{and} \quad
V = 2|\psi_s\rangle \langle \psi_s| - \one
\end{align}
is the oracle and diffusion unitary, respectively.
We set $K = \lfloor \frac{\pi}{4}\sqrt{N}\rfloor$ as the optimal number of iterations needed to maximize the target probability. 
Note that the Grover's algorithm is designed such that the probability distribution of the outcomes over computational basis has an increasing target probability after every iteration of $G$ up to $K$ times.
Hence, it is natural to construct the KD-process of $(N,K)$-Grover circuit with computational basis measurements in between the Grover iteration operators.

We calculate the singled KD-process for $(N,K)$-Grover circuit for $n\geq 2$ and report the following result.

\begin{result}\label{res: Grover KD-process properties}
For an $n$-qubit Grover circuit with dimension $N=2^n$ and $K=\lfloor\frac{\pi}{4}\sqrt{N} \rfloor$ repetitions of the Grover iteration gate $G$, the corresponding singled KD-process with computational basis measurements has the following properties: (i) Markovian, (ii) real-valued, and (iii) classical for $n=2$ and nonclassical for $n \geq 3$.
\end{result}

Since the Grover circuit consists of initial pure state and unitary evolutions, the Markovianity of its singled KD-process follows immediately from Lemma \ref{lemma: pure process markovian kd-process}. 
Moreover, the singled KD-process is real-valued due to the choice of initial state, unitary gates, an computational basis measurements which are represented with non-complex values.
The classicality and nonclassicality can be observed easily by factorizing the singled KD-process into its Markov chain and calculating the quasi-stochastic matrices. 
We show this more explicitly before discussing further insights.

Let us first discuss the $n=2$ case, where the singled KD-process has the distribution:
\begin{align}
\lkdq{x_1,x_0} = \begin{bNiceMatrix}[first-row]
00 & 01 & 02 & 03 & 10 & 11 & \cdots & 33 \\ \frac{1}{4} & \frac{1}{4} & \frac{1}{4} & \frac{1}{4} & 0 & 0 & \cdots & 0 
\end{bNiceMatrix}\, .
\end{align}
The process is thus classical and has a trivial single-time marginals evolution.
If one assumes that the success probability is $\varepsilon \geq 1/2$, then it indeed requires the same number of query as the classical algorithm [see Eq. \eqref{eq: classical search N=4 evolution}]. 

For $n\geq 3$ the KD-process becomes nonclassical (nonpositive) but remains Markovian. 
For example, in $n=3$, we find that the singled KD-process has single-time marginals that evolve as follows:
\begin{equation}\label{eq: grover process marginals and evolutions}
\mathbf{q}_0 = \begin{bmatrix}
1/8 \\ 1/8 \\ 1/8 \\ \vdots \\ 1/8
\end{bmatrix}
\xrightarrow{S_0}
\mathbf{q}_1 = \begin{bmatrix}
25/32 \\ 1/32 \\ 1/32 \\ \vdots \\ 1/32
\end{bmatrix}
\xrightarrow{S_1}
\mathbf{q}_2 = \begin{bmatrix}
121/128 \\ 1/128 \\ 1/128 \\ \vdots \\ 1/128
\end{bmatrix}
\end{equation}
where $\mathbf{q}_k = [\lkdq{x_k}]$ and $S_k = [\lkdq{x_{k+1}|x_{k}}]$. 
Since the KD-process is Markovian, it is sufficient to reconstruct the full KD-process distribution by knowing the intermediate quasi-stochastic matrices and initial distribution via Eq. \eqref{eq: kd process markov chain}. 
In particular, the quasi-stochastic matrices are given by
\begin{eqnarray}
S_0 &=& 
\begin{tikzpicture}[>=latex,baseline={([yshift=-.5ex]current bounding box.center)},line width=1pt,
Brace/.style={decorate,decoration={brace,raise=-7pt}}]
    \matrix[matrix of nodes,text height=2ex,text depth=0.75ex,text width=3ex,align=center,left delimiter={[},right delimiter={]},column sep=5pt,row sep=5pt,
        % nodes={draw=black!10}, % Uncoment to see the square nodes.
        nodes in empty cells,
    ] at (0,0) (M){ % Matrix contents  
    &   &   &    \\
    &   &   &     \\
   &   &   &     \\
   &   &   &    \\
    };
% Drawing the sectors using matrix coordinate names.    
    \filldraw[sharp corners,opacity=.3,green] (M-2-2.north west)--(M-2-2.south west)--(M-4-4.south west)--(M-4-4.south east)--(M-4-4.north east)--(M-2-2.north east)--cycle;
    \filldraw[sharp corners,opacity=.3,red] (M-1-2.north west)--(M-1-4.north east)--(M-1-4.south east)--(M-1-2.south west)--cycle;
    \filldraw[sharp corners,opacity=.3,blue] (M-2-1.north west)--(M-4-1.south west)--(M-4-1.south east)--(M-2-1.north east)--cycle;
    \filldraw[sharp corners,opacity=.3,orange] (M-3-2.north west)--(M-4-2.south west)--(M-4-3.south east)--cycle;
    \filldraw[sharp corners,opacity=.3,orange] (M-2-3.north west)--(M-2-4.north east)--(M-3-4.south east)--cycle;
% Labeling the sectors 
    \node at (M-1-1) {$\frac{15}{8}$}; %top left single element
    \node at (M-3-1) {$-\frac{1}{8}$}; %first column bottom
    \node at (M-1-3) {$\frac{5}{8}$};   %first row top
    \node at (M-3-3) {$-\frac{3}{8}$};   %diagonal part
    \node at (M-2-4.center) {$\frac{1}{8}$};   %top triangle
    \node at (M-4-2.center) {$\frac{1}{8}$};   %bottom triangle
\end{tikzpicture}\, , \label{eq: grover n=3 kd-process quasi-stochastic matrix}\\
S_1 & = &
\begin{tikzpicture}[>=latex,baseline={([yshift=-.5ex]current bounding box.center)},line width=1pt,
Brace/.style={decorate,decoration={brace,raise=-7pt}}]
    \matrix[matrix of nodes,text height=2ex,text depth=0.75ex,text width=3ex,align=center,left delimiter={[},right delimiter={]},column sep=5pt,row sep=5pt,
        % nodes={draw=black!10}, % Uncoment to see the square nodes.
        nodes in empty cells,
    ] at (0,0) (M){ % Matrix contents  
    &   &   &    \\
    &   &   &     \\
   &   &   &     \\
   &   &   &    \\
    };
% Drawing the sectors using matrix coordinate names.    
    \filldraw[sharp corners,opacity=.3,green] (M-2-2.north west)--(M-2-2.south west)--(M-4-4.south west)--(M-4-4.south east)--(M-4-4.north east)--(M-2-2.north east)--cycle;
    \filldraw[sharp corners,opacity=.3,red] (M-1-2.north west)--(M-1-4.north east)--(M-1-4.south east)--(M-1-2.south west)--cycle;
    \filldraw[sharp corners,opacity=.3,blue] (M-2-1.north west)--(M-4-1.south west)--(M-4-1.south east)--(M-2-1.north east)--cycle;
    \filldraw[sharp corners,opacity=.3,orange] (M-3-2.north west)--(M-4-2.south west)--(M-4-3.south east)--cycle;
    \filldraw[sharp corners,opacity=.3,orange] (M-2-3.north west)--(M-2-4.north east)--(M-3-4.south east)--cycle;
% Labeling the sectors 
    \node at (M-1-1) {$\frac{33}{40}$}; %top left single element
    \node at (M-3-1) {$\frac{1}{40}$}; %first column bottom
    \node at (M-1-3) {$\frac{11}{8}$};   %first row top
    \node at (M-3-3) {$\frac{3}{8}$};   %diagonal part
    \node at (M-2-4.center) {$-\frac{1}{8}$};   %top triangle
    \node at (M-4-2.center) {$-\frac{1}{8}$};   %bottom triangle
\end{tikzpicture}\, ,
\end{eqnarray}
where we have used the same color coding as the previous subsection. 
We further show additional examples demonstrating that the quasi-stochastic matrices share these color coded structures up to $n=6$ in Appendix \ref{SM: Grover kd process matrices}. 
The examples here demonstrated instances of a quantum process with singled KD-process that is quantum and Markovian, thus completing the examples for the four different types of multi-time quantum statistics as shown in Sec. \ref{sec: examples}.

Interestingly, beyond sharing Markovianity with the classical counterpart, the quasi-stochastic matrices here share a striking resemblance in terms of their structure. 
Namely, it allows for the same grouping of elements in the color coded region. 
In the classical case, this structure arises from the proposed scheme and transition probabilities to improve the target probability at each time.
On the other hand, the quantum search algorithm was developed with the idea of marking the target state with the oracle and performing reflection about the mean of the amplitudes to improve the target probability.\footnote{There is also a geometric interpretation in terms of rotation and reflection in two-dimensional space \cite{nielsen2010quantum}.}
Thus, the quantum scheme is developed with different intuition and independently of the classical algorithm.
That the quasi-stochastic matrices share a structural resemblance points to the possibility that it follows the classical scheme but with inflated probability and quasiprobability.
Alternatively, one can also view quantum algorithms as classical algorithms that has been ``injected" with negativity leading to its speedup.
Several works have been proposed following these classical-to-quantum models \cite{hardy2001quantum,kaszlikowski2021little,onggadinata2026ideal}, but often lead to a generalized probabilistic theory \cite{plavala2023general}, where the quantum boundary remains largely unclear.
The full implication of this result is open to further examination and interpretation.

\begin{figure}%[!htb]
\centering
\includegraphics[width=1\linewidth]{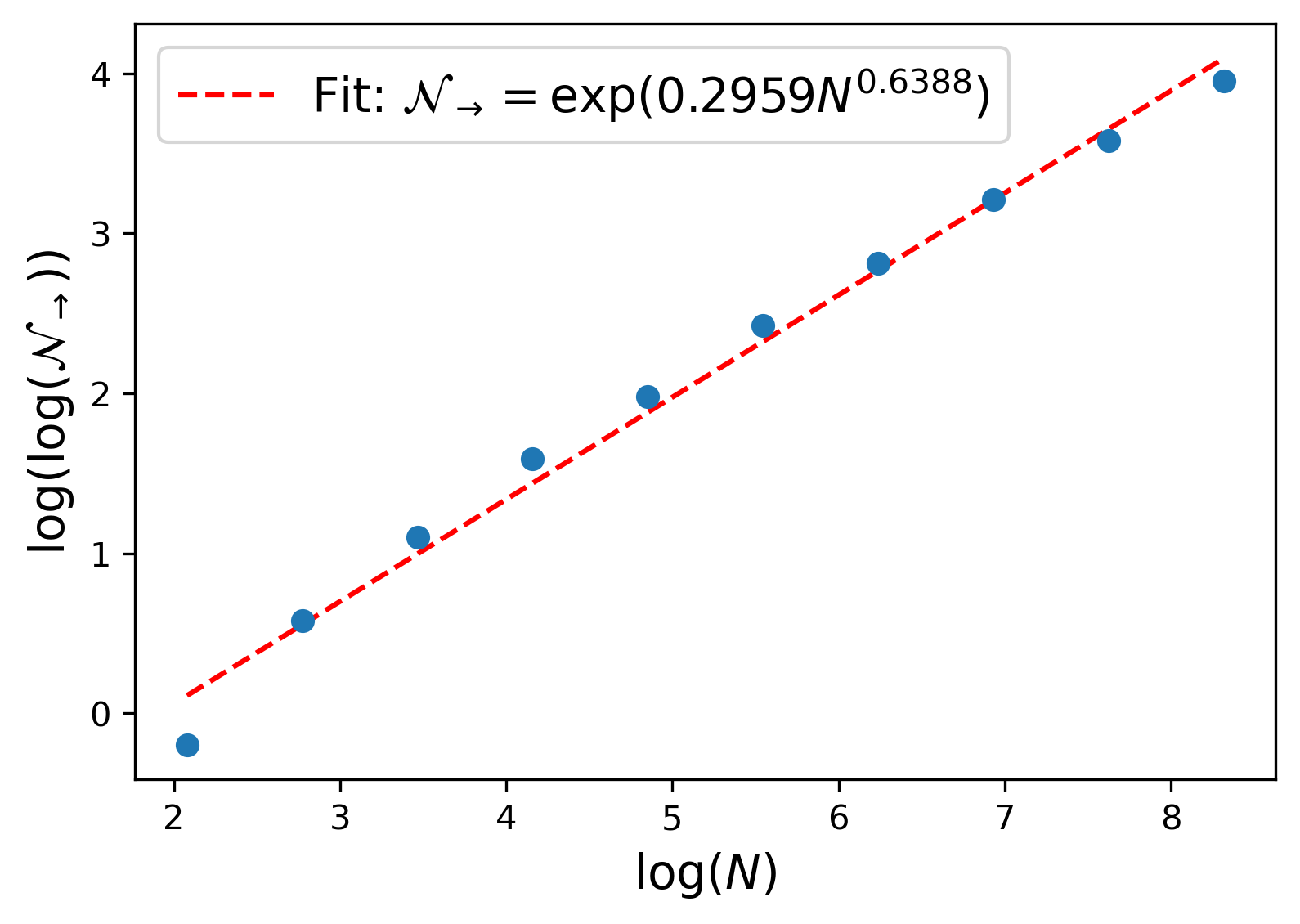}
\caption{\justifying{
Grover circuit's KD-process negativity as a function of $N = 2^n$ ($3 \leq n \leq 12$).
}}
\label{fig: grover KD-process negativity scaling}
\end{figure}

Going beyond the identification of nonclassicality and Markovianity, we apply the classical simulation discussed in Sec. \ref{subsec: simulation final Born estimation} to estimate the final Born probability with $x_K = \omega$.
Since the process is Markovian, we can employ the sampling method following Eq \eqref{eq: born estimate markov expectation form}. 
In this case, we already know that the space complexity is efficient and the sampling complexity scales quadratically with the circuit negativity $\mathcal{N}_{\rightarrow}$ [see Eq. \eqref{eq: circuit negativity}].
We plot the circuit negativity as a function of $N=2^n$ in Fig. \ref{fig: grover KD-process negativity scaling}, and perform a fit to get a relationship of the scaling.

\begin{result}\label{res: Grover KD-process sampling complexity}
To estimate the final outcome probability of $(N=2^n,K = \lfloor \frac{\pi}{4}\sqrt{N}\rfloor)$-Grover circuit using Markov chain Monte Carlo sampling on its associated KD-process, the sampling complexity scales subexponentially with the size of the search sample $N$. 
\end{result}

This relationship can be seen from the fitting as shown in Fig. \ref{fig: grover KD-process negativity scaling}, where we find that $\mathcal{N}_{\rightarrow} \sim e^{o(N)}$.
The subexponential scaling tells us that the sampling complexity is intractable, and thus simulating the outcome of Grover's algorithm with $O(\sqrt{N})$ steps is inefficient classically.
The method presented here provides an explicit manner to bound the amount of additional resources required by classical simulation to emulate the outcomes of quantum computation.
However, it is important to point out that this is based on the quasiprobability Monte Carlo sampling method, and may not be the most optimal simulation method.

Note that a similar calculation can be done using the real-valued or KD quasiprobability representation on Grover's algorithm.
Since the circuit is a closed system, the resulting quasiprobability representation will also be Markovian and thus enables for Markov chain sampling method. 
However, our approach, which utilizes quantum stochastic processes (via KD-processes), provides several advantages. 
Firstly, there is an ambiguity in the, potentially infinite, choice of frame representations to examine the algorithm, in which each will result to a different values of nonpositivity and thus its sampling overhead.
Naturally, it is then optimal to use a frame representation that will minimize the nonpositivity.
Recent works have proposed classical subroutines to reduce the nonpositivity \cite{koukoulekidis2022faster} or by exploiting certain quantum computation structures \cite{park2024extending,hwang2026efficient}, but this problem remains non-trivial to solve in general.

Secondly, the quasiprobability distribution constructed under quasiprobability representations and the KD-process here are defined over different spaces. 
Namely, the former is defined over some arbitrary choice of phase space $\lambda$ while the latter is defined over the outcome space $x$ of the chosen measurement basis $\{|x\rangle\}$.
This resulted to a different interpretation to the trajectories and evolutions of the process. 
For the Grover's singled KD-process $\lkdq{x_K,\dots,x_0}$, the sampling is made over the trajectories $x_0\mapsto x_1 \mapsto \dots \mapsto x_K$ in the basis at which the outcomes of Grover's circuit is observed, i.e., the classical basis.
A stochastic trajectory interpretation \cite{barandes2025stochastic,fankhauser2026interpreting} can be made here based on the evolutions of the single-time marginals and intermediate quasi-stochastic matrices, such as the one shown in Eq. \eqref{eq: grover process marginals and evolutions}, in conjunction with the classical counterpart, such as Eq. \eqref{eq: classical search N=4 evolution}.
On the other hand, sampling over an arbitrary phase space trajectories $\lambda_0 \mapsto \lambda_1 \mapsto \dots \mapsto \lambda_K$ is less straightforward to interpret and relate to simulation of Grover's circuit outcomes. 
Additionally, they entail a difference in the size of their distributions.
For a $d$-dimensional system, the phase space has at least $d^2$ elements while the outcome space has $d$ elements assuming that the measurement basis is complete and orthogonal.
This means that in performing the Monte Carlo classical simulation, the space complexity of sampling from the singled KD-process is quadratically more memory efficient than sampling from the quasiprobability representation.

Finally, we remark that the calculation to the nonpositivity of the Grover's KD-process here is feasible due to the highly structured and repetitive quantities in its quasi-stochastic matrices.
Performing similar calculation using popular choice of quasiprobability representation, such as the discrete Wigner function \cite{gross2006hudson}, does not return quasi-stochastic matrices with an equivalently regular structure.
Hence, the calculation of the nonclassicality remains difficult and inefficient especially with increasing dimension.
As such, we believe that the method presented here provides an alternative, and potentially more efficient, approach to study the classical simulability of quantum computation and algorithms.

%%%%%%%%%%%%%%%%%%%%%%%%%%%%%%%%%%%%%%%%%%%%%%%%%%%%%%%%%%%%%%%%%%%%%%%%%%%%%%%%%%

\section{Conclusions and outlook}

\subsection{Conclusions}

In this paper, we have proposed a novel construction of quantum stochastic processes using Kirkwood-Dirac (KD) quasiprobability, which we refer as KD-processes.
The KD-process is a multi-time joint quasiprobability distribution describing the output statistics of an open or closed quantum process being probed at a sequence of times.
Compared to the previous construction following L{\"u}ders-von Neumann rule, which we refer as LvN-processes, the KD-process always satisfy the Kolmogorov consistency conditions but now can take on nonpositive (negative or non-real) values.
As a result, KD-processes maintain its stochastic trajectories interpretability which is advantageous for simulation purposes.
Moreover, the positivity or nonpositivity of the process becomes the condition at which we regard the quantum process as classical or nonclassical, respectively.
In similar vein to classical stochastic processes, Markovianity or non-Markovianity of the process are defined in close analogy.
Together, these conditions provide a clear and intuitive classifications on the behaviors of the multi-time outcome statistics corresponding to probing the quantum process under some choice of measurement settings at different times (see Fig. \ref{fig: process classifications}).
Although KD-processes, being a quasiprobability distributions, cannot be obtained directly, there exists experiments capable of estimating it, and thus, has an operational notion (see Sec. \ref{subsec: measuring KD-process}).

Our results are two-fold.
The first concerns the efficacy of KD-processes in distinguishing whether the statistics of a quantum process is classical or quantum and Markovian or non-Markovian. 
This is demonstrated through the consistency of the class of quantum dynamics that are well-known to be classical to have positive KD-processes, and those that are Markovian to have Markov KD-processes.
On the classical processes, these correspond to the NCGD and NDGD dynamics, where processes (state and sequence of evolutions) that are generally lacking in a (basis-dependent) coherence and discord in the closed and open setting, respectively. 
In this case the distribution under both constructions (LvN and KD) coincide exactly.

Crucially, we find processes in which its classical statistics can be uncovered by the KD-process, but is missed by the LvN-process.
More specifically, the LvN-process suggests ``quantumness" arising from measurement invasiveness, but the KD-process found that these ``quantumness" can actually be explained by classical temporal correlations. 
In this manner, our notion of classicality is akin to Fine's theorem \cite{fine1982hidden}: if there exists a classical statistics (global joint probability distribution) with its marginals returning the observed behaviors (experimental probabilities), then there exists an underlying classical model behind it; otherwise if the existence of classical statistics is not possible, then the underlying model is nonclassical.
In the context of Bell nonlocality, the underlying classical model corresponds to the hidden variable model satisfying local realism and existence of a consistent classical statistics is equivalent to satisfaction of Bell inequalities. 
Our description using the language of stochastic processes is also compatible with hidden variable theories \cite{aaronson2005quantum} and consistent histories interpretations \cite{goldstein1995linearly,hohenberg2010colloquium}.
As the separation between what is actually classical and quantum is paramount to the identification of genuine quantum advantage in quantum technologies \cite{huang2026vast}, we believe that our approach can be important and useful in determining quantum processes that are genuinely nonclassical.

Another aspect of quantum processes that we have investigated are those that are Markovian.
Markovianity of classical stochastic processes is inherently defined in the multi-time setting, and has been lacking a clear analogue in the quantum regime in terms of its observable statistics.
We show that this notion of Markovianity can be extended straightforwardly for KD-processes and that quantum dynamics satisfying quantum regression formula are indeed Markovian.
Importantly, this demonstration is only possible under the doubled KD-process, where it involves IC measurement operators from two different bases acting on the left and right side of the operators separately at each time, in contrast to the singled KD-process where it only contains statistics over single measurement basis at each time.
This suggests for the need to probe the system with enough measurement bases to contain the necessary information about the quantum state that allows for the distribution to factorize, when the process is Markovian.
However, the manner at which the information is encoded, as reflected from the specific construction of the doubled KD-process, seems to play an important role too.
The full implication arising from this finding is still open to investigation, but we also point out a strong connection between the doubled KD-process construction with KD representations \cite{schmid2024kirkwood}. 

The second part of our results concerns with the classical simulability of multi-time quantum statistics which allows us to quantify the additional costs required to simulate outcomes of quantum processes.
Our approach is based on the Monte Carlo sampling on quasiprobability distributions \cite{stahlke2014quantum,pashayan2015estimating} and we have extended its discussions for the case of Markovian and non-Markovian KD-processes.
To evaluate the hardness of the simulation, we propose space complexity and sampling complexity corresponding to the amount of memory required to store the distributions from which we sample from and the number of samples required to estimate the desired outcomes up to some precision and success probability. 
In general, we find that Markovian KD-processes will lead to a memory complexity that is tractable and allow for simpler computations of their nonclassicality, in which the sampling complexity primarily depends on.

These results and findings culminate in an application to the study of classical versus quantum computations.
In particular, we developed the stochastic processes corresponding to the classical and quantum algorithm solving a common problem.
To this end, we examined the unstructured search problem, where we have found that the classical and quantum stochastic processes share a striking resemblance in terms of their structure.
Both are Markovian, with the quantum one exhibiting negativity in its quasi-stochastic matrices. 
More importantly, utilizing the Monte Carlo sampling, we calculated the sampling complexity, which depends on the degree of nonclassicality of the KD-process.
We find that the nonclassicality scales subexponentially with the search size, which tells us of the classical hardness of simulating the outcomes of Grover's algorithm. 
In other words, classically simulating the outputs of Grover's algorithm in $O(\sqrt{N})$ steps comes with an intractable amount of sampling cost.

\subsection{Outlook}

Stochastic processes are pervasive in nature and their classical formulation in terms of probability distributions provides a robust toolkit for studying their various features and properties.
We believe that our KD-process formalism, acting as a notion of quantum stochastic processes, also share this favorable applicability and usefulness.
Moreover, its full potential should be discussed in tandem with the classical counterpart whenever possible.
As we have discussed in the context of classical versus quantum search algorithms,  one can repeat the same investigations with other algorithms or problems.
Naturally, the next step would be to investigate the stochastic processes of classical and quantum (Shor's) prime factorization algorithms. 
We suspect that the KD-process for Shor's algorithm can be calculated fairly straightforwardly, but there are a lot of choices for the classical algorithm.
The difficulty is also compounded with the need to translate the classical algorithms from its deterministic version to a probabilistic form, which may be highly non-trivial. 
Besides algorithms, a topical study would be to apply it in the field of classical and quantum learning or generative models, where quantum advantages remains debatable and unclear \cite{rudolph2024trainability,hibat2024framework,huang2025generative}.

This work has introduced a new framework for quantum stochastic processes together with its basic properties, but there remains many features that are not yet explored. 
For instance, studying quantum Markov order can tell us the length of the memory effects in non-Markovian processes.
In this case, it would be interesting to show if similar results with Ref. \cite{taranto2019quantum} can obtained, where they showed that there does not exists a non-Markovian quantum process with finite Markov order.
It would also be interesting to study and develop the information-theoretic tools for KD-processes, such as entropy rate, excess entropy, divergences, etc. \cite{cover1991elements}. 
These developments would require investigations into classes of entropic functions that can be well-defined even for KD quasiprobability.
Although it may seem counterintuitive and ill-defined, several works have explored extensions of entropy for (real-valued) quasiprobabilities \cite{brandenburger2022renyi,onggadinata2026ideal,fullwood2026entropy}.
Moreover, considerable progress has been made in this field through the development of majorization theories for quasiprobabilities \cite{koukoulekidis2022constraints,upadhyaya2026majorization}.
Development of these tools would be helpful in studying randomness \cite{chang2026randomness} and statistical complexities \cite{elliott2026causal} in multi-time processes, quantifying genuine quantum memory \cite{berk2021resource}, and more. 

On the foundational side, we believe that KD-processes can unify the notion of quantum stochastic process with spatiotemporal quantum mechanics.
As discussed in Sec. \ref{subsec: kd-process generalizations}, process tensors represent a higher-order quantum map generalization of quantum stochastic processes and can be related to the KD-process formalism using frames \cite{schmid2024kirkwood}.
This will allow us to study their correspondence with KD-processes presented here and expand their applications in quantum many-body systems \cite{donovan2026diagonising}, computational complexity \cite{aloisio2023sampling}, resource theory of processes \cite{berk2021resource}, and more.
It was also briefly alluded that the connection between the doubled KD-process and its corresponding QSOT has not been investigated deeply.
Studies in this direction can be valuable in finding a classical and quantum Bayes rule with close correspondence \cite{cenxin2023quantum,parzygnat2023time}.
Lastly, the nonclassicality of KD-processes is a fundamental measure for nonclassical correlations, but the definitions we used is agnostic whether it is spatial or temporal in nature. 
A clear metric that separates these nonclassical correlations would be valuable in understanding the different contribution and manifestation of spatial and temporal correlations to quantumness.

%%%%%%%%%%%%%%%%%%%%%%%%%%%%%%%%%%%%%%%%%%%%%%%%%%%%%%%%%%%%%%%%%%%%%%%%%%%%%%%%%%

\section*{Acknowledgements}

We thank J\c{e}dzrej Burkat, Seok Hyung Lie, Derek Chang, Nelly Ng, and Agung Budiyono for valuable discussions.
This research is supported by the Ministry of Education, Singapore, under its Academic Research Fund Programme (T2EP50222-0038, RG154/24 and RG182/25). Z.J. is supported by the National Natural Science Foundation of China (Grant No. 12605015), Start-up Grant of Central South University (Grant No. 502045031) and by the Frontier Interdisciplinary Direction ``Quantum Technologies'' Project of Central South University (Grant No. 506010805). 
K.M. acknowledges the support from the Centre for Quantum Technologies grant CQT\_SUTD\_2025\_01 and the Singapore Ministry of Education grant MOE Kick-Starter grant SKI\_2021\_07\_02.

%%%%%%%%%%%%%%%%%%%%%%%%%%%%%%%%%%%%%%%%%%%%%%%%%%%%%%%%%%%%%%%%%%%%%%%%%%%%%%%%%%

\normalem
\bibliography{ref}
\ULforem

%%%%%%%%%%%%%%%%%%%%%%%%%%%%%%%%%%%%%%%%%%%%%%%%%%%%%%%%%%%%%%%%%%%%%%%%%%%%%%

\newpage

\onecolumngrid

\begin{appendix}
\section{Quantum circuits measuring KD-processes}\label{SM: circuit measuring kd-process proof}

\subsection{Quantum circuit with control and flag qubit}

Here, we show the proof of Proposition \ref{prop: circuit measuring KD process}, where the circuit proposed in Fig. \ref{fig: dKD-process circuit measure complete} can be used to estimate the doubled KD-process $\dkdq{x_K,\dots,x_0;y_K,\dots,y_0}$.

\begin{proof}
In the beginning, the total state is given by
\begin{align}
\rho^{\text{CSEF}_0} = |+\rangle\langle +|_\text{C}\otimes \eta^{\text{SE}}_{t_0} \otimes |0\rangle\langle 0|_{\text{F}_0} = \frac{1}{2}\begin{bmatrix}
\eta^{\text{SE}}_{t_0} \otimes |0\rangle\langle 0|_{\text{F}_0} & \eta^{\text{SE}}_{t_0} \otimes |0\rangle\langle 0|_{\text{F}_0} \\ \eta^{\text{SE}}_{t_0} \otimes |0\rangle\langle 0|_{\text{F}_0} & \eta^{\text{SE}}_{t_0} \otimes |0\rangle\langle 0|_{\text{F}_0}
\end{bmatrix}_{\text{C}}
\end{align}
where in the latter we have expanded them in terms of the block basis of the control qubit, $\{|0\rangle_{\text{C}},|1\rangle_{\text{C}}\}$. 
Applying the controlled unitary, we find
\begin{align}
& CV^{\text{SF}_0}_{x_0;y_0} \rho^{\text{CSEF}_0} (CV^{\text{SF}_0}_{x_0;y_0})^\dagger \nonumber \\
& = \begin{bmatrix}
V^{\text{SF}_0}(\Pi^{(x_0)}) \otimes \one_{\text{E}} & 0 \\ 0 & V^{\text{SF}_0}(\Pi^{(y_0)}) \otimes \one_{\text{E}}
\end{bmatrix}_{\text{C}} 
 \frac{1}{2}\begin{bmatrix}
\eta^{\text{SE}}_{t_0} \otimes |0\rangle\langle 0|_{\text{F}_0} & \eta^{\text{SE}}_{t_0} \otimes |0\rangle\langle 0|_{\text{F}_0} \\ \eta^{\text{SE}}_{t_0} \otimes |0\rangle\langle 0|_{\text{F}_0} & \eta^{\text{SE}}_{t_0} \otimes |0\rangle\langle 0|_{\text{F}_0}
\end{bmatrix}_{\text{C}}\begin{bmatrix}
V^{\text{SF}_0}(\Pi^{(x_0)}) \otimes \one_{\text{E}} & 0 \\ 0 & V^{\text{SF}_0}(\Pi^{(y_0)}) \otimes \one_{\text{E}}
\end{bmatrix}_{\text{C}} \nonumber \\
& = \frac{1}{2}\begin{bmatrix}
V^{\text{SF}_0}(\Pi^{(x_0)})(\eta^{\text{SE}}_{t_0} \otimes |0\rangle\langle 0|_{\text{F}_0})V^{\text{SF}_0}(\Pi^{(x_0)}) & V^{\text{SF}_0}(\Pi^{(x_0)})(\eta^{\text{SE}}_{t_0} \otimes |0\rangle\langle 0|_{\text{F}_0})V^{\text{SF}_0}(\Pi^{(y_0)}) \\
V^{\text{SF}_0}(\Pi^{(y_0)})(\eta^{\text{SE}}_{t_0} \otimes |0\rangle\langle 0|_{\text{F}_0})V^{\text{SF}_0}(\Pi^{(x_0)}) & V^{\text{SF}_0}(\Pi^{(y_0)})(\eta^{\text{SE}}_{t_0} \otimes |0\rangle\langle 0|_{\text{F}_0})V^{\text{SF}_0}(\Pi^{(y_0)})
\end{bmatrix}_{\text{C}} \nonumber \\
& = \frac{1}{2}\begin{bmatrix}
\substack{\Pi^{(x_0)}\eta^{\text{SE}}_{t_0} \Pi^{(x_0)}\otimes |1\rangle\langle 1|_{\text{F}_0} + \Pi^{(x_0)}\eta^{\text{SE}}_{t_0} (\one-\Pi^{(x_0)})\otimes |1\rangle\langle 0|_{\text{F}_0} \\ + (\one-\Pi^{(x_0)})\eta^{\text{SE}}_{t_0} \Pi^{(x_0)}\otimes |0\rangle\langle 1|_{\text{F}_0} + (\one-\Pi^{(x_0)})\eta^{\text{SE}}_{t_0}(\one-\Pi^{(x_0)})\otimes |0\rangle\langle 0|_{\text{F}_0}} & \substack{\Pi^{(x_0)}\eta^{\text{SE}}_{t_0} \Pi^{(y_0)}\otimes |1\rangle\langle 1|_{\text{F}_0} + \Pi^{(x_0)}\eta^{\text{SE}}_{t_0} (\one-\Pi^{(y_0)})\otimes |1\rangle\langle 0|_{\text{F}_0} \\ + (\one-\Pi^{(x_0)})\eta^{\text{SE}}_{t_0} \Pi^{(y_0)}\otimes |0\rangle\langle 1|_{\text{F}_0} + (\one-\Pi^{(x_0)})\eta^{\text{SE}}_{t_0}(\one-\Pi^{(y_0)})\otimes |0\rangle\langle 0|_{\text{F}_0}} \\ 
 & \\
\substack{\Pi^{(y_0)}\eta^{\text{SE}}_{t_0} \Pi^{(x_0)}\otimes |1\rangle\langle 1|_{\text{F}_0} + \Pi^{(y_0)}\eta^{\text{SE}}_{t_0} (\one-\Pi^{(x_0)})\otimes |1\rangle\langle 0|_{\text{F}_0} \\ + (\one-\Pi^{(y_0)})\eta^{\text{SE}}_{t_0} \Pi^{(x_0)}\otimes |0\rangle\langle 1|_{\text{F}_0} + (\one-\Pi^{(y_0)})\eta^{\text{SE}}_{t_0}(\one-\Pi^{(x_0)})\otimes |0\rangle\langle 0|_{\text{F}_0}} & \substack{\Pi^{(y_0)}\eta^{\text{SE}}_{t_0} \Pi^{(y_0)}\otimes |1\rangle\langle 1|_{\text{F}_0} + \Pi^{(y_0)}\eta^{\text{SE}}_{t_0} (\one-\Pi^{(y_0)})\otimes |1\rangle\langle 0|_{\text{F}_0} \\ + (\one-\Pi^{(y_0)})\eta^{\text{SE}}_{t_0} \Pi^{(y_0)}\otimes |0\rangle\langle 1|_{\text{F}_0} + (\one-\Pi^{(y_0)})\eta^{\text{SE}}_{t_0}(\one-\Pi^{(y_0)})\otimes |0\rangle\langle 0|_{\text{F}_0}}
\end{bmatrix}_{\text{C}}
\end{align}
where we note that the projectors $\Pi^{(x_0)},\Pi^{(y_0)}$ only act on the system S and that $V^{\text{SF}}(P)^\dagger = V^{\text{SF}}(P)$ for any PVM $P$.
Measuring the flag qubit F$_0$ on computational basis and post-selecting on the outcome $|1\rangle$, the resulting (unnormalized) state and subsequent action by system-environment evolution gives us
\begin{align}
\frac{1}{2}
\begin{bmatrix}
\Pi^{(x_0)}\eta^{\text{SE}}_{t_0}\Pi^{(x_0)} & \Pi^{(x_0)}\eta^{\text{SE}}_{t_0}\Pi^{(y_0)} \\ \Pi^{(y_0)}\eta^{\text{SE}}_{t_0}\Pi^{(x_0)} & \Pi^{(y_0)}\eta^{\text{SE}}_{t_0}\Pi^{(y_0)}
\end{bmatrix}_{\text{C}} \xlongrightarrow{\mathcal{U}_{t_1,t_0}} \begin{bmatrix}
\mathcal{U}_{t_1,t_0}\circ \mathcal{P}^{(x_0)}[\eta^{\text{SE}}_{t_0}] & \mathcal{U}_{t_1,t_0}\circ \dmeas{x_0;y_0}[\eta^{\text{SE}}_{t_0}] \\ \mathcal{U}_{t_1,t_0}\circ \dmeas{y_0;x_0}[\eta^{\text{SE}}_{t_0}] & \mathcal{U}_{t_1,t_0}\circ \mathcal{P}^{(y_0)}[\eta^{\text{SE}}_{t_0}]
\end{bmatrix}_{\text{C}}\, .
\end{align}
We can then see that by repeating this sequence of initializing the flag qubit with $|0\rangle$, applying the control unitary to encode the probing measurements $(x_k;y_k)$, and post-selecting on the outcome $|1\rangle$ on the flag, we can encode the desired component of the doubled KD-process in the off-diagonal elements of the control qubit.
After the post-selection, the flag qubit can be reset $|1\rangle \to |0\rangle$ to be used again for the next sequence.
Thus, applying this sequence $K$ times, the (unnormalized) final state of the control qubit is given by
\begin{equation}
\rho^{\text{C}}_{\text{final}} = \frac{1}{2}\begin{bmatrix}
\lvn{x_K,\dots,x_0} & \dkdq{x_K,\dots,x_0;y_K,\dots,y_0} \\ \dkdq{y_K,\dots,y_0;x_K,\dots,x_0} & \lvn{y_K,\dots,y_0}
\end{bmatrix}
\end{equation}
Finally, measuring the expectation value with respect to $X = |0\rangle \langle 1|_{\text{C}} + |1\rangle \langle 0|_{\text{C}}$ and $-Y = i|0\rangle \langle 1|_{\text{C}} - i|1\rangle \langle 0|_{\text{C}}$ gives us the real and imaginary component of $\dkdq{x_K,\dots,x_0;y_K,\dots,y_0}$:
\begin{align}
\tr{X\rho^{\text{C}}_{\text{final}}} & = \text{Re}\left[\dkdq{x_K,\dots,x_0;y_K,\dots,y_0}\right] \nonumber \\
\tr{-Y\rho^{\text{C}}_{\text{final}}} & = \text{Im}\left[\dkdq{x_K,\dots,x_0;y_K,\dots,y_0}\right] 
\end{align}
where we recall that $\dkdq{y_K,\dots,y_0;x_K,\dots,x_0}^* = \dkdq{x_K,\dots,x_0;y_K,\dots,y_0}$.

\end{proof}

Note that for this to work it requires a successful runs of post-selecting the outcomes $111\dots 1$ on the flag qubits F$_0$F$_1$F$_2\dots$F$_K$.
This occurs with the probability of 
\begin{equation}
p_{\text{succ}} = \tr{\rho^{\text{C}}_{\text{final}}} = \frac{1}{2}\left[\lvn{x_K,\dots,x_0} + \lvn{y_K,\dots,y_0}\right]\, .
\end{equation}
Finally, we remark that if $P$ is not a PVM, then $V^{\text{SF}}(P)$ is no longer a unitary.
Thus, if the KD-process corresponds to measurements that are non-PVM, additional modification is required in the quantum circuit. 

\subsection{Quantum circuit with cycle test algorithm}

As mentioned briefly in the main text, there exists another quantum circuit to measure KD quasiprobabilities based on the cycle test algorithm.
This method is initially proposed to measure Bargmann invariants -- a quantity closely related to $\kappa$-extended KD distributions \cite{wagner2024quantum}. 
However, the $\kappa$-extended KD distributions [see e.g. Eq. \eqref{eq: k-extended KD distribution}] does not contain any intermediate evolutions at different times.
An extension to measure the KD representations of a unitary has been discussed in \cite{burkat2026classification}.
We further extend this result to measure the doubled KD-process of a closed quantum system with unitary evolutions.

\begin{figure*}[!htb]
\begin{subfigure}[b]{0.7\linewidth}
\begin{center}
\resizebox{0.7\columnwidth}{!}{
\begin{quantikz}
\lstick{$|0\rangle$} & \gate{H} & & & & \ctrl{1} & & \gate{P^s} & \gate{H} & \meter{z}  \\
\lstick{$|\psi_0\rangle$} & \gate{U_1} & \gate{U_2} & \quad \ldots \quad & \gate{U_K} & \gate[9, style={fill=yellow}]{C_{2K+3}} & & \\
\lstick{$|x_0\rangle$} & \gate{U_1} & \gate{U_2} & \quad \ldots \quad  & \gate{U_K} & & & \\
\lstick{$|x_1\rangle$} & & \gate{U_2} & \quad \ldots \quad  & \gate{U_K} & & & \\
\vdots \\
\lstick{$|x_K\rangle$} & & & \quad \ldots \quad   & \gate{U_K} & & & \\
\lstick{$|y_K\rangle$} & & & \quad \ldots \quad   & \gate{U_K} & & & \\
\vdots \\
\lstick{$|y_1\rangle$} & & \gate{U_2} & \quad \ldots \quad  & \gate{U_K} & & & \\
\lstick{$|y_0\rangle$} & \gate{U_1} & \gate{U_2} & \quad \ldots \quad  & \gate{U_K} & & &
\end{quantikz}
}
\end{center}
\caption{}
\end{subfigure}
\begin{subfigure}{0.29\linewidth}
\begin{center}
\begin{quantikz}
& & \ctrl{1} & \\
& \qwbundle{n} & \gate[1, style={fill=yellow}]{C_n} &
\end{quantikz} \\ \vspace{1em} \rotatebox[origin=c]{90}{\Large{=}} \vspace{1em} \\
\begin{quantikz}
& \ctrl{2} & \ctrl{3} & \quad \ldots \quad & \ctrl{5} & \\
\lstick[5]{$n$} & \targX{} & & \quad \ldots \quad & &\\
& \targX{} & \targX{} & \quad \ldots \quad & & \\
& & \targX{} & \quad \ldots \quad & & \\
& & &  \quad \ldots \quad & \targX{} & \\ 
& & &  \quad \ldots \quad & \targX{} &
\end{quantikz}
\end{center}
\caption{}
\end{subfigure}
\caption{\justifying{
(a) Quantum circuit to measure doubled KD-process corresponding to a closed system with unitary evolutions. Each of the sharp measurement operators are treated as an initialized state undergoing their respective sequence of future evolutions, $\mathcal{U}_{t_j,t_{j-1}}(\bullet) = U_{j}\bullet U_j^\dagger$, from the time at which they are introduced. The controlled-$C_n$ (in yellow) is the cycle gate containing cascading controlled SWAP gates, as shown in (b). The top rail acts as the ancilla that encodes all the interferences in the KD distributions due to the cycle gates. The gate $P = \text{diag}(1,i)$ represents the phase gate with the switch $s=0$ ($s=1$) returning the real (imaginary) components of the KD-process.
}}
\label{fig: cycle test circuit measuring KD-process}
\end{figure*}
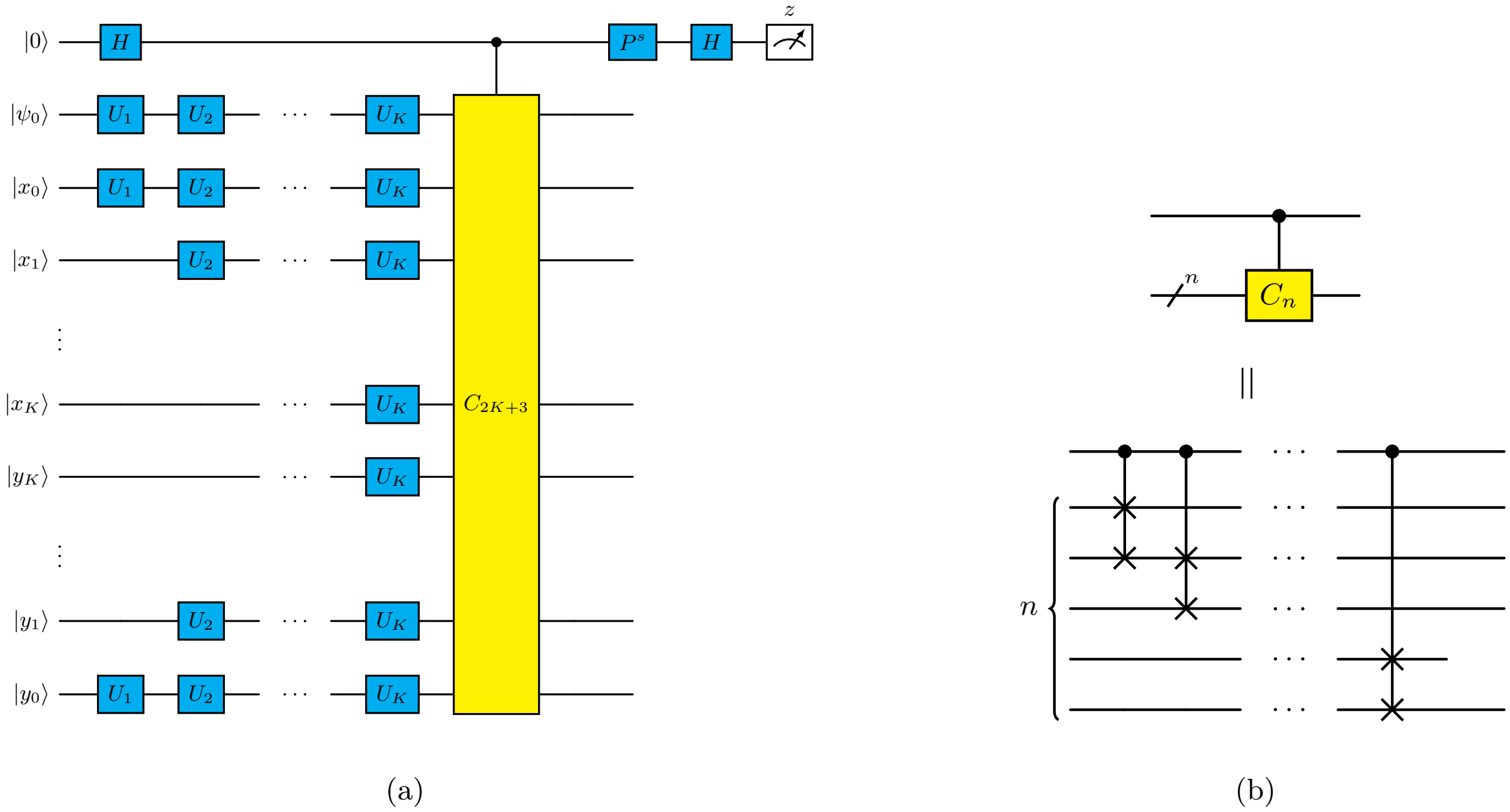

\begin{proposition}\label{prop: cycle test measuring KD process}
The doubled KD-process corresponding to a closed quantum system with an initial pure state and unitary evolutions, $(|\psi_0\rangle\langle \psi_0|, \{\mathcal{U}_{t_j,t_{j-1}}\})$, can be directly measured from the outcome probabilities of the circuit in Fig. \ref{fig: cycle test circuit measuring KD-process}. 
\end{proposition}

\begin{proof}
Let us first demonstrate it for the 3-time case ($K=2$), where the target doubled KD-process is given by
\begin{eqnarray}
\dkdq{x_2x_1x_0;y_2y_1y_0} &=& \tr{\Pi^{(x_2)}\mathcal{U}_{t_2,t_1}(\Pi^{(x_1)}\mathcal{U}_{t_1,t_0}(\Pi^{(x_0)}|\psi_0\rangle \langle \psi_0|\Pi^{(y_0)})\Pi^{(y_1)})\Pi^{(y_2)}} \nonumber \\
&=& \langle y_2|x_2\rangle \langle x_2|U_2|x_1\rangle \langle x_1|U_1|x_0\rangle \langle x_0|\psi_0\rangle \langle \psi_0|y_0\rangle \langle y_0|U_1^\dagger|y_1\rangle \langle y_1|U_2^\dagger|y_2\rangle\, .
\end{eqnarray}
This KD-process can be estimated from measurement probabilities of the qubit on the top rail of Fig. \ref{fig: cycle test circuit measuring KD-process}.
The state of the whole systems prior to the cycle gate reads
\begin{equation}
|\Psi\rangle = |+,\tilde{\psi}_0,\tilde{x}_0,\tilde{x}_1,x_2,y_2,\tilde{y}_1,\tilde{y}_0\rangle = \frac{1}{\sqrt{2}}\big(|0\rangle + |1\rangle \big) \otimes |\tilde{\psi}_0,\tilde{x}_0,\tilde{x}_1,x_2,y_2,\tilde{y}_1,\tilde{y}_0\rangle\, ,
\end{equation}
where we have use the following shorthand notations
\begin{eqnarray}
|\tilde{\psi}_0\rangle & = & U_2U_1|\psi_0\rangle \nonumber \\
|\tilde{x}_k\rangle &=& U_{K}U_{K-1}\dots U_{k+2}U_{k+1}|x_k\rangle\, 
\end{eqnarray}
and similarly for $|\tilde{y}_k\rangle$. 
The state after the cycle gate reads
\begin{equation}
|\Psi'\rangle = \frac{1}{\sqrt{2}}\Big(|0,\tilde{\psi}_0,\tilde{x}_0,\tilde{x}_1,x_2,y_2,\tilde{y}_1,\tilde{y}_0\rangle + |1,\tilde{x}_0,\tilde{x}_1,x_2,y_2,\tilde{y}_1,\tilde{y}_0,\tilde{\psi}_0\rangle\Big)\, .
\end{equation}
Since the rest of the circuit only involves the first qubit system, we trace out the remaining systems to obtain
\begin{eqnarray}
\rho_{q_0} = \text{Tr}_{\mathcal{H}\backslash\mathcal{H}_0}(|\Psi'\rangle\langle\Psi'|) & = & \frac{1}{2}\Big(|0\rangle\langle 0|\times \langle \tilde{\psi}_0,\tilde{x}_0,\tilde{x}_1,x_2,y_2,\tilde{y}_1,\tilde{y}_0| \tilde{\psi}_0,\tilde{x}_0,\tilde{x}_1,x_2,y_2,\tilde{y}_1,\tilde{y}_0\rangle \nonumber \\
& & + |0\rangle\langle 1| \times \langle \tilde{x}_0,\tilde{x}_1,x_2,y_2,\tilde{y}_1,\tilde{y}_0,\tilde{\psi}_0|\tilde{\psi}_0,\tilde{x}_0,\tilde{x}_1,x_2,y_2,\tilde{y}_1,\tilde{y}_0\rangle \nonumber \\
& & + |1\rangle \langle 0| \times \langle \tilde{\psi}_0,\tilde{x}_0,\tilde{x}_1,x_2,y_2,\tilde{y}_1,\tilde{y}_0|\tilde{x}_0,\tilde{x}_1,x_2,y_2,\tilde{y}_1,\tilde{y}_0,\tilde{\psi}_0\rangle \nonumber \\
& & + |1\rangle \langle 1| \times \langle \tilde{x}_0,\tilde{x}_1,x_2,y_2,\tilde{y}_1,\tilde{y}_0,\tilde{\psi}_0|\tilde{x}_0,\tilde{x}_1,x_2,y_2,\tilde{y}_1,\tilde{y}_0,\tilde{\psi}_0\rangle \nonumber \Big) \\
&=& \frac{1}{2}\Big(|0\rangle \langle 0| + \gamma|0\rangle\langle 1| + \gamma^*|1\rangle\langle 0| + |1\rangle \langle 1|\Big)
\end{eqnarray}
where
\begin{eqnarray}
\gamma &=& \langle \tilde{x}_0,\tilde{x}_1,x_2,y_2,\tilde{y}_1,\tilde{y}_0,\tilde{\psi}_0|\tilde{\psi}_0,\tilde{x}_0,\tilde{x}_1,x_2,y_2,\tilde{y}_1,\tilde{y}_0\rangle \nonumber \\
&=& \langle \tilde{x}_0|\tilde{\psi}_0\rangle \langle \tilde{x}_1|\tilde{x}_0\rangle \langle x_2|\tilde{x}_1\rangle \langle y_2|x_2\rangle \langle \tilde{y}_1|y_2\rangle \langle \tilde{y}_0|\tilde{y}_1\rangle \langle \tilde{\psi}_0|\tilde{y}_0\rangle \nonumber \\
&=& \langle x_0|U_1^\dagger U_2^\dagger U_2 U_1|\psi_0\rangle \langle x_1|U_2^\dagger U_2U_1|x_0\rangle \langle x_2|U_2|x_1\rangle \langle y_2|x_2\rangle \langle y_1|U_2^\dagger|y_2\rangle \langle y_0|U_1^\dagger U_2^\dagger U_2|y_1\rangle \langle \psi_0|U_1^\dagger U_2^\dagger U_2U_1|y_0\rangle \nonumber \\
&=& \langle x_0|\psi_0\rangle \langle x_1|U_1|x_0\rangle \langle x_2|U_2|x_1\rangle \langle y_2|x_2\rangle \langle y_1|U_2^\dagger|y_2\rangle \langle y_0|U_1^\dagger|y_1\rangle \langle \psi_0|y_0\rangle \nonumber \\
&|& \text{rearrange the product terms} \nonumber \\
&=& \langle y_2|x_2\rangle \langle x_2|U_2|x_1\rangle \langle x_1|U_1|x_0\rangle \langle x_0|\psi_0\rangle \langle \psi_0|y_0\rangle \langle y_0|U_1^\dagger|y_1\rangle \langle y_1|U_2^\dagger|y_2\rangle \nonumber \\
&=& \dkdq{x_2x_1x_0;y_2y_1y_0}
\end{eqnarray}
Letting the state passes through the remaining gates and performing computational basis measurement at the end, we find that
\begin{eqnarray}
\text{Pr}(z=0) &=& \frac{1}{4}\Big(2 + (-i)^s\gamma + (i)^s\gamma^* \Big) \nonumber \\
&=& \begin{cases}
\frac{1}{2}\left(1 + \text{Re}\big[ \dkdq{x_2x_1x_0;y_2y_1y_0}\big]\right)\, \quad s=0 \\
\frac{1}{2}\left(1 + \text{Im}\big[ \dkdq{x_2x_1x_0;y_2y_1y_0}\big]\right)\, \quad s=1
\end{cases}
\end{eqnarray}
Thus, we can estimate $\dkdq{x_2x_1x_0;y_2y_1y_0}$ from the measurement probabilities using the circuit in Fig. \ref{fig: cycle test circuit measuring KD-process}.

The proof for doubled KD-process of arbitrary length $K$ follows accordingly but can be tedious.
\end{proof}

We remark that the proof relies on cancellations of the unitary components using the identity $U^\dagger U = \one$. 
As a result, attempts to show that this circuit can be used to estimate KD-processes with CPTP maps may require additional modifications.
Moreover, generalizing it to estimate KD-processes of an open quantum process appears to be non-trivial.
Hence, the method presented in the previous section remains more universal for any types of quantum process.

\section{Proofs for the classicality of NCGD and NDGD dynamics}\label{SM: NCGD and NDGD classicallity proofs}

Here, we provide the proofs for the results in Sec. \ref{sec: classical kd-processes} on the classicality of KD-processes for NCGD and NDGD dynamics. 
We start with the proof for Theorem \ref{thm: classical NCGD KD process}.

\begin{proof}
Note that under LvN-process, NCGD dynamics will correspond to a classical and Markovian process, and conversely classical and Markovian processes can be described by an NCGD dynamics (see \cite[Theorem 1]{milz2020when}).
Accordingly, one can reproduce the same statistics by defining an equivalent quantum process $(\tilde{\rho}_{t_0},\{\tilde{\Lambda}_{t_j,t_{j-1}}\}_{j=1}^K)$ with initial state 
\begin{equation}
\tilde{\rho}_{t_0} = \sum_{x_0}P(x_0)\Pi^{(x_0)}
\end{equation}
and maps obeying
\begin{equation}
\tilde{\Lambda}_{t_j,t_{j-1}}\left[|x_{j-1}\rangle \langle x'_{j-1}|\right] = \delta_{x_{j-1},x'_{j-1}}\sum_{x_{j}} \lvn{x_{j}|x_{j-1}}\Pi^{(x_j)}
\end{equation}
where
\begin{eqnarray}
\lvn{x_j|x_{j-1}} &=& \frac{\tr{\mathcal{P}^{(x_j)} \circ \tilde{\Lambda}_{t_j,t_{j-1}} \circ \mathcal{P}^{(x_{j-1})}(\tilde{\rho}_{t_{j-1}})}}{\tr{\mathcal{P}^{(x_{j-1})}(\tilde{\rho}_{t_{j-1}})}} \nonumber \\
&=& \frac{\tr{\mathcal{P}^{(x_j)} \circ \tilde{\Lambda}_{t_j,t_{j-1}}\left( \sum_{x'_{j-1}}\langle x'_{j-1}|\tilde{\rho}_{t_{j-1}}|x'_{j-1}\rangle\Pi^{(x_{j-1})}\Pi^{(x'_{j-1})}\Pi^{(x_{j-1})}\right)}}{\tr{\Pi^{(x_{j-1})}\tilde{\rho}_{t_{j-1}}\Pi^{(x_{j-1})}}} \nonumber \\
&=& \frac{\tr{\mathcal{P}^{(x_j)} \circ \tilde{\Lambda}_{t_j,t_{j-1}}\left( \sum_{x'_{j-1}}\tr{\Pi^{(x'_{j-1})}\tilde{\rho}_{t_{j-1}}}\Pi^{(x_{j-1})}\delta_{x_{j-1},x'_{j-1}}\right)}}{\tr{\Pi^{(x_{j-1})}\tilde{\rho}_{t_{j-1}}}} \nonumber \\
&=& \frac{\tr{\mathcal{P}^{(x_j)} \circ \tilde{\Lambda}_{t_j,t_{j-1}}\left(\tr{\Pi^{(x_{j-1})}\tilde{\rho}_{t_{j-1}}}\Pi^{(x_{j-1})}\right)}}{\tr{\Pi^{(x_{j-1})}\tilde{\rho}_{t_{j-1}}}} \nonumber \\
&=& \tr{\mathcal{P}^{(x_j)}\circ \tilde{\Lambda}_{t_j,t_{j-1}}\left(\Pi^{(x_{j-1})}\right)} \nonumber \\
&=& \tr{\Pi^{(x_j)}\tilde{\Lambda}_{t_j,t_{j-1}}\left(\Pi^{(x_{j-1})}\right)}\, .
\end{eqnarray}
The statistics of this quantum process can then be reproduced equivalently by KD-processes.
Using similar derivation as the above, we find
\begin{eqnarray}
\lkdq{x_j|x_{j-1}} &=& \frac{\lkdq{x_j,x_{j-1}}}{P(x_{j-1})} \nonumber \\
&=& \frac{\tr{\overleftarrow{\mathcal{P}}^{(x_j)} \circ \Tilde{\Lambda}_{t_j,t_{j-1}} (\Pi^{(x_{j-1})} \Tilde{\rho}_{t_{j-1}})}}{\tr{\Pi^{(x_{j-1})} \Tilde{\rho}_{t_{j-1}}}} \nonumber \\
&=& \frac{\tr{\Pi^{(x_j)}\tilde{\Lambda}_{t_j,t_{j-1}}\left(\sum_{x'_{j-1}}\tr{\Pi^{(x'_{j-1})}\tilde{\rho}_{t_{j-1}}}\Pi^{(x_{j-1})}\delta_{x_{j-1},x'_{j-1}}\right)}}{\tr{\Pi^{(x_{j-1})}\tilde{\rho}_{t_{j-1}}}} \nonumber \\
&=& \tr{\Pi^{(x_j)}\tilde{\Lambda}_{t_j,t_{j-1}}\left(\Pi^{(x_{j-1})}\right)} \nonumber \\
&=& \lvn{x_j|x_{j-1}}\, .
\end{eqnarray}
Thus, the conditional KD distributions are exactly equal to the conditional LvN distributions at all times, and hence they are always positive.
Lastly, we can show that using the identified maps and initial state, the joint KD distribution has a Markov chain decomposition:
\begin{eqnarray}
\lkdq{x_K,\dots,x_0} &=& \tr{\overleftarrow{\mathcal{P}}^{(x_K)}\circ \tilde{\Lambda}_{t_K,t_{K-1}}\circ \dots \circ \tilde{\Lambda}_{t_1,t_0}\left(\Pi^{(x_0)}\tilde{\rho}_{t_0}\right)} \nonumber \\
&=& \tr{\overleftarrow{\mathcal{P}}^{(x_K)}\circ \tilde{\Lambda}_{t_K,t_{K-1}}\circ \dots \circ \tilde{\Lambda}_{t_1,t_0}\left(\sum_{x'_0}P(x'_0)\underbrace{\Pi^{(x_0)}\Pi^{(x'_0)}}_{\Pi^{(x_0)}\delta_{x_0,x'_0}}\right)} \nonumber \\
&=& \tr{\overleftarrow{\mathcal{P}}^{(x_K)}\circ \tilde{\Lambda}_{t_K,t_{K-1}}\circ \dots \circ \tilde{\Lambda}_{t_1,t_0}\left(\Pi^{(x_0)}\right)}P(x_0) \nonumber \\
&=& \tr{\overleftarrow{\mathcal{P}}^{(x_K)}\circ \tilde{\Lambda}_{t_K,t_{K-1}}\circ \dots \circ \Pi^{(x_1)}\left(\sum_{x'_1}\lvn{x'_1|x_0}\Pi^{(x_1')}\right)}P(x_0) \nonumber \\
&=& \tr{\Pi^{(x_K)}\tilde{\Lambda}_{t_K,t_{K-1}}\circ \dots \circ \tilde{\Lambda}_{t_2,t_1}\left(\Pi^{(x_1)}\right)}\lvn{x_1|x_0}P(x_0) \nonumber \\
& \vdots & \nonumber \\
&=& \underbrace{\tr{\Pi^{(x_K)}}}_{1}\lvn{x_K|x_{K-1}}\lvn{x_{K-1}|x_{K-2}}\dots \lvn{x_1|x_0}P(x_0) \nonumber \\
&=& \lkdq{x_K|x_{K-1}}\lkdq{x_{K-1}|x_{K-2}}\dots \lkdq{x_1|x_0}P(x_0)\, .
\end{eqnarray}
As seen, the KD-process is exactly the same as the LvN-process for all outcomes. 
Hence, the classicality and Markovianity of NCGD dynamics are also observed under KD-process.
\end{proof}

Next, we show the proof for Theorem \ref{thm: classical NDGD KD process}.

\begin{proof}
As shown in \cite[Theorem 3-4]{milz2020when}, the LvN-process corresponding to the NDGD dynamics is classical and non-Markovian, and for general classical non-Markovian processes one can describe its underlying process by an NDGD dynamics in a dilated form. 
As such, the statistics can be reproduced by the dynamical process $(\tilde{\eta}^{\text{SE}}_{t_0}, \{\tilde{\Gamma}_{t_j,t_{j-1}}\})$ with $\tilde{\eta}^{\text{SE}}_{t_0} = \Delta_{t_0}[\eta^{\text{SE}}_{t_0}]$ and $\tilde{\Gamma}_{t_j,t_{j-1}} = \Delta_{t_j}\circ \Gamma_{t_j,t_{j-1}} \circ \Delta_{t_{j-1}}$, where $\Delta_{t_j}(\bullet ) = \sum_{x_j}\mathcal{P}^{(x_j)}(\bullet)$ is the completely dephasing map acting only on the system.
Notice that 
\begin{eqnarray}
\lmeas{x_j} \circ \Delta_{t_j}[\bullet] &=& \lmeas{x_j}\left[\sum_{x_j'}\Pi^{(x_j')}\bullet \Pi^{(x_j')}\right] \nonumber \\
&=& \sum_{x_j'}\Pi^{(x_j)}\Pi^{(x_j')}\bullet \Pi^{(x_j')} \nonumber \\
&=& \sum_{x_j'}\delta_{x_j,x_{j}'}\Pi^{(x_j)}\bullet \Pi^{(x_j')} \nonumber \\
&=& \Pi^{(x_j)}\bullet \Pi^{(x_j)} = \mathcal{P}^{(x_j)}[\bullet]\, .
\end{eqnarray}
Moreover, it is easy to see that
\begin{equation}
\mathcal{P}^{(x_j)} = \mathcal{P}^{(x_j)} \circ \Delta_{t_j} = \Delta_{t_j}\circ \mathcal{P}^{(x_j)}\, .
\end{equation}
Hence. the equivalence between KD-process and LvN-process can be shown straightforwardly for NDGD dynamics:
\begin{eqnarray}
\lkdq{x_K,\dots,x_0} &=& \tr{\left(\lmeas{x_K}\otimes \mathcal{I}^{\text{E}}\right)\circ \tilde{\Gamma}_{t_K,t_{K-1}} \circ \dots \circ \tilde{\Gamma}_{t_1,t_0}\circ \left(\lmeas{x_0}\otimes \mathcal{I}^\text{E}\right)\left[\tilde{\eta}^{\text{SE}}_{t_0}\right]} \nonumber \\
&=& \tr{\left(\lmeas{x_K}\otimes \mathcal{I}^\text{E}\right)\circ \Delta_{t_K} \circ \Gamma_{t_K,t_{K-1}} \circ \Delta_{t_{K-1}} \circ \dots \circ \Delta_{t_{1}} \circ \Gamma_{t_1,t_0}\circ \Delta_{t_0} \circ \left(\lmeas{x_0}\otimes \mathcal{I}^\text{E}\right) \circ \Delta_{t_0} \left[\eta^{\text{SE}}_{t_0}\right]} \nonumber \\
&=& \tr{\left(\mathcal{P}^{(x_K)}\otimes \mathcal{I}^\text{E}\right) \circ \Gamma_{t_K,t_{K-1}} \circ \Delta_{t_{K-1}} \circ \dots \circ \Gamma_{t_1,t_0}\circ \Delta_{t_0} \left(\mathcal{P}^{(x_0)}\otimes \mathcal{I}^\text{E}\right) \left[\eta^{\text{SE}}_{t_0}\right]} \nonumber \\
&=& \tr{\left(\mathcal{P}^{(x_K)}\otimes \mathcal{I}^\text{E}\right) \circ \Gamma_{t_K,t_{K-1}} \circ \dots \circ \Gamma_{t_1,t_0} \left(\mathcal{P}^{(x_0)}\otimes \mathcal{I}^\text{E}\right) \left[\eta^{\text{SE}}_{t_0}\right]} = \lvn{x_K,\dots,x_0}
\end{eqnarray}
The positivity, and hence the classicality, of the KD-process is then obvious.
\end{proof}

\section{Bridging doubled KD-process with KD representation for Markovian quantum processes}\label{SM: proofs Markovian KD-process}

In this section, we show that the doubled KD-process over informationally complete (IC) bases will factorize in a Markovian form for Markovian processes with distributions that correspond to the KD representations of the quantum circuit elements. 
These constitute the main results (Lemma \ref{lemma: closed system markovian kd-process} and Theorem \ref{thm: markovian kd-process}) of Sec. \ref{sec: markovian kd-processes}.
Before showing the proofs, let us first quickly review the frame formalism for KD representations \cite{schmid2024kirkwood, burkat2026classification}. 

Consider two (distinct) orthonormal bases $\{|x\rangle\}$ and $\{|y\rangle\}$ of a $d$-dimensional Hilbert space $\mathcal{H}_d$, where $\langle x|y\rangle \neq 0$ for all $x,y$.
The central object of the KD representation is the {\it frame} $\mathcal{F} \equiv \{F_{x,y}\}$ with the operators defined as
\begin{equation}
F_{x,y} = \Pi^{(y)}\Pi^{(x)} = |y\rangle \langle y|x\rangle \langle x|\, .
\end{equation}
The set $\mathcal{F}$ forms a non-overcomplete basis for the space of bounded linear operators $\mathcal{B}(\mathcal{H}_d)$. 
Complementary to the frame is the {\it dual frame}, which is non-unique in general except for the case when the frame is minimal, i.e., $|\mathcal{F}| = d^2$.
We assume working with minimal frames, and thus the dual frame to $\mathcal{F}$ is given by $\mathcal{G} \equiv \{G_{x,y}\}$ with
\begin{equation}
G_{x,y} = \frac{\Pi^{(x)}\Pi^{(y)}}{\tr{\Pi^{(x)}\Pi^{(y)}}} = \frac{|x\rangle \langle y|}{\langle y|x\rangle}\, .
\end{equation}
The frame and dual frame satisfy the following basic properties:
\begin{align}
& \tr{F_{x,y}} = |\langle x|y\rangle |^2\, ,\\
& \tr{G_{x,y}} = 1\, \quad \forall \, x,y\, ,\\
& \tr{F_{x,y}G_{x',y'}} = \delta_{x,x'}\delta_{y,y'}\, , \\
& A = \sum_{x,y}\tr{F_{x,y}A}G_{x,y} \quad \forall \, A\in \mathcal{B}(\mathcal{H}_d)\, .
\end{align}

Using the above properties, the frame and dual frame provide a construction to the KD representations of quantum state $\rho$, quantum channel $\mathcal{E}$, and effect $E$ via 
\begin{eqnarray}
\mu(x,y|\rho) &=& \tr{F_{x,y}\rho}\, , \label{eq: frame state representation}\\
\tau(x',y'|x,y,\mathcal{E}) &=& \tr{F_{x',y'}\mathcal{E}(G_{x,y})}\, , \label{eq: frame channel representation} \\
\nu(E|x,y) &=& \tr{EG_{x,y}}\, , \label{eq: frame effect representation}
\end{eqnarray}
where they are now represented as KD quasiprobability distribution, KD-stochastic matrix, and KD conditional distribution, respectively.
These representations are faithful (injective), so one can always recover back the respective quantum elements in the Hilbert space representation:
\begin{eqnarray}
\rho &=& \sum_{x,y}\mu(x,y|\rho)G_{x,y} = \sum_{x,y} \tr{F_{x,y}\rho}G_{x,y}\, , \label{eq: frame state reconstruction}\\
\mathcal{E}(\bullet) &=& \sum_{x',y',x,y} \tau(x',y'|x,y,\mathcal{E})\tr{F_{x,y}\bullet} G_{x',y'} = \sum_{x',y',x,y}  \tr{F_{x',y'}\mathcal{E}(G_{x,y})} \tr{F_{x,y}\bullet} G_{x',y'}\, , \label{eq: frame channel reconstruction}\\
E &=& \sum_{x,y} F_{x,y}\nu(E|x,y) = \sum_{x,y} F_{x,y}\tr{EG_{x,y}}\, . \label{eq: frame effect reconstruction}
\end{eqnarray}
The Born rule of any quantum circuits can be recovered faithfully in the KD representation:
\begin{eqnarray}
P(E|\rho,\mathcal{E}) &=& \tr{E\mathcal{E}(\rho)} \nonumber \\
&=& \tr{\left(\sum_{x',y'} F_{x',y'}\nu(E|x',y')\right)\mathcal{E}\left[\left( \sum_{x,y}\mu(x,y|\rho)G_{x,y}\right)\right]} \nonumber \\
&=& \sum_{x',y',x,y}\nu(E|x',y') \tr{F_{x',y'}\mathcal{E}(G_{x,y})}\mu(x,y|\rho) \nonumber \\
&=& \sum_{x',y',x,y}\nu(E|x',y') \Gamma(x',y'|x,y,\mathcal{E})\mu(x,y|\rho)\, .
\end{eqnarray}

The KD representations generalize the (real-valued) quasiprobability representations of quantum theory, for example, Gross' discrete Wigner representation \cite{gross2006hudson}, but they all belong to the frame representations formalism \cite{ferrie2008frame,ferrie2009framed}.
The KD representations are also connected to the generalized noncontextuality model and we refer interested reader to Ref. \cite{schmid2024kirkwood}.

Now, we show the proof for Lemma \ref{lemma: closed system markovian kd-process}, which bridges the doubled KD-process with KD representations. 
The proof for Theorem \ref{thm: markovian kd-process} follows straightforwardly from here.

\begin{proof}
We aim to show that the doubled KD-process corresponding to any closed quantum process $(\rho^{\text{S}}_{t_0}, \{\mathcal{E}_{t_j,t_{j-1}}\}_{j=1}^K)$ with informationally complete (IC) bases is Markovian and also corresponds to a KD representation of the process.
Let us suppose that at each time $t_k$, we probe the quantum process with IC bases $\{|x_k\rangle\} = \{|x\rangle\}$ on the left and $\{|y_k\rangle\} = \{|y\rangle\}$ on the right, such that $\langle x_k|y_k\rangle \neq 0$ for all $x_k,y_k$.
Additionally, suppose that at the final time $t_K$, we are interested in performing measurement given by the effect $E$.
The doubled KD-process then reads:
\begin{eqnarray}
& & \dkdq{E,\underbrace{x_K,\dots,x_0}_{\text{left}};\underbrace{y_K,\dots,y_0}_{\text{right}}|\rho_{t_0},\{\mathcal{E}_{t_{j},t_{j-1}}\}_{j=1}^K} \nonumber \\
&=& \tr{E\dmeas{x_K;y_K}\circ \mathcal{E}_{t_K,t_{K-1}}\circ \dots\circ \mathcal{E}_{t_1,t_0}\circ \dmeas{x_0;y_0}(\rho_{t_0})} \nonumber \\
&=& \tr{E\dmeas{x_K;y_K}\circ \mathcal{E}_{t_K,t_{K-1}}\circ \dots\circ \mathcal{E}_{t_1,t_0}\big(\mu(x_0,y_0|\rho_{t_0}) G_{x_0,y_0}\big)} \nonumber \\
&=& \tr{E\dmeas{x_K;y_K}\circ \mathcal{E}_{t_K,t_{K-1}}\circ \dots \circ \dmeas{x_1;y_1}\Big(\mathcal{E}_{t_1,t_0}\big(G_{x_0,y_0}\big)\Big)} \mu(x_0,y_0|\rho_{t_0}) \nonumber \\
&=& \tr{E\dmeas{x_K;y_K}\circ \mathcal{E}_{t_K,t_{K-1}}\circ \dots \circ \dmeas{x_2;y_2}\Big(\mathcal{E}_{t_2,t_1}\big(G_{x_1,y_1}\big)\Big)} \tau(x_1,y_1|x_0,y_0,\mathcal{E}_{t_1,t_0}) \mu(x_0,y_0|\rho_{t_0}) \nonumber \\
&\vdots & \nonumber \\
&= & \tr{EG_{x_K,y_K}} \tau(x_{K},y_{K-1}|x_{K-1},y_{K-1},\mathcal{E}_{t_K,t_{K-1}}) \dots \tau(x_{1},y_{1}|x_{0},y_{0},\mathcal{E}_{t_1,t_{0}})\mu(x_0,y_0|\rho_{t_0}) \nonumber \\
&=& \nu(E|x_K,y_K)\Bigg[\prod_{j=1}^{K}\tau(x_{j},y_{j}|x_{j-1},y_{j-1},\mathcal{E}_{t_j,t_{j-1}})  \Bigg]\mu(x_0,y_0|\rho_{t_0})\, . \label{eq: full markovian kd process decomposition}
\end{eqnarray}
In the derivation above, we have used the fact that
\begin{eqnarray}
\overleftrightarrow{\mathcal{P}}^{(x_0,y_0)}(\rho_0) &=& \sum_{x_0',y_0'}\mu(x_0',y_0'|\rho_0)\Pi^{(x_0)}G_{x_0',y_0'}\Pi^{(y_0)} \nonumber \\
&=&  \sum_{x_0',y_0'}\mu(x_0',y_0'|\rho_0) \frac{\Pi^{(x_0)}\Pi^{(x_0')}\Pi^{(y_0')}\Pi^{(y_0)}}{\tr{\Pi^{(x_0')}\Pi^{(y_0')}}} \nonumber \\
&=&  \sum_{x_0',y_0'}\mu(x_0',y_0'|\rho_0) \frac{\Pi^{(x_0)}\delta_{x_0,x_0'}\Pi^{(y_0)}\delta_{y_0,y_0'}}{\tr{\Pi^{(x_0')}\Pi^{(y_0')}}} \nonumber \\
&=& \mu(x_0,y_0|\rho_0) G_{x_0,y_0}
\end{eqnarray}
and
\begin{eqnarray}
\dmeas{x_{k};y_k}(\mathcal{E}_{t_k,t_{k-1}}(G_{x_{k-1},y_{k-1}})) &=& \sum_{x_k',y_k',x_{k-1}',y_{k-1}'} \tau(x_k',y_k'|x_{k-1}',y_{k-1}',\mathcal{E}_{t_k,t_{k-1}})\underbrace{\tr{F_{x_{k-1}',y_{k-1}'}G_{x_{k-1},y_{k-1}}}}_{\delta_{x_{k-1},x_{k-1}'}\delta_{y_{k-1},y_{k-1}'}} \Pi^{(x_k)}G_{x_{k}',y_{k}'}\Pi^{(y_k)} \nonumber \\
&=& \sum_{x_k,y_k}\tau(x_k',y_k'|x_{k-1},y_{k-1},\mathcal{E}_{t_k,t_{k-1}}) G_{x_{k},y_{k}}\delta_{x_k,x_k'}\delta_{y_k,y_k'} \nonumber \\
&=& \tau(x_k,y_k|x_{k-1},y_{k-1},\mathcal{E}_{t_k,t_{k-1}}) G_{x_{k},y_{k}}\, .
\end{eqnarray}
The correspondence between doubled KD-process and KD representation becomes clear from the following relations:
\begin{eqnarray}
\dkdq{x;y|\rho} &=& \mu(x,y|\rho) \, , \label{eq: kd process state representation}\\
\dkdq{x';y'|x;y,\rho, \mathcal{E}} &=& \tau(x',y'|x,y,\mathcal{E})\, . \label{eq: kd process channel representation}
\end{eqnarray}
The first is trivial, so we show the second relation:
\begin{eqnarray}
\dkdq{x';y'|x;y,\rho, \mathcal{E}} &=& \frac{\dkdq{x',x;y',y|\rho,\mathcal{E}}}{\dkdq{x;y|\rho}}\nonumber \\
&=& \frac{\tr{\dmeas{x';y'}\circ \mathcal{E} \circ \dmeas{x;y} (\rho)}}{\tr{\dmeas{x;y}(\rho)}} \nonumber \\
&=& \frac{\tr{\Pi^{(x')}\mathcal{E}\left(\Pi^{(x)}\rho\Pi^{(y)}\right)\Pi^{(y')}}}{\tr{\Pi^{(x)}\rho\Pi^{(y)}}} \nonumber \\
&=& \frac{\tr{\Pi^{(y')}\Pi^{(x')}\mathcal{E}\left(\mu(x,y|\rho)G_{x,y})\right)}}{\mu(x,y|\rho)} \nonumber \\
&=& \tr{F_{x',y'}\mathcal{E}(G_{x,y})} \equiv \tau(x',y'|x,y,\mathcal{E})\, .
\end{eqnarray}
In the above, inserting the effect $E$ to the doubled KD-process is optional as the marginals at $t_k$, i.e., $\dkdq{x_K;y_K}$ is IC and therefore can recover the effect's probability through some linear combination:
\begin{equation}
P(E) = \sum_{x_K,y_K}\nu(E|x_K,y_K) \dkdq{x_K;y_K}\, , \quad \nu(E|x_K,y_K)\in \mathbb{C}\, .
\end{equation}
The inclusion is to complete the correspondence with KD representation. 
Without considering the effect $E$ at the end, the Markovianity of the doubled KD-process is clear for closed quantum processes.
That is, we use the relations in Eqs. \eqref{eq: kd process state representation}-\eqref{eq: kd process channel representation} for Eq. \eqref{eq: full markovian kd process decomposition} to yield
\begin{align}
\dkdq{x_K,\dots,x_0;y_K,\dots,y_0|\rho_{t_0},\{\mathcal{E}_{t_{j},t_{j-1}}\}_{j=1}^K} = \left[\prod_{j=1}^K \dkdq{x_j;y_j|x_{j-1};y_{j-1},\mathcal{E}_{t_j,t_{j-1}}}\right] \dkdq{x_0;y_0|\rho_{t_0}}\, ,
\end{align}
which is the Markov chain decomposition.
\end{proof}

The following is the proof of Lemma \ref{lemma: pure process markovian kd-process}. 

\begin{proof}
The corresponding singled KD-process for $k$-time ($k\leq K$) reads
\begin{align}
\lkdq{x_k,\dots,x_0} & = \tr{\Pi^{(x_{k})}U_k\dots U_2 \Pi^{(x_1)}U_1\Pi^{(x_0)}|\psi_0\rangle \langle \psi_0|U_1^\dagger U_2^\dagger \dots U_k^\dagger} \nonumber \\
&= \langle \psi_k|x_k\rangle \langle x_k|U_k|x_{k-1}\rangle \dots \langle x_2|U_2|x_1\rangle \langle x_1|U_1|x_0\rangle \langle x_0|\psi_0\rangle  
\end{align}
where we denote $|\psi_k\rangle = U_k\dots U_1|\psi_0\rangle$. 
The conditional KD-process conditioned on the past $(x_{k-1},\dots,x_0)$ is given by
\begin{align}
\lkdq{x_k|x_{k-1},\dots,x_0} & = \frac{\lkdq{x_k,\dots,x_0}}{\lkdq{x_{k-1},\dots,x_0}} \nonumber \\
&= \frac{\langle \psi_k|x_k\rangle \langle x_k|U_k|x_{k-1}\rangle \langle x_{k-1}|U_{k-1}|x_{k-2}\rangle \dots \langle x_2|U_2|x_1\rangle \langle x_1|U_1|x_0\rangle \langle x_0|\psi_0\rangle}{\langle \psi_{k-1}|x_{k-1}\rangle \langle x_{k-1}|U_{k-1}|x_{k-2}\rangle \dots \langle x_2|U_2|x_1\rangle \langle x_1|U_1|x_0\rangle \langle x_0|\psi_0\rangle} \nonumber \\
&= \frac{\langle \psi_k|x_k\rangle \langle x_k|U_k| x_{k-1}\rangle}{\langle \psi_{k-1}|x_{k-1}\rangle}
\end{align}
Notice that
\begin{align}
\lkdq{x_k|x_{k-1}} & = \frac{\lkdq{x_k,x_{k-1}}}{P(x_{k-1})} \nonumber \\
&= \frac{\tr{\Pi^{(x_k)}U_{k}\Pi^{(x_{k-1})}U_{k-1} \dots \dots U_2U_1|\psi_0\rangle \langle \psi_0|U_1^\dagger U_2^\dagger \dots U_{k-1}^\dagger U_{k}^\dagger}}{\tr{\Pi^{(x_{k-1})} U_{k-1}\dots U_2 U_{1}|\psi_0\rangle \langle \psi_0|U_1^\dagger U_2^\dagger \dots U_{k-1}^\dagger}} \nonumber \\
&= \frac{\langle \psi_k|x_k\rangle \langle x_k|U_k|x_{k-1}\rangle \langle x_{k-1}|\psi_{k-1}\rangle}{\langle \psi_{k-1}|x_{k-1}\rangle \langle x_{k-1}|\psi_{k-1}\rangle} \nonumber \\
&= \frac{\langle \psi_k|x_k\rangle \langle x_k|U_k|x_{k-1}\rangle}{\langle \psi_{k-1}|x_{k-1}\rangle}
\end{align}
Hence, from the above two equations, we immediately find that $\lkdq{x_k|x_{k-1},\dots,x_0} = \lkdq{x_k|x_{k-1}}$ holds true for quantum processes with pure initial state, unitary evolutions, and projective measurements. 
\end{proof}

\section{Quasi-stochastic matrices of Grover algorithm's KD-process}\label{SM: Grover kd process matrices}

In this section, we show additional examples of the quasi-stochastic matrices making up the KD-processes of Grover's algorithm.
Recall that we denote $(N,K)$-Grover as the $n$-qubit Grover quantum circuit with dimension $N=2^n$ and $K = \lfloor\frac{\pi}{4}\sqrt{N} \rfloor$ iterations of the Grover unitary gate $G$. 
The associated KD-process will then be defined on times $\{t_0,t_1,\dots,t_K\}$ in between the Grover's gate $G$ with $n$-qubit computational basis measurements (see Fig. \ref{fig: quantum grover circuit}).
As discussed in the main text, the calculated KD-processes of the $(N,K)$-Grover circuit is quantum and Markovian, thus it is sufficient to describe it by its intermediate quasi-stochastic matrices instead of the full distribution. 
Hence, we denote the consecutive two-time quasi-stochastic matrices as $S_k = [\lkdq{x_{k+1}|x_k}]$ with $(x_{k+1},x_k)$ being the row and column indices of the matrix, respectively.
Note that the dimension of the matrices is $(N\times N)$.
The quasi-stochastic matrices for $n=3$ has been shown in the main text so we show additional examples up to $n=6$. 

For $(N=2^4,K=3)$-Grover, we have:
\begin{equation*}
S_0 = 
\begin{tikzpicture}[>=latex,baseline={([yshift=-.5ex]current bounding box.center)},line width=1pt,
Brace/.style={decorate,decoration={brace,raise=-7pt}}]
    \matrix[matrix of nodes,text height=2ex,text depth=0.75ex,text width=5ex,align=center,left delimiter={[},right delimiter={]},column sep=5pt,row sep=5pt,
        % nodes={draw=black!10}, % Uncoment to see the square nodes.
        nodes in empty cells,
    ] at (0,0) (M){ % Matrix contents  
    &   &   &    \\
    &   &   &     \\
   &   &   &     \\
   &   &   &    \\
    };
% Drawing the sectors using matrix coordinate names.    
    \filldraw[sharp corners,opacity=.3,green] (M-2-2.north west)--(M-2-2.south west)--(M-4-4.south west)--(M-4-4.south east)--(M-4-4.north east)--(M-2-2.north east)--cycle;
    \filldraw[sharp corners,opacity=.3,red] (M-1-2.north west)--(M-1-4.north east)--(M-1-4.south east)--(M-1-2.south west)--cycle;
    \filldraw[sharp corners,opacity=.3,blue] (M-2-1.north west)--(M-4-1.south west)--(M-4-1.south east)--(M-2-1.north east)--cycle;
    \filldraw[sharp corners,opacity=.3,orange] (M-3-2.north west)--(M-4-2.south west)--(M-4-3.south east)--cycle;
    \filldraw[sharp corners,opacity=.3,orange] (M-2-3.north west)--(M-2-4.north east)--(M-3-4.south east)--cycle;
% Labeling the sectors 
    \node at (M-1-1) {$2.4062$}; %top left single element
    \node at (M-3-1) {\rotatebox{-90}{$-0.0937$}}; %first column bottom
    \node at (M-1-3) {$0.3437$};   %first row top
    \node at (M-3-3) {\rotatebox{-30}{$-0.6562$}};   %diagonal part
    \node at (M-2-4.center) {$0.0937$};   %top triangle
    \node at (M-4-2.center) {$0.0937$};   %bottom triangle
\end{tikzpicture}\, , \quad
S_1 = 
\begin{tikzpicture}[>=latex,baseline={([yshift=-.5ex]current bounding box.center)},line width=1pt,
Brace/.style={decorate,decoration={brace,raise=-7pt}}]
    \matrix[matrix of nodes,text height=2ex,text depth=0.75ex,text width=5ex,align=center,left delimiter={[},right delimiter={]},column sep=5pt,row sep=5pt,
        % nodes={draw=black!10}, % Uncoment to see the square nodes.
        nodes in empty cells,
    ] at (0,0) (M){ % Matrix contents  
    &   &   &    \\
    &   &   &     \\
   &   &   &     \\
   &   &   &    \\
    };
% Drawing the sectors using matrix coordinate names.    
    \filldraw[sharp corners,opacity=.3,green] (M-2-2.north west)--(M-2-2.south west)--(M-4-4.south west)--(M-4-4.south east)--(M-4-4.north east)--(M-2-2.north east)--cycle;
    \filldraw[sharp corners,opacity=.3,red] (M-1-2.north west)--(M-1-4.north east)--(M-1-4.south east)--(M-1-2.south west)--cycle;
    \filldraw[sharp corners,opacity=.3,blue] (M-2-1.north west)--(M-4-1.south west)--(M-4-1.south east)--(M-2-1.north east)--cycle;
    \filldraw[sharp corners,opacity=.3,orange] (M-3-2.north west)--(M-4-2.south west)--(M-4-3.south east)--cycle;
    \filldraw[sharp corners,opacity=.3,orange] (M-2-3.north west)--(M-2-4.north east)--(M-3-4.south east)--cycle;
% Labeling the sectors 
    \node at (M-1-1) {$1.21307$}; %top left single element
    \node at (M-3-1) {\rotatebox{-90}{$-0.0142$}}; %first column bottom
    \node at (M-1-3) {$0.63542$};   %first row top
    \node at (M-3-3) {\rotatebox{-30}{$-0.36458$}};   %diagonal part
    \node at (M-2-4.center) {$0.05208$};   %top triangle
    \node at (M-4-2.center) {$0.05208$};   %bottom triangle
\end{tikzpicture}\, ,
\end{equation*}
\begin{equation}
S_2 = 
\begin{tikzpicture}[>=latex,baseline={([yshift=-.5ex]current bounding box.center)},line width=1pt,
Brace/.style={decorate,decoration={brace,raise=-7pt}}]
    \matrix[matrix of nodes,text height=2ex,text depth=0.75ex,text width=5ex,align=center,left delimiter={[},right delimiter={]},column sep=5pt,row sep=5pt,
        % nodes={draw=black!10}, % Uncoment to see the square nodes.
        nodes in empty cells,
    ] at (0,0) (M){ % Matrix contents  
    &   &   &    \\
    &   &   &     \\
   &   &   &     \\
   &   &   &    \\
    };
% Drawing the sectors using matrix coordinate names.    
    \filldraw[sharp corners,opacity=.3,green] (M-2-2.north west)--(M-2-2.south west)--(M-4-4.south west)--(M-4-4.south east)--(M-4-4.north east)--(M-2-2.north east)--cycle;
    \filldraw[sharp corners,opacity=.3,red] (M-1-2.north west)--(M-1-4.north east)--(M-1-4.south east)--(M-1-2.south west)--cycle;
    \filldraw[sharp corners,opacity=.3,blue] (M-2-1.north west)--(M-4-1.south west)--(M-4-1.south east)--(M-2-1.north east)--cycle;
    \filldraw[sharp corners,opacity=.3,orange] (M-3-2.north west)--(M-4-2.south west)--(M-4-3.south east)--cycle;
    \filldraw[sharp corners,opacity=.3,orange] (M-2-3.north west)--(M-2-4.north east)--(M-3-4.south east)--cycle;
% Labeling the sectors 
    \node at (M-1-1) {$0.9001$}; %top left single element
    \node at (M-3-1) {\rotatebox{-90}{$0.00666$}}; %first column bottom
    \node at (M-1-3) {$1.56875$};   %first row top
    \node at (M-3-3) {\rotatebox{-30}{$-0.0.56875$}};   %diagonal part
    \node at (M-2-4.center) {$-0.08125$};   %top triangle
    \node at (M-4-2.center) {$-0.08125$};   %bottom triangle
\end{tikzpicture}\, .
\end{equation}

For $(N=2^5,K=4)$-Grover:
\begin{eqnarray}
S_0 &=& 
\begin{tikzpicture}[>=latex,baseline={([yshift=-.5ex]current bounding box.center)},line width=1pt,
Brace/.style={decorate,decoration={brace,raise=-7pt}}]
    \matrix[matrix of nodes,text height=2ex,text depth=0.75ex,text width=5ex,align=center,left delimiter={[},right delimiter={]},column sep=5pt,row sep=5pt,
        % nodes={draw=black!10}, % Uncoment to see the square nodes.
        nodes in empty cells,
    ] at (0,0) (M){ % Matrix contents  
    &   &   &    \\
    &   &   &     \\
   &   &   &     \\
   &   &   &    \\
    };
% Drawing the sectors using matrix coordinate names.    
    \filldraw[sharp corners,opacity=.3,green] (M-2-2.north west)--(M-2-2.south west)--(M-4-4.south west)--(M-4-4.south east)--(M-4-4.north east)--(M-2-2.north east)--cycle;
    \filldraw[sharp corners,opacity=.3,red] (M-1-2.north west)--(M-1-4.north east)--(M-1-4.south east)--(M-1-2.south west)--cycle;
    \filldraw[sharp corners,opacity=.3,blue] (M-2-1.north west)--(M-4-1.south west)--(M-4-1.south east)--(M-2-1.north east)--cycle;
    \filldraw[sharp corners,opacity=.3,orange] (M-3-2.north west)--(M-4-2.south west)--(M-4-3.south east)--cycle;
    \filldraw[sharp corners,opacity=.3,orange] (M-2-3.north west)--(M-2-4.north east)--(M-3-4.south east)--cycle;
% Labeling the sectors 
    \node at (M-1-1) {$2.69531$}; %top left single element
    \node at (M-3-1) {\rotatebox{-90}{$-0.05469$}}; %first column bottom
    \node at (M-1-3) {$0.17969$};   %first row top
    \node at (M-3-3) {\rotatebox{-30}{$-0.82031$}};   %diagonal part
    \node at (M-2-4.center) {$0.05469$};   %top triangle
    \node at (M-4-2.center) {$0.05469$};   %bottom triangle
\end{tikzpicture}\, ,\quad
S_1 = 
\begin{tikzpicture}[>=latex,baseline={([yshift=-.5ex]current bounding box.center)},line width=1pt,
Brace/.style={decorate,decoration={brace,raise=-7pt}}]
    \matrix[matrix of nodes,text height=2ex,text depth=0.75ex,text width=5ex,align=center,left delimiter={[},right delimiter={]},column sep=5pt,row sep=5pt,
        % nodes={draw=black!10}, % Uncoment to see the square nodes.
        nodes in empty cells,
    ] at (0,0) (M){ % Matrix contents  
    &   &   &    \\
    &   &   &     \\
   &   &   &     \\
   &   &   &    \\
    };
% Drawing the sectors using matrix coordinate names.    
    \filldraw[sharp corners,opacity=.3,green] (M-2-2.north west)--(M-2-2.south west)--(M-4-4.south west)--(M-4-4.south east)--(M-4-4.north east)--(M-2-2.north east)--cycle;
    \filldraw[sharp corners,opacity=.3,red] (M-1-2.north west)--(M-1-4.north east)--(M-1-4.south east)--(M-1-2.south west)--cycle;
    \filldraw[sharp corners,opacity=.3,blue] (M-2-1.north west)--(M-4-1.south west)--(M-4-1.south east)--(M-2-1.north east)--cycle;
    \filldraw[sharp corners,opacity=.3,orange] (M-3-2.north west)--(M-4-2.south west)--(M-4-3.south east)--cycle;
    \filldraw[sharp corners,opacity=.3,orange] (M-2-3.north west)--(M-2-4.north east)--(M-3-4.south east)--cycle;
% Labeling the sectors 
    \node at (M-1-1) {$1.43173$}; %top left single element
    \node at (M-3-1) {\rotatebox{-90}{$-0.01393$}}; %first column bottom
    \node at (M-1-3) {$0.31362$};   %first row top
    \node at (M-3-3) {\rotatebox{-30}{$-0.68638$}};   %diagonal part
    \node at (M-2-4.center) {$0.04576$};   %top triangle
    \node at (M-4-2.center) {$0.04576$};   %bottom triangle
\end{tikzpicture}\, ,\nonumber \\
S_2 &=& 
\begin{tikzpicture}[>=latex,baseline={([yshift=-.5ex]current bounding box.center)},line width=1pt,
Brace/.style={decorate,decoration={brace,raise=-7pt}}]
    \matrix[matrix of nodes,text height=2ex,text depth=0.75ex,text width=5ex,align=center,left delimiter={[},right delimiter={]},column sep=5pt,row sep=5pt,
        % nodes={draw=black!10}, % Uncoment to see the square nodes.
        nodes in empty cells,
    ] at (0,0) (M){ % Matrix contents  
    &   &   &    \\
    &   &   &     \\
   &   &   &     \\
   &   &   &    \\
    };
% Drawing the sectors using matrix coordinate names.    
    \filldraw[sharp corners,opacity=.3,green] (M-2-2.north west)--(M-2-2.south west)--(M-4-4.south west)--(M-4-4.south east)--(M-4-4.north east)--(M-2-2.north east)--cycle;
    \filldraw[sharp corners,opacity=.3,red] (M-1-2.north west)--(M-1-4.north east)--(M-1-4.south east)--(M-1-2.south west)--cycle;
    \filldraw[sharp corners,opacity=.3,blue] (M-2-1.north west)--(M-4-1.south west)--(M-4-1.south east)--(M-2-1.north east)--cycle;
    \filldraw[sharp corners,opacity=.3,orange] (M-3-2.north west)--(M-4-2.south west)--(M-4-3.south east)--cycle;
    \filldraw[sharp corners,opacity=.3,orange] (M-2-3.north west)--(M-2-4.north east)--(M-3-4.south east)--cycle;
% Labeling the sectors 
    \node at (M-1-1) {$1.14393$}; %top left single element
    \node at (M-3-1) {\rotatebox{-90}{$-0.00464$}}; %first column bottom
    \node at (M-1-3) {$0.52268$};   %first row top
    \node at (M-3-3) {\rotatebox{-30}{$-0.47732$}};   %diagonal part
    \node at (M-2-4.center) {$0.03182$};   %top triangle
    \node at (M-4-2.center) {$0.03182$};   %bottom triangle
\end{tikzpicture}\, ,\quad 
S_3 = 
\begin{tikzpicture}[>=latex,baseline={([yshift=-.5ex]current bounding box.center)},line width=1pt,
Brace/.style={decorate,decoration={brace,raise=-7pt}}]
    \matrix[matrix of nodes,text height=2ex,text depth=0.75ex,text width=5ex,align=center,left delimiter={[},right delimiter={]},column sep=5pt,row sep=5pt,
        % nodes={draw=black!10}, % Uncoment to see the square nodes.
        nodes in empty cells,
    ] at (0,0) (M){ % Matrix contents  
    &   &   &    \\
    &   &   &     \\
   &   &   &     \\
   &   &   &    \\
    };
% Drawing the sectors using matrix coordinate names.    
    \filldraw[sharp corners,opacity=.3,green] (M-2-2.north west)--(M-2-2.south west)--(M-4-4.south west)--(M-4-4.south east)--(M-4-4.north east)--(M-2-2.north east)--cycle;
    \filldraw[sharp corners,opacity=.3,red] (M-1-2.north west)--(M-1-4.north east)--(M-1-4.south east)--(M-1-2.south west)--cycle;
    \filldraw[sharp corners,opacity=.3,blue] (M-2-1.north west)--(M-4-1.south west)--(M-4-1.south east)--(M-2-1.north east)--cycle;
    \filldraw[sharp corners,opacity=.3,orange] (M-3-2.north west)--(M-4-2.south west)--(M-4-3.south east)--cycle;
    \filldraw[sharp corners,opacity=.3,orange] (M-2-3.north west)--(M-2-4.north east)--(M-3-4.south east)--cycle;
% Labeling the sectors 
    \node at (M-1-1) {$0.98949$}; %top left single element
    \node at (M-3-1) {\rotatebox{-90}{$0.00034$}}; %first column bottom
    \node at (M-1-3) {$1.0835$};   %first row top
    \node at (M-3-3) {\rotatebox{-30}{$0.0835$}};   %diagonal part
    \node at (M-2-4.center) {$-0.00557$};   %top triangle
    \node at (M-4-2.center) {$-0.00557$};   %bottom triangle
\end{tikzpicture}\, .
\end{eqnarray}

For $(N=2^6,K=6)$-Grover:
\begin{eqnarray}
S_0 &=& 
\begin{tikzpicture}[>=latex,baseline={([yshift=-.5ex]current bounding box.center)},line width=1pt,
Brace/.style={decorate,decoration={brace,raise=-7pt}}]
    \matrix[matrix of nodes,text height=2ex,text depth=0.75ex,text width=5ex,align=center,left delimiter={[},right delimiter={]},column sep=5pt,row sep=5pt,
        % nodes={draw=black!10}, % Uncoment to see the square nodes.
        nodes in empty cells,
    ] at (0,0) (M){ % Matrix contents  
    &   &   &    \\
    &   &   &     \\
   &   &   &     \\
   &   &   &    \\
    };
% Drawing the sectors using matrix coordinate names.    
    \filldraw[sharp corners,opacity=.3,green] (M-2-2.north west)--(M-2-2.south west)--(M-4-4.south west)--(M-4-4.south east)--(M-4-4.north east)--(M-2-2.north east)--cycle;
    \filldraw[sharp corners,opacity=.3,red] (M-1-2.north west)--(M-1-4.north east)--(M-1-4.south east)--(M-1-2.south west)--cycle;
    \filldraw[sharp corners,opacity=.3,blue] (M-2-1.north west)--(M-4-1.south west)--(M-4-1.south east)--(M-2-1.north east)--cycle;
    \filldraw[sharp corners,opacity=.3,orange] (M-3-2.north west)--(M-4-2.south west)--(M-4-3.south east)--cycle;
    \filldraw[sharp corners,opacity=.3,orange] (M-2-3.north west)--(M-2-4.north east)--(M-3-4.south east)--cycle;
% Labeling the sectors 
    \node at (M-1-1) {$2.84570$}; %top left single element
    \node at (M-3-1) {\rotatebox{-90}{$-0.02930$}}; %first column bottom
    \node at (M-1-3) {$0.09180$};   %first row top
    \node at (M-3-3) {\rotatebox{-30}{$-0.90820$}};   %diagonal part
    \node at (M-2-4.center) {$0.02930$};   %top triangle
    \node at (M-4-2.center) {$0.02930$};   %bottom triangle
\end{tikzpicture}\, ,\quad
S_1 = 
\begin{tikzpicture}[>=latex,baseline={([yshift=-.5ex]current bounding box.center)},line width=1pt,
Brace/.style={decorate,decoration={brace,raise=-7pt}}]
    \matrix[matrix of nodes,text height=2ex,text depth=0.75ex,text width=5ex,align=center,left delimiter={[},right delimiter={]},column sep=5pt,row sep=5pt,
        % nodes={draw=black!10}, % Uncoment to see the square nodes.
        nodes in empty cells,
    ] at (0,0) (M){ % Matrix contents  
    &   &   &    \\
    &   &   &     \\
   &   &   &     \\
   &   &   &    \\
    };
% Drawing the sectors using matrix coordinate names.    
    \filldraw[sharp corners,opacity=.3,green] (M-2-2.north west)--(M-2-2.south west)--(M-4-4.south west)--(M-4-4.south east)--(M-4-4.north east)--(M-2-2.north east)--cycle;
    \filldraw[sharp corners,opacity=.3,red] (M-1-2.north west)--(M-1-4.north east)--(M-1-4.south east)--(M-1-2.south west)--cycle;
    \filldraw[sharp corners,opacity=.3,blue] (M-2-1.north west)--(M-4-1.south west)--(M-4-1.south east)--(M-2-1.north east)--cycle;
    \filldraw[sharp corners,opacity=.3,orange] (M-3-2.north west)--(M-4-2.south west)--(M-4-3.south east)--cycle;
    \filldraw[sharp corners,opacity=.3,orange] (M-2-3.north west)--(M-2-4.north east)--(M-3-4.south east)--cycle;
% Labeling the sectors 
    \node at (M-1-1) {$1.54716$}; %top left single element
    \node at (M-3-1) {\rotatebox{-90}{$-0.00868$}}; %first column bottom
    \node at (M-1-3) {$0.15638$};   %first row top
    \node at (M-3-3) {\rotatebox{-30}{$-0.84362$}};   %diagonal part
    \node at (M-2-4.center) {$0.02721$};   %top triangle
    \node at (M-4-2.center) {$0.02721$};   %bottom triangle
\end{tikzpicture}\, ,\nonumber \\
S_2 &=& 
\begin{tikzpicture}[>=latex,baseline={([yshift=-.5ex]current bounding box.center)},line width=1pt,
Brace/.style={decorate,decoration={brace,raise=-7pt}}]
    \matrix[matrix of nodes,text height=2ex,text depth=0.75ex,text width=5ex,align=center,left delimiter={[},right delimiter={]},column sep=5pt,row sep=5pt,
        % nodes={draw=black!10}, % Uncoment to see the square nodes.
        nodes in empty cells,
    ] at (0,0) (M){ % Matrix contents  
    &   &   &    \\
    &   &   &     \\
   &   &   &     \\
   &   &   &    \\
    };
% Drawing the sectors using matrix coordinate names.    
    \filldraw[sharp corners,opacity=.3,green] (M-2-2.north west)--(M-2-2.south west)--(M-4-4.south west)--(M-4-4.south east)--(M-4-4.north east)--(M-2-2.north east)--cycle;
    \filldraw[sharp corners,opacity=.3,red] (M-1-2.north west)--(M-1-4.north east)--(M-1-4.south east)--(M-1-2.south west)--cycle;
    \filldraw[sharp corners,opacity=.3,blue] (M-2-1.north west)--(M-4-1.south west)--(M-4-1.south east)--(M-2-1.north east)--cycle;
    \filldraw[sharp corners,opacity=.3,orange] (M-3-2.north west)--(M-4-2.south west)--(M-4-3.south east)--cycle;
    \filldraw[sharp corners,opacity=.3,orange] (M-2-3.north west)--(M-2-4.north east)--(M-3-4.south east)--cycle;
% Labeling the sectors 
    \node at (M-1-1) {$1.27037$}; %top left single element
    \node at (M-3-1) {\rotatebox{-90}{$-0.00429$}}; %first column bottom
    \node at (M-1-3) {$0.23549$};   %first row top
    \node at (M-3-3) {\rotatebox{-30}{$-0.76451$}};   %diagonal part
    \node at (M-2-4.center) {$0.02466$};   %top triangle
    \node at (M-4-2.center) {$0.02466$};   %bottom triangle
\end{tikzpicture}\, ,\quad 
S_3 = 
\begin{tikzpicture}[>=latex,baseline={([yshift=-.5ex]current bounding box.center)},line width=1pt,
Brace/.style={decorate,decoration={brace,raise=-7pt}}]
    \matrix[matrix of nodes,text height=2ex,text depth=0.75ex,text width=5ex,align=center,left delimiter={[},right delimiter={]},column sep=5pt,row sep=5pt,
        % nodes={draw=black!10}, % Uncoment to see the square nodes.
        nodes in empty cells,
    ] at (0,0) (M){ % Matrix contents  
    &   &   &    \\
    &   &   &     \\
   &   &   &     \\
   &   &   &    \\
    };
% Drawing the sectors using matrix coordinate names.    
    \filldraw[sharp corners,opacity=.3,green] (M-2-2.north west)--(M-2-2.south west)--(M-4-4.south west)--(M-4-4.south east)--(M-4-4.north east)--(M-2-2.north east)--cycle;
    \filldraw[sharp corners,opacity=.3,red] (M-1-2.north west)--(M-1-4.north east)--(M-1-4.south east)--(M-1-2.south west)--cycle;
    \filldraw[sharp corners,opacity=.3,blue] (M-2-1.north west)--(M-4-1.south west)--(M-4-1.south east)--(M-2-1.north east)--cycle;
    \filldraw[sharp corners,opacity=.3,orange] (M-3-2.north west)--(M-4-2.south west)--(M-4-3.south east)--cycle;
    \filldraw[sharp corners,opacity=.3,orange] (M-2-3.north west)--(M-2-4.north east)--(M-3-4.south east)--cycle;
% Labeling the sectors 
    \node at (M-1-1) {$1.13821$}; %top left single element
    \node at (M-3-1) {\rotatebox{-90}{$-0.00219$}}; %first column bottom
    \node at (M-1-3) {$0.35059$};   %first row top
    \node at (M-3-3) {\rotatebox{-30}{$-0.64940$}};   %diagonal part
    \node at (M-2-4.center) {$0.02095$};   %top triangle
    \node at (M-4-2.center) {$0.02095$};   %bottom triangle
\end{tikzpicture}\, ,\nonumber \\
S_4 &=& 
\begin{tikzpicture}[>=latex,baseline={([yshift=-.5ex]current bounding box.center)},line width=1pt,
Brace/.style={decorate,decoration={brace,raise=-7pt}}]
    \matrix[matrix of nodes,text height=2ex,text depth=0.75ex,text width=5ex,align=center,left delimiter={[},right delimiter={]},column sep=5pt,row sep=5pt,
        % nodes={draw=black!10}, % Uncoment to see the square nodes.
        nodes in empty cells,
    ] at (0,0) (M){ % Matrix contents  
    &   &   &    \\
    &   &   &     \\
   &   &   &     \\
   &   &   &    \\
    };
% Drawing the sectors using matrix coordinate names.    
    \filldraw[sharp corners,opacity=.3,green] (M-2-2.north west)--(M-2-2.south west)--(M-4-4.south west)--(M-4-4.south east)--(M-4-4.north east)--(M-2-2.north east)--cycle;
    \filldraw[sharp corners,opacity=.3,red] (M-1-2.north west)--(M-1-4.north east)--(M-1-4.south east)--(M-1-2.south west)--cycle;
    \filldraw[sharp corners,opacity=.3,blue] (M-2-1.north west)--(M-4-1.south west)--(M-4-1.south east)--(M-2-1.north east)--cycle;
    \filldraw[sharp corners,opacity=.3,orange] (M-3-2.north west)--(M-4-2.south west)--(M-4-3.south east)--cycle;
    \filldraw[sharp corners,opacity=.3,orange] (M-2-3.north west)--(M-2-4.north east)--(M-3-4.south east)--cycle;
% Labeling the sectors 
    \node at (M-1-1) {$1.05243$}; %top left single element
    \node at (M-3-1) {\rotatebox{-90}{$-0.00083$}}; %first column bottom
    \node at (M-1-3) {$0.56818$};   %first row top
    \node at (M-3-3) {\rotatebox{-30}{$-0.43182$}};   %diagonal part
    \node at (M-2-4.center) {$0.01393$};   %top triangle
    \node at (M-4-2.center) {$0.01393$};   %bottom triangle
\end{tikzpicture}\, ,\quad 
S_5 = 
\begin{tikzpicture}[>=latex,baseline={([yshift=-.5ex]current bounding box.center)},line width=1pt,
Brace/.style={decorate,decoration={brace,raise=-7pt}}]
    \matrix[matrix of nodes,text height=2ex,text depth=0.75ex,text width=5ex,align=center,left delimiter={[},right delimiter={]},column sep=5pt,row sep=5pt,
        % nodes={draw=black!10}, % Uncoment to see the square nodes.
        nodes in empty cells,
    ] at (0,0) (M){ % Matrix contents  
    &   &   &    \\
    &   &   &     \\
   &   &   &     \\
   &   &   &    \\
    };
% Drawing the sectors using matrix coordinate names.    
    \filldraw[sharp corners,opacity=.3,green] (M-2-2.north west)--(M-2-2.south west)--(M-4-4.south west)--(M-4-4.south east)--(M-4-4.north east)--(M-2-2.north east)--cycle;
    \filldraw[sharp corners,opacity=.3,red] (M-1-2.north west)--(M-1-4.north east)--(M-1-4.south east)--(M-1-2.south west)--cycle;
    \filldraw[sharp corners,opacity=.3,blue] (M-2-1.north west)--(M-4-1.south west)--(M-4-1.south east)--(M-2-1.north east)--cycle;
    \filldraw[sharp corners,opacity=.3,orange] (M-3-2.north west)--(M-4-2.south west)--(M-4-3.south east)--cycle;
    \filldraw[sharp corners,opacity=.3,orange] (M-2-3.north west)--(M-2-4.north east)--(M-3-4.south east)--cycle;
% Labeling the sectors 
    \node at (M-1-1) {$0.98523$}; %top left single element
    \node at (M-3-1) {\rotatebox{-90}{$0.00023$}}; %first column bottom
    \node at (M-1-3) {$1.29635$};   %first row top
    \node at (M-3-3) {\rotatebox{-30}{$0.29635$}};   %diagonal part
    \node at (M-2-4.center) {$-0.00956$};   %top triangle
    \node at (M-4-2.center) {$-0.00956$};   %bottom triangle
\end{tikzpicture}\, .
\end{eqnarray}

%In all our calculation up to $n=12$, the quasi-stochastic matrices maintain the same structure as the above.

\section{Example of nebit decomposition of quasi-stochastic matrix}\label{SM: nebit decomposition example}

We take the quasi-stochastic matrix in Eq. \eqref{eq: grover n=3 kd-process quasi-stochastic matrix} to demonstrate an example of nebit decomposition:
\begin{equation}
S_0 = 
\begin{tikzpicture}[>=latex,baseline={([yshift=-.5ex]current bounding box.center)},line width=1pt,
Brace/.style={decorate,decoration={brace,raise=-7pt}}]
    \matrix[matrix of nodes,text height=2ex,text depth=0.75ex,text width=3ex,align=center,left delimiter={[},right delimiter={]},column sep=5pt,row sep=5pt,
        % nodes={draw=black!10}, % Uncoment to see the square nodes.
        nodes in empty cells,
    ] at (0,0) (M){ % Matrix contents  
    &   &   &    \\
    &   &   &     \\
   &   &   &     \\
   &   &   &    \\
    };
% Drawing the sectors using matrix coordinate names.    
    \filldraw[sharp corners,opacity=.3,green] (M-2-2.north west)--(M-2-2.south west)--(M-4-4.south west)--(M-4-4.south east)--(M-4-4.north east)--(M-2-2.north east)--cycle;
    \filldraw[sharp corners,opacity=.3,red] (M-1-2.north west)--(M-1-4.north east)--(M-1-4.south east)--(M-1-2.south west)--cycle;
    \filldraw[sharp corners,opacity=.3,blue] (M-2-1.north west)--(M-4-1.south west)--(M-4-1.south east)--(M-2-1.north east)--cycle;
    \filldraw[sharp corners,opacity=.3,orange] (M-3-2.north west)--(M-4-2.south west)--(M-4-3.south east)--cycle;
    \filldraw[sharp corners,opacity=.3,orange] (M-2-3.north west)--(M-2-4.north east)--(M-3-4.south east)--cycle;
% Labeling the sectors 
    \node at (M-1-1) {$\frac{15}{8}$}; %top left single element
    \node at (M-3-1) {$-\frac{1}{8}$}; %first column bottom
    \node at (M-1-3) {$\frac{5}{8}$};   %first row top
    \node at (M-3-3) {$-\frac{3}{8}$};   %diagonal part
    \node at (M-2-4.center) {$\frac{1}{8}$};   %top triangle
    \node at (M-4-2.center) {$\frac{1}{8}$};   %bottom triangle
\end{tikzpicture}
=  (1+\frac{7}{8})
\begin{tikzpicture}[>=latex,baseline={([yshift=-.5ex]current bounding box.center)},line width=1pt,
Brace/.style={decorate,decoration={brace,raise=-7pt}}]
    \matrix[matrix of nodes,text height=2ex,text depth=0.75ex,text width=3ex,align=center,left delimiter={[},right delimiter={]},column sep=5pt,row sep=5pt,
        % nodes={draw=black!10}, % Uncoment to see the square nodes.
        nodes in empty cells,
    ] at (0,0) (M){ % Matrix contents  
    &   &   &    \\
    &   &   &     \\
   &   &   &     \\
   &   &   &    \\
    };
% Drawing the sectors using matrix coordinate names.    
    \filldraw[sharp corners,opacity=.3,green] (M-2-2.north west)--(M-2-2.south west)--(M-4-4.south west)--(M-4-4.south east)--(M-4-4.north east)--(M-2-2.north east)--cycle;
    \filldraw[sharp corners,opacity=.3,red] (M-1-2.north west)--(M-1-4.north east)--(M-1-4.south east)--(M-1-2.south west)--cycle;
    \filldraw[sharp corners,opacity=.3,blue] (M-2-1.north west)--(M-4-1.south west)--(M-4-1.south east)--(M-2-1.north east)--cycle;
    \filldraw[sharp corners,opacity=.3,orange] (M-3-2.north west)--(M-4-2.south west)--(M-4-3.south east)--cycle;
    \filldraw[sharp corners,opacity=.3,orange] (M-2-3.north west)--(M-2-4.north east)--(M-3-4.south east)--cycle;
% Labeling the sectors 
    \node at (M-1-1) {$1$}; %top left single element
    \node at (M-3-1) {$0$}; %first column bottom
    \node at (M-1-3) {$\frac{9}{15}$};   %first row top
    \node at (M-3-3) {$0$};   %diagonal part
    \node at (M-2-4.center) {$\frac{1}{15}$};   %top triangle
    \node at (M-4-2.center) {$\frac{1}{15}$};   %bottom triangle
\end{tikzpicture}
 -\frac{7}{8}
\begin{tikzpicture}[>=latex,baseline={([yshift=-.5ex]current bounding box.center)},line width=1pt,
Brace/.style={decorate,decoration={brace,raise=-7pt}}]
    \matrix[matrix of nodes,text height=2ex,text depth=0.75ex,text width=3ex,align=center,left delimiter={[},right delimiter={]},column sep=5pt,row sep=5pt,
        % nodes={draw=black!10}, % Uncoment to see the square nodes.
        nodes in empty cells,
    ] at (0,0) (M){ % Matrix contents  
    &   &   &    \\
    &   &   &     \\
   &   &   &     \\
   &   &   &    \\
    };
% Drawing the sectors using matrix coordinate names.    
    \filldraw[sharp corners,opacity=.3,green] (M-2-2.north west)--(M-2-2.south west)--(M-4-4.south west)--(M-4-4.south east)--(M-4-4.north east)--(M-2-2.north east)--cycle;
    \filldraw[sharp corners,opacity=.3,red] (M-1-2.north west)--(M-1-4.north east)--(M-1-4.south east)--(M-1-2.south west)--cycle;
    \filldraw[sharp corners,opacity=.3,blue] (M-2-1.north west)--(M-4-1.south west)--(M-4-1.south east)--(M-2-1.north east)--cycle;
    \filldraw[sharp corners,opacity=.3,orange] (M-3-2.north west)--(M-4-2.south west)--(M-4-3.south east)--cycle;
    \filldraw[sharp corners,opacity=.3,orange] (M-2-3.north west)--(M-2-4.north east)--(M-3-4.south east)--cycle;
% Labeling the sectors 
    \node at (M-1-1) {$0$}; %top left single element
    \node at (M-3-1) {$\frac{1}{7}$}; %first column bottom
    \node at (M-1-3) {$\frac{4}{7}$};   %first row top
    \node at (M-3-3) {$\frac{3}{7}$};   %diagonal part
    \node at (M-2-4.center) {$0$};   %top triangle
    \node at (M-4-2.center) {$0$};   %bottom triangle
\end{tikzpicture}
\end{equation}
The nebit in this case has a distribution $\mathbf{q} = [15/8, -7/8]$.

\end{appendix}

\end{document}